# How Negotiation Rules Shape Carbon Budget Allocations:
## A Computational Version of Isard’s Veto-Incremax Using Boltzmann Fair Division

**Ji-Won Park[1]***

[1]School of Business Administration and Economics, University of Ulsan, Ulsan, Republic of Korea
* Corresponding author: Ji-Won Park. Email: jp429@cornell.edu

# Abstract

Walter Isard proposed Veto-Incremax as a way to seek agreement in small steps while giving every participant a veto. We develop a computational version of this procedure by specifying who speaks first, how proposals are made and accepted, how a veto changes the size of later steps, and when negotiations end. We apply it to carbon budget negotiations among 34 countries and regions to examine which allocation participants reach when several are acceptable to everyone.

To represent a small step from one allocation to another, we use Boltzmann fair division to place alternative divisions of a fixed carbon budget on a single axis. We define an equity index that combines cumulative emissions per capita as a measure of historical responsibility and GDP per capita as a measure of ability to pay. Participants negotiate the value of $\beta$, which determines how strongly this index influences the allocation. At $\beta = 0$, the budget is divided in proportion to population. As $\beta$ increases, the allocation shifts in favor of participants with lower historical responsibility and lower ability to pay.

A common fund opened or widened the bargaining window, the range of allocations acceptable to all participants. In the baseline case, participants shared a step size measured by the change in $\beta$. Under random speaking orders, the median outcome was close to the population-proportional allocation. When participants who preferred a higher $\beta$ spoke first, the first proposal was accepted at the upper end of the window. The next proposals crossed that boundary, and each veto reduced the step size even for those who had yet to speak. Later speakers could therefore bring the proposal back only to near the middle of the window. With the same high-$\beta$-first order, the negotiation reached the population-proportional allocation when each veto reduced only the proposer’s step size. Across the initial conditions tested, large gaps between the high-$\beta$-first outcome and the median outcome under random orders occurred only within a narrow band of starting points and initial step sizes.

The method can be applied to negotiations over a limited resource, such as a carbon budget or water shared among regions, when alternative allocations can be expressed on a common scale. Before adopting a procedure, negotiators can vary the speaking order and the step-size rule used after a veto to compare how much each participant would receive.

**Keywords:** Walter Isard; Veto-Incremax; peace science; conflict management procedure; Boltzmann fair division; procedural design; agenda power; carbon budget; climate burden sharing

# 1. Introduction

## 1.1 Conflict management procedures in peace science and the implementation choices left open

Peace science began as a project that aims not only to explain conflict but also to design conflict management procedures that the parties can implement. Walter Isard translated conflict into a problem of positions in a policy space and proposed procedures that move the parties in that space (Isard 1968; Isard and Smith 1982; Isard 1992). The Peace Science Society (International) has continued this effort to connect theories of conflict with procedures that can be implemented. Recent reflection within peace science has also called for policy implications that explicitly connect goals and priorities with possible interventions and their uncertainties (Gleditsch 2023).

One of these procedures is Veto-Incremax. Using the stalemate of the Vietnam War as an example, Isard (1968) presented a concrete procedure by which the parties reach a cooperative goal through a sequence of proposals and compromises. This paper takes two of its elements as the starting point. The parties move in small steps instead of making one grand compromise, and every party holds a veto. This principle led to policy-space conflict analysis, to its combination with the Graduated Reciprocation in Tension-reduction (GRIT) of Osgood (1962) in Isard and Kaniss (1976), and to situation–procedure matching (Isard and Smith 1980, 1982). Related work includes applications to the conflicts on the Korean peninsula and in Kashmir (Isard and Azis 1999; Isard and Chung 2000a, 2000b), as well as studies of conflict management methods (Isard and Chung 2001; Isard 2002).

The original texts specify the procedure in detail, from setting the size of the change to be allowed and constraining the proposals to compromising at the midpoint of two proposals and updating the reference point for the next move (Isard 1968; Isard and Smith 1982). However, applying this procedure to carbon budget negotiations among many countries and regions requires several new decisions. One must decide what counts as an acceptable candidate, who proposes first and in which direction, how a ‘small step’ is measured, what reference outcome is used to accept or veto a candidate, who shares the step size and how it is reduced, and when the procedure stops. Isard was not unaware of the importance of procedural rules. Situation–procedure matching (Isard and Smith 1980) itself addresses which conflict management procedure suits a given conflict situation. In this study, we specify the numerical rules needed for carbon budget negotiations together as a single executable procedure and compute the differences in outcomes that follow from these choices.

We distinguish the principles that come from the original procedure from the rules added for computation, and we compare how each rule changes the endpoint in a case in which the remaining carbon budget is divided among countries. This study does not attempt to replace Isard’s original procedure or to complete it in a unique way. We revisit his research agenda of situation–procedure matching using today’s computational tools.

## 1.2 The problem: when several answers are acceptable, who chooses one?

Consider the problem of dividing a cake. Even when everyone agrees to ‘divide it fairly,’ different criteria are possible: equally, according to contribution, or according to need. A finite carbon budget is no different. Equal per capita shares, historical responsibility, and ability to pay each have their own grounds, and there are countless compromises between them (Robiou du Pont et al. 2017; Dooley et al. 2021; Dekker et al. 2025).

The next question has been treated less often. If several allocations are acceptable to everyone after transfers, who chooses one of them, and by what procedure? This paper addresses the selection problem that arises after the acceptable set is given.

The climate case shows this problem clearly. The remaining total is finite and the effects of cumulative emissions persist for a long time, so the procedure that determines the share of each country matters as well as the total on which agreement is possible (Stern 2007; Solomon et al. 2009; UNFCCC 2015).

To put this selection problem in a form that can be calculated, this paper uses Boltzmann fair division, which places the candidate allocations on a single coordinate. In this family of rules, the candidate allocations are summarized by a single parameter, the differentiation strength $\beta$. $\beta = 0$ is the population-proportional allocation, and as $\beta$ increases, the predetermined composite responsibility–capability index is reflected more strongly. Expressing the allocation path by $\beta$ alone turns the large distributional dispute into a question that can be answered by calculation: which $\beta$ should be selected, and by what procedure? Because this paper negotiates only $\beta$ after fixing the transfer rule and the participation conditions, it does not model every issue in actual climate negotiations. Even so, the allocation to each country differs depending on which $\beta$ is chosen within the bargaining window. Moving from the lower bound of the bargaining window ($\beta = 0$) to its upper bound increases India’s share by about 2.7 $GtCO_2$ (gigatonnes of carbon dioxide) and decreases the share of the United States by about 3.8 Gt$CO_2$, which correspond to about 2.8% and 16.5% of the two countries’ allocations, respectively. These are the two cases with the largest increase and the largest decrease among the 34 actors.

## 1.3 The Boltzmann allocation path: the strength $\beta$ with which a fixed composite responsibility–capability index is reflected

The allocation path that serves as the axis of the negotiation started from the study of emission permit allocation by Park et al. (2012) and was extended to income distribution and general fair division (Park and Kim 2021; Park et al. 2022). Following the terminology of Park et al. (2022), this paper calls it Boltzmann fair division and applies the weighted form that uses population as the base weight. Once the total budget and the equity index are fixed, each value of $\beta$ determines one allocation, and a one-dimensional path is created in the allocation space. The object of the negotiation is $\beta$, which sets the position on this path.[1]

Both studies start from a population-proportional allocation at $\beta = 0$. Park et al. (2012) used $CO_2$ emissions per capita in 2008 as a measure of demand for emission permits. The United States had the highest emissions per capita among the eight countries studied, so its share of permits increased as $\beta$ rose. In the present study, we use cumulative emissions per capita to measure historical responsibility and GDP per capita to measure ability to pay. Before the negotiation begins, we standardize these two measures and combine them with equal weights to define the equity index $\chi$. Countries with lower values on both measures have a higher $\chi$. The participants then negotiate $\beta$, which determines how strongly this fixed index influences the allocation. The United States has relatively high values on both measures, so at the $\beta$ reached in the baseline negotiation it receives a smaller share of the carbon budget than under the population-proportional allocation.

Countries prefer different values of $\beta$. Park et al. (2012) pointed out that $\beta$ must be determined by agreement among the participating countries and that this agreement is not easy because no single value satisfies all countries. Earlier studies computed a reference value of $\beta$ by least squares or total utility maximization (Park et al. 2012; Park and Kim 2021; Park et al. 2022; Park 2024) or by minimizing the total social cost over the whole analysis period (Park 2020), but these reference values follow computational criteria chosen by the analyst. The procedure by which the parties arrive at a single $\beta$ remains an open problem. We address it with the Veto-Incremax computational procedure.

Why the Boltzmann form? An incremental procedure requires a space in which ‘near’ and ‘one step’ are defined, so a common coordinate is needed to set the direction and the size of one step between different allocations. Arguments about fair distribution differ not only in their conclusions but also in the information and the criteria of judgment they use. For this reason, an argument that finds legitimacy in the history of acquisition and transfer (Nozick 1974) or an argument that starts from the position of the least advantaged (Rawls 1971) is difficult to express directly as a single negotiation coordinate. Boltzmann fair division generates different allocations by varying a single parameter, $\beta$, and thus provides that coordinate. We chose it not because we regard it as the right allocation or as better than existing criteria. What this paper asks is not which rule is right but by what procedure one allocation is chosen when several allocations satisfy the participation conditions, and the Boltzmann form turns the question ‘what is fair?’ into the question ‘at which point on this axis do we agree?’

What this coordinate expresses is the following. A single continuous path is formed from the population-proportional allocation at $\beta = 0$ to allocations that reflect the fixed composite responsibility–capability index progressively more strongly, and ‘taking a small step’ is defined by the direction and the amount by which $\beta$ is moved. Adding rules for proposals and for acceptance and veto makes it possible to compute a Veto-Incremax negotiation that changes the proposal little by little. However, this does not mean that every theory of fairness can be expressed by $\beta$ alone. In SI-2.5, we examine how closely a Boltzmann allocation can match one based on each country’s share of global emissions in 2024. SI-2.4 describes the computational properties of the Boltzmann allocation path.

## 1.4 The structure of Veto-Incremax, and the implementation choices this paper specifies

Bargaining theory has studied which agreement is selected and which strategies hold when the responses of the other side are taken into account (Nash 1950; Rubinstein 1982). Political science has analyzed how the outcome is affected by who holds the right to propose, what state is maintained if no agreement is reached, and who can veto a proposal (Romer and Rosenthal 1978; Baron and Ferejohn 1989; Shepsle and Weingast 1984; Tsebelis 2002).

[1] In 2009, Professor Walter Isard and I presented research on allocation using the Boltzmann distribution at the Jan Tinbergen European Peace Science Conference in Amsterdam (Isard and Park 2009). Isard passed away in 2010, and that research was published as a formal paper posthumously, in 2012 (Park et al. 2012).

Recent research in peace science also addresses these issues. In repeated negotiations, the way in which a veto player decides in advance under which conditions it will accept a proposal and adheres to them affects the outcome (Hwang 2025, 2026). In bargaining models of war, even with the same parameters, the likelihood that war breaks out can differ between the case in which two battle domains can be accessed simultaneously and the case in which one domain must be controlled before advancing to the next (Nakao 2025). Research on climate negotiations also shows that the organization of the negotiations and the rules for conducting meetings matter (Depledge 2005) and that the choice of bargaining procedure, such as pledge-and-review, affects participation and emission quotas (Harstad 2023).

These studies showed that procedure changes outcomes. This paper addresses a more specific question: how do the rules within Veto-Incremax affect the outcome? We specify the order of proposals, the criteria for acceptance and veto, the way the step size is adjusted, and other rules, and we compare negotiation outcomes while changing the rules within the same computational framework. In this way we identify, in a reproducible manner, which rule makes a difference in the outcome under which conditions.

Isard and Smith (1982, 86–89) call incremax a procedure in which adjustments continue in small steps while, in every round, at least one participant seeks the proposal that is best for itself. First, the participants state how large a change in each item they are willing to consider, and the smallest of these permitted changes is taken as the common range. This is ‘limited commitment.’ Each participant presents its most preferred proposal among those that satisfy this range and the joint improvement condition, and the midpoint or a weighted average of the two proposals is set as the compromise and taken as the reference point for the next adjustment. However, taking the midpoint is not a rule common to all incremax procedures.

In this construction, no one is made worse off than under the current proposal at any step. This is ‘guaranteed improvement.’ The construction also pursues ‘efficiency,’ seeking room for someone to become better off without harming other participants. However, variants that do not guarantee improvement at every step are also permitted (1982, 89). A procedure of this kind with a veto added to some or all of its rounds is Veto-Incremax (Isard 1968; Isard and Smith 1982, 102), which has also been glossed as ‘incremental maximization with a veto power’ (Jo and Walker 1972, note 12).

This study keeps the veto of every participant and the method of small adjustments, and sets the specific rules of operation separately. Under VI-S, a proposal is accepted only if no participant is worse off than under the current proposal and at least one is better off. Using the current proposal as the reference reflects Isard’s idea of guaranteed improvement at each step (Isard 1968, 150). In VI-D, the reference is the disagreement outcome instead of the current proposal, and proposals under which no participant is worse off than in that outcome are accepted. In Isard’s procedure, a veto leaves the participants bound only to the joint action in effect before the first move (Isard 1968, 150). However, the utility of the disagreement outcome is distinct from the utility at the starting point of the negotiation, and VI-D can accept candidates that are less favorable than the current proposal, so it is not the same procedure as the guaranteed-improvement construction of the original procedure. We also set separately the method of proposing and the rule for reducing the shared step size (explained with Figure 1B and 1C). In what follows, ‘small steps’ is a plain expression for the method of adjusting the proposal little by little.

Figure 1A shows, on a single policy space, the proposals the participants want and the ranges they can accept. The position that each actor prefers most is called its ‘ideal point,’ and the range it can accept is called its ‘acceptance interval.’ The part where these intervals overlap is the ‘bargaining window,’ which satisfies the acceptance conditions of all. Isard’s conflict analysis starts from placing different preferences and acceptance conditions in the same space in this way and finding the range in which agreement is possible.

Figure 1B shows the negotiation process implemented in this study. The proposer whose turn it is changes the current proposal slightly in the direction it wants. If even one participant vetoes, the current proposal is kept, and the step size that all participants can use afterward is reduced by a fixed ratio. On the other hand, even when the step size is made small, a proposal that makes someone worse off than at present can continue to be vetoed under VI-S. Thus both what counts as a small step and what a veto is compared against must be specified.

Figure 1C shows conceptually that the outcome can differ with the speaking order even under the same bargaining window and the same preferences. It compares the case in which C, whose ideal point lies outside the window on the left, speaks first (C→B→A) with the case in which A, whose ideal point lies outside the window on the right, speaks first (A→B→C). The participant who speaks first can move the proposal toward the side it wants. In addition, when proposals that go outside the window are vetoed and the shared step size is reduced, the capacity of participants who speak later to move the proposal back in the opposite direction also becomes smaller. Under the conditions tested, repeating many rounds reduced the difference in endpoints due to random speaking orders. However, the influence of an agenda that gathers a particular preference group at the front remained after repetition. This paper computes under which conditions this effect becomes large and which rule changes weaken it.

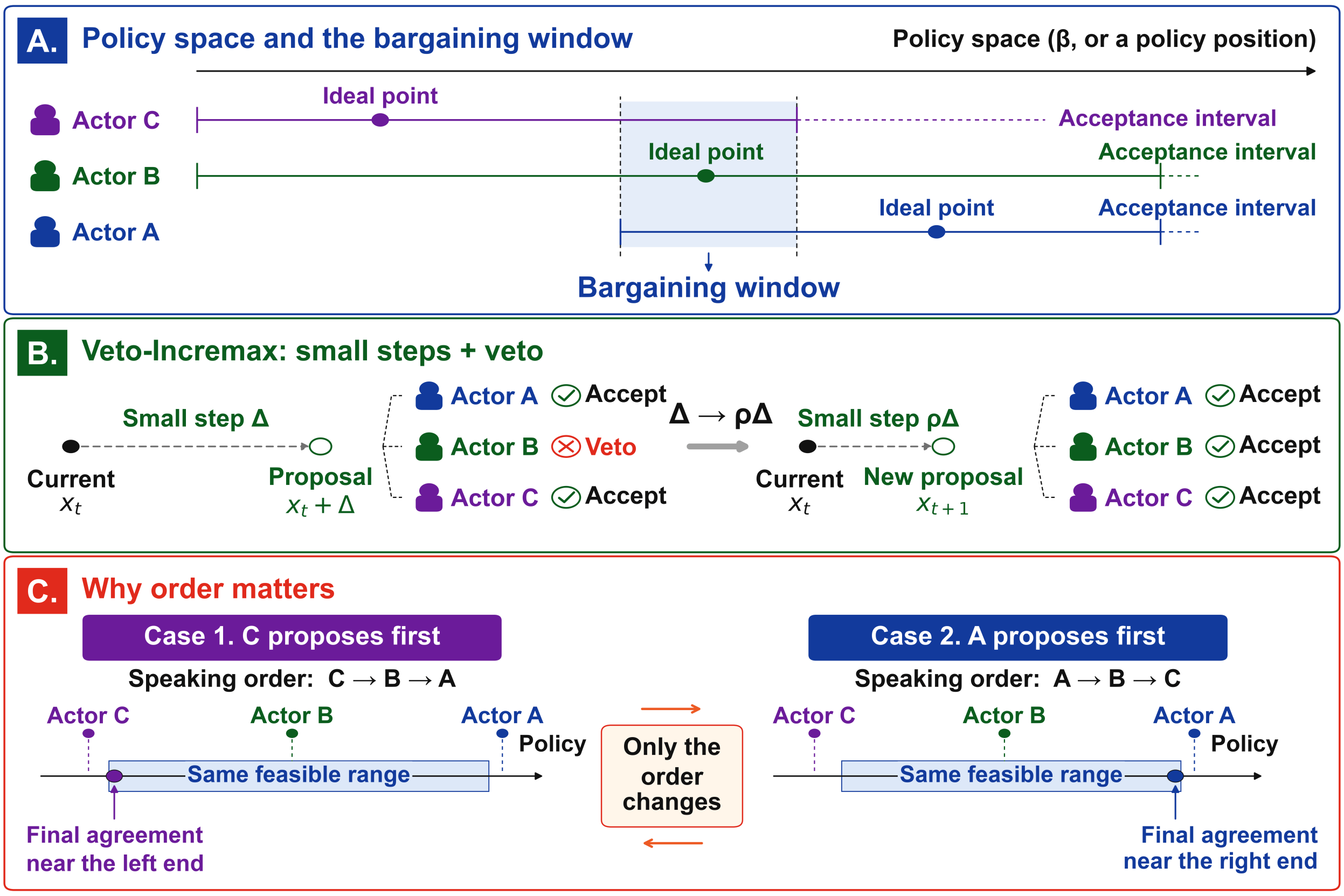

**Figure 1. Policy-space conflict analysis and the intuition of Veto-Incremax.** (A) Conflict is a difference in position in a policy space; it arises from the actors’ different ideal points. Agreement is possible when their acceptance intervals intersect, and this intersection forms the bargaining window. (B) Veto-Incremax does not make one large compromise; it moves through the policy space little by little, by small steps and vetoes. The proposer proposes a small step toward its ideal point. If any actor cannot accept the proposal, it is vetoed; the current proposal is kept, and the shared step size is reduced (from $\Delta$ to $\rho\Delta$) before the next proposal. (C) Even in the same negotiation, different speaking orders of the blocks can lead to different endpoints. The two cases have the same window, the same actors (A, B, and C), and the same preferences; only the speaking order differs. If C speaks first, the procedure can stop near the left end of the window. If A speaks first, it can stop near the right end. The window fixes where agreement is possible, and the procedure decides which point inside it is selected. The outcome therefore depends on the procedure as well as on preferences. With repeated rounds, the effect of random order can fade. Section 3 asks when procedural rules affect outcomes and which rule changes reduce the effect.

The elements taken from the original procedure and the rules added in this study need to be distinguished. We compare the guaranteed-improvement construction of the original procedure with the acceptance criterion of VI-S, and we reflect limited commitment (the idea of moving only within a permitted range) in the shared step size. The midpoint aggregation of the original procedure is omitted; instead, one participant presents a change in its preferred direction, and the change is adopted or vetoed according to the acceptance criteria of all participants. How the size of a move is measured, how candidates are generated, how the step size is reduced, how the speaking order of many participants is set and repeated, and the criterion for ending the computation were set as numerical rules in this study with reference to the qualitative precedents in the original texts. The results that follow should therefore be interpreted as results that appear under these rules, and they do not apply as they stand to every form of Veto-Incremax. The main differences are summarized in Table 4, and the full comparison is given in SI-2.1 of the Supplementary Information (hereafter SI).

The idea of finding a compromise through small concessions was continued in later peace science research. Chung (2003) broadened the items dealt with in a negotiation and presented a method of obtaining mutual improvement through small concessions in policy areas that are less important to each party. We specify the size of these adjustments, how the procedure repeats, the veto criterion, and when it ends. We then compute how these rules affect the outcome.

### 1.5 Six questions for implementation and the organization of the paper

To calculate the outcome of a negotiation that adjusts the allocation in small steps, we must answer six questions.

① Which proposals are acceptable? What is the acceptance condition of each participant, and how is the bargaining window that all can accept determined?

② Who proposes what? Who participates (representation), how are the speaking opportunities and the speaking order determined, and in which direction does a participant propose when it prefers several proposals equally (tie-breaking)?

③ How large a change counts as a ‘small step’? Is a step measured by the change in the differentiation strength $\beta$ of Boltzmann fair division, in carbon budget allocations, or in participants’ net benefits?

④ What is a proposal compared against when it is vetoed? The disagreement outcome, or the current proposal?

⑤ Who uses the step size, and how is it reduced? Do all share a single step size, or does each participant manage its own? By how much is it reduced when a proposal fails and when a round ends?

⑥ How is the procedure repeated, and when does it end? How is the speaking order of the next round set, and under what condition does the negotiation terminate?

We specify the rules that correspond to these questions and compute how the outcome changes when the rules are changed. We focus on how one participant’s failed proposal reduces the room for adjustment available to other participants as well (Figure 1C). This effect is not always large. A large difference appears when a participant whose ideal point lies outside the window proposes first, all participants share the step size, and a majority that prefers the opposite direction follows. The effect is also sensitive to the starting point and the initial step size.

The basic logic of the analysis is as follows. The climate assumptions and the fund determine the range that all can accept, and the negotiation rules affect which point of agreement is selected within that range. Figure SI-1 shows together the process of computing the funds required for each allocation to find the bargaining window and the process of concluding the negotiation through proposals, vetoes, and adjustments of the step size. Section 2 presents the method, Section 3 the computational results and the climate application, and Section 4 the discussion and conclusion.

This paper makes two contributions. First, we construct a computational procedure that can be rerun and verified, by specifying the preferences and participation conditions and the rules for proposing, accepting, adjusting the step size, and termination so that Isard’s Veto-Incremax can be applied to carbon budget negotiations among 34 countries and regions. We distinguish the elements taken from the original procedure from the rules set in this study. This procedure separates the existence of a range in which agreement is possible from the selection of a point within it. By changing or removing rules, we identify their effects on the negotiation path and the final allocation, and the conditions under which these effects arise. Second, earlier work argued that the $\beta$ of Boltzmann fair division should be determined by agreement among participating countries (Park et al. 2012). We specify an explicit procedure through which the parties select $\beta$. Applying it to climate burden sharing shows how the point selected within the bargaining window changes the carbon budgets of countries and regions. The difference of about 3.8 $GtCO_2$ for the United States seen above corresponds to about 0.7% of the total carbon budget. When the block-agenda outcome of the specification taken as the reference (hereafter the baseline specification; Section 2.6.1) is compared with the population-proportional allocation, the difference in the allocation of the United States is about 1.8 $GtCO_2$, which corresponds to about 8% of the carbon budget allocated to the United States under the population-proportional allocation ($\beta = 0$).

# 2. Method

This section describes the computational procedure that selects, through negotiation, the differentiation strength $\beta$ of Boltzmann fair division. The analysis distinguishes three things: whether a bargaining window that all can accept exists (existence), whether moves can be made within it without being vetoed (path), and which point is finally selected under the negotiation rules (selection). The model below is one implementation based on the veto for every participant and the incremental adjustments of Isard’s original procedure. It answers the six questions above with explicit computational rules (Table 4). Below, we describe in turn the allocation rule and preferences, the bargaining window and the veto criteria, the measurement of the distance moved, the algorithm, and the properties of the procedure and the experimental design. The key symbols are summarized in Table 1.

**Table 1. Key symbols and their roles**

| Symbol | Meaning |
| --- | --- |
| $\beta$ | The value that sets how strongly the composite responsibility–capability index is reflected in the base allocation. The object of negotiation in this model |
| $A_i(\beta)$ | The carbon budget that actor $i$ receives once $\beta$ is determined |
| $s_i(\beta)$ | The net benefit of the policy itself, excluding the financial support called ‘transfers.’ In the baseline specification, the basis for setting the direction of proposals |
| $a_i(\beta)$ | The participation utility, which includes the effect of transfers. Used for the accept-or-veto decision |
| $W=[L,U]$ | The joint bargaining window that satisfies the participation conditions of all actors. $L$ is the lower bound and $U$ is the upper bound |
| $\Delta$ | The current size of an adjustment under the selected distance metric, that is, the step size |
| $\Psi_m(\beta)$ | The coordinate that accumulates the distance moved from the reference point to $\beta$ under distance metric $m$. Used to compute the path distance between two values of $\beta$ |
| $\varphi$ | The value placed on carbon budget in excess of demand. The baseline specification sets $\varphi = 0$, so no additional value is given to the excess |

## 2.1 Allocation rule and actor preferences

The total carbon budget $N$ is divided among $n$ actors. $q_i$ is the base weight of the allocation, and the baseline specification uses population. $\chi_i$ is the equity index that combines historical responsibility and ability to pay. Once $\beta$ is determined, the allocation of each actor is computed as follows.

$$A_i(\beta) = N \frac{q_i \exp(\beta\chi_i)}{\Sigma_j \, q_j \exp(\beta\chi_j)} \tag{1}$$

Eq. (1) has the same population-weighted Boltzmann form as Eq. (7) of Park et al. (2012). The 2012 paper placed per capita emissions in the exponent, and this study places the equity index $\chi_i$ there. If $\beta = 0$, every exponential term equals 1, and the allocation is proportional to the base weights. In the baseline specification, this is therefore the population-proportional allocation. As $\beta$ increases, the allocation of actors with a high $\chi$ becomes relatively more favorable compared with actors with a low $\chi$. In this study, $\chi$ is constructed so that it is higher for actors whose historical responsibility and ability to pay are relatively low.

The calculation of $\chi$ uses per capita cumulative emissions and per capita GDP. Each of the two values is standardized by its median absolute deviation (MAD), the two are combined with a weight of −½ each, and the result is normalized so that the population-weighted mean is 0 and the variance is 1.

What the negotiation determines directly is not the allocation of each country but the single value $\beta$. The base weights, the construction of the equity index, the temperature target, the transfer rule, and the participation conditions are fixed within each experiment. This model is therefore not a model in which the fairness criterion itself is negotiated, but a model that selects how strongly a predetermined criterion is reflected.

The baseline analysis domain is set to $\mathscr{B} = [0, 0.5]$. If $\beta$ is negative, the allocation becomes relatively more favorable to those with greater historical responsibility and ability to pay, which is opposite to the direction of equity adopted in this study. Setting the lower bound at 0 is therefore a normative choice of this study.

The reference demand of each actor is its cumulative emissions when the negotiation breaks down and the reference emissions pathway continues. If the allocated carbon budget is smaller than this demand, the actor must abate by the difference, so the abatement cost depends on the allocation. Because the baseline specification fixes the temperature target $T$, the change in allocation with $\beta$ changes the policy net benefit and the preferences of each actor through the abatement cost.

The policy net benefit of actor $i$ is the benefit obtained from reduced climate damage minus the additional abatement cost.

$$s_i(\beta) = H_i(T) - \Delta C_i(\beta; T)$$

The participation utility adds to this the effect of the financial transfer $\tau_i(\beta)$.

$$a_i(\beta) = s_i(\beta) + \eta_F \, \tau_i(\beta)$$

$\eta_F \in (0,1]$ is the fraction of the transfer payment that contributes to the recipient’s participation utility. An actor satisfies the participation condition when its participation utility is at least its reservation utility $\bar{u}_i$ in the event that the negotiation breaks down. The baseline specification sets $\bar{u}_i = 0$.

The minimum transfer required to satisfy the participation condition of each actor, and the total claim obtained by summing these, are as follows.

$$T_i(\beta) = \max\{0, \frac{\bar{u}_i - s_i(\beta)}{\eta_F}\}, \quad G(\beta) = \Sigma_i \, T_i(\beta) \tag{2}$$

If the net benefit of the policy itself satisfies the participation condition, the required transfer is 0. If it falls short, a transfer that fills the gap is required. Under the baseline transfer rule, each actor is paid only this minimum amount $T_i(\beta)$, and the remaining fund is not spent.

For candidates outside the window, for which the total claim exceeds the fund $F$, the fund is divided in proportion to the required amounts. That is, $\tau_i = FT_i/G$ is applied. In this way, the participation utility of each actor and whether it vetoes are computed consistently even for candidates for which the fund is insufficient.

The baseline preference specification gives no additional value to carbon budget received in excess of demand ($\varphi = 0$). This setting does not allow trading of the carbon budget and considers only its use value. In the experiments with $\varphi > 0$, which recognize a positive value for the excess, the optima and the direction of proposals are changed, and the bargaining window and the distance conversion are fixed at the baseline specification.

In the baseline specification, the direction in which an actor proposes is set on the basis of the policy net benefit excluding transfers. The $\beta$ that each actor aims for is as follows.

$$\beta_i^P \in \underset{\beta \in \mathcal{B}}{\arg\max} \, s_i(\beta)$$

If a single point maximizes the policy net benefit, that point is used as the optimum (the ideal point in the policy space). If several grid points have the same maximum value, the smallest $\beta$ is selected as the optimum. Accordingly, the ten actors that are indifferent across the whole bargaining window propose toward $\beta = 0$. They do not prefer $\beta = 0$ to the other maximizers; $\beta = 0$ is selected by a deterministic tie-breaking rule that makes the computation reproducible.

Separating the direction of proposals from transfers is a control for identifying the effect of the procedural rules.

## 2.2 The bargaining window and the two veto criteria

Let $F$ denote the common fund provided from outside. If this fund can cover the minimum transfers required for the participation of all actors, the corresponding $\beta$ is a candidate that all can accept. The set of such $\beta$ is called the joint bargaining window.

$$W(F) = \{\beta \in \mathcal{B} : G(\beta) \leq F\} \tag{3}$$

If there is no bargaining window ($W = \emptyset$), there is no starting point that all can accept either, so the Veto-Incremax procedure of this paper cannot start. However much the step size is reduced, a region of agreement that did not exist does not appear. In this case, the fund, the transfer rule, the participation conditions, or the negotiation agenda must be changed to first provide a range in which agreement is possible. Once the fund covers the minimum transfers, how the remaining funds are distributed can affect which moves all participants accept under VI-S.

In the baseline specification, the left boundary of the bargaining window is $L = 0$ not because the fund is insufficient. It is because we set the normative lower bound $\beta \geq 0$. In this specification, the total required transfers $G$ increase as $\beta$ increases within the analysis domain, and the bargaining window starts at $\beta = 0$.

Even when a bargaining window exists, not every move is permitted in the same way. Whether a candidate is vetoed depends on whether it is compared with the disagreement outcome or with the current proposal. This paper distinguishes the two as the disagreement-point criterion (VI-D, D = disagreement point) and the status-quo criterion (VI-S, S = status quo). Both criteria give every participant a veto. However, VI-D accepts candidates that are no worse than disagreement for everyone, and VI-S accepts only candidates under which no one is worse off than under the current proposal and at least one participant is better off. The two criteria are summarized in Table 2.

**Table 2. The two veto criteria**

| Criterion | Acceptance condition | Procedural meaning |
| --- | --- | --- |
| **VI-D: disagreement-point criterion** | $a_i(\beta') \geq \bar{u}_i$ for all $i$. Under a fixed fund and transfer rule, this is equivalent to $\beta' \in W$. | Candidates inside the window are accepted. Where the procedure moves and stops within the window depends on rules such as the order of proposals, the step size, and the distance metric. |
| **VI-S: status-quo criterion** | $a_i(\beta') \geq a_i(\beta)$ for all $i$, and at least one participant must be strictly better off. | If no such Pareto improvement is possible, the procedure can no longer move from the current proposal (absorbing state). |

Under VI-D, a candidate can be accepted even if it makes some participants worse off than under the current proposal, provided that no participant is worse off than under disagreement. This is a non-strategic acceptance rule that excludes the behavior of vetoing strategically to obtain a more favorable outcome. This study fixes this acceptance behavior and compares the effects of the speaking order and the step-size adjustment rules on the path and the endpoint. In the comparison with VI-S, we examine how the possibility of moving changes when the acceptance criterion itself is changed.

## 2.3 Three distance metrics and the step size

The expression ‘moving a little’ needs a criterion. Changing $\beta$ a little, changing the allocation of each country a little, and changing the gains and losses of each actor a little are different from one another. Because the relations between $\beta$ and the allocation $A(\beta)$ and the net benefit $s(\beta)$ are nonlinear, the changes in the allocation and in the gains and losses can differ with the starting position even when $\beta$ is changed by the same amount.

This paper measures the size of a move by the following three criteria.

- $\beta$ metric: how much $\beta$, the object of negotiation, changes.
- Allocation metric (alloc): how much of the total carbon budget is reallocated to other actors.
- Net-benefit metric (util): how large the change is for the actor whose policy gains and losses change the most.

For computation, the analysis domain of $\beta$ is divided into a grid with spacing $h$. After the distance between neighboring grid points is obtained under each metric, the sum from the left end of the $\beta$ axis to each point is computed in advance. This cumulative value is the path coordinate $\Psi_m(\beta)$. The path distance between two points is obtained as the difference of the path coordinates, as follows.

$$d_m(\beta, \beta') = |\Psi_m(\beta') - \Psi_m(\beta)| \tag{4}$$

Under the $\beta$ metric, the distance between two neighboring points is the difference in $\beta$, $|\beta' - \beta|$. Under the allocation metric, the absolute changes in the allocations of the actors are summed and divided by twice the total budget.

$$\delta_{\text{alloc}}(\beta, \beta') = \frac{1}{2N} \Sigma_i |A_i(\beta') - A_i(\beta)| \tag{5}$$

The same amount is counted twice, once on the side whose allocation decreases and once on the side whose allocation increases, so the sum is divided by 2. This value therefore means the fraction of the total carbon budget that is reallocated.

The net-benefit metric uses the largest absolute value among the changes in the policy net benefits of the actors.

$$\delta_{\text{util}}(\beta, \beta') = \max_i |s_i(\beta') - s_i(\beta)| \tag{6}$$

Here the gains and losses are the policy net benefit $s_i$ excluding transfers. This metric measures the size of a move by the actor that is most strongly affected between two neighboring points.

The path coordinates for allocation and net benefit are the values accumulated by applying Eq. (5) and Eq. (6) to each pair of neighboring grid points. They can differ from the direct distance, which compares only the starting point and the arrival point once.

The three metrics have different units, so using the same numerical step size $\Delta$ would not give comparable conditions. Instead, the same fraction of the total length of the bargaining window measured under each metric is used as the initial step size. If this fraction is $\lambda_0$, the initial step size is as follows.

$$\Delta_{0,m} = \lambda_0 \, [\Psi_m(U) - \Psi_m(L)] \tag{7}$$

For example, if $\lambda_0 = 0.5$, half of the total length of the window measured under the metric in use is taken as the initial step size, whichever metric is used.

The termination threshold is also matched as a fraction of the total length of the window. The default threshold of the $\beta$ metric is set to $\varepsilon_\beta = 10^{-4}$, and the effective threshold is set to $\varepsilon_\beta^{\text{eff}} = \max(\varepsilon_\beta, h)$ so that it does not become smaller than the computational grid. Converting this to the other metrics gives the following.

$$\varepsilon_m = \varepsilon_\beta^{\text{eff}} \, \frac{\Psi_m(U) - \Psi_m(L)}{U - L}$$

In this way, the initial step size and the termination threshold each occupy the same fraction of the total length of the window under the three metrics. In the baseline specification, this fraction is 0.500 for the initial step size and about 0.00202 for the termination threshold. This means that the relative basis for comparison is matched; it does not mean that the error of the final $\beta$ or the actual amount moved is made the same.

The purpose of comparing the three metrics is to determine whether the results come from the procedure of moving in small steps itself or from having chosen the particular coordinate $\beta$.

## 2.4 The Veto-Incremax algorithm

This paper takes the veto for every participant and incremental moves from Isard’s procedure as its starting point. To execute them computationally, we set rules for the acceptable range, the proposal rule, the distance metric, the veto criterion, the adjustment of the step size, and repetition and termination. The algorithm below is one implementation that combines these choices. The main differences from the original texts are summarized in Table 4.

**Algorithm 1. The Veto-Incremax procedure that selects $\beta$**

① **Set the starting conditions.** Set the joint bargaining window $W = [L, U]$ and the starting point $\beta_0$ inside it. Also set the distance metric $m$, the initial step size $\Delta_{0,m}$, the multiplier $\rho$ applied to the step size after a failure, the multiplier $\rho_r$ applied after a round, and the termination threshold $\varepsilon_m$.

② **Select the proposer.** Choose the proposer $i$ of this turn according to the speaking rules (speaking protocol) in Table 3.

③ **Generate the candidate.** Move from the current proposal $\beta$ toward the proposer’s optimum $\beta_i^{\text{P}}$. The farthest grid point $\beta'$ whose distance under the selected metric does not exceed the current step size $\Delta$ is taken as the candidate, without passing the optimum.

Candidates are generated within the analysis domain $\mathcal{B}$ and are not restricted in advance to the bargaining window $W$. Therefore, if the proposer’s optimum lies outside the window, a candidate outside the window can be generated, and whether it is accepted is decided in the next step.

④ **Decide acceptance.** Check whether all actors accept the candidate according to the VI-D or VI-S criterion.

⑤ **If the candidate is accepted and the procedure moves, change the current proposal.** Update $\beta$ to $\beta'$ and keep the step size.

⑥ **If the proposal is vetoed or cannot move at the boundary, reduce the shared step size.** If the proposal is vetoed, the current proposal ($\beta$) is left unchanged, and the step size ($\Delta$) that all use together is multiplied by the veto shrink factor ($\rho$). The next proposer uses the step size reduced in this way.

The same rule is applied when, in the process of fitting the candidate into the analysis domain ($\mathscr{B}$), the candidate becomes equal to the current proposal and no move is made ($\beta' = \beta$). This case is called a ‘boundary no-move.’ Reducing the shared step size in both the veto and the boundary no-move cases is an implementation choice of this paper.

⑦ **After a round is completed, reduce the step size again and decide whether to continue.** In P2–P4, the shared step size ($\Delta$) is multiplied by the round decay factor ($\rho_r$) when a round ends. This is applied separately from the reduction due to a veto in ⑥, and it is applied even if there was no veto in that round. If the reduced step size is smaller than the termination threshold ($\varepsilon_m$), that is, $\Delta < \varepsilon_m$, the current proposal is recorded as the endpoint ($\beta^*$) and the procedure terminates. Otherwise, the next round starts with the reduced step size. P1 does not repeat. After each actor has been given one proposal opportunity, it terminates regardless of the size of the remaining step size.

The ‘immediate termination’ variant, which is compared separately, differs in the time at which termination is checked. Without waiting until the round ends, it checks immediately before every proposal whether the step size is smaller than the termination threshold ($\Delta < \varepsilon_m$). If the condition is satisfied, the current proposal is recorded as the endpoint and the procedure terminates even in the middle of a round (line 3 of Algorithm S1).

Our grid implementation includes several exceptions. If no new grid point lies within the step size, a one-cell move is allowed. The upper bound on such a move is $\Delta + h_m$, where $h_m$ is the maximum distance between neighboring grid points under metric $m$. Algorithm S1 in SI-2.2 specifies this exception, how candidates are restricted to the analysis domain, how a turn is handled when the actor is already at its optimum, and the maximum number of proposals.

The proposer moves toward its optimum according to the set rule. With this behavioral rule fixed, we compare the effects of the speaking order and the way the step size is adjusted. We assume that proposers do not propose strategically and that they follow the agreed rules.

**Table 3. Speaking rules P1–P4**

| Rule | How the proposer is determined | Repetition and termination |
| --- | --- | --- |
| **P1** | Each actor is given one proposal opportunity in a set order. | Terminates no later than the end of the first list of proposers, that is, one slate. |
| **P2** | The initially set order is repeated every round. | The initial speaking order is kept, and the termination condition is checked when a round ends. |
| **P3** | The order of all actors is redrawn every round. | Each actor receives one opportunity per round, and the termination condition is checked when a round ends. |
| **P4** | One of all the actors is drawn anew each time. The same actor can be drawn consecutively. | $n$ proposal opportunities are regarded as one round, and the termination condition is checked when a round ends. |

**Table 4. Isard’s original procedure and the computational implementation of this paper**

| Component | What was confirmed in the original texts | Implementation choice of this paper |
| --- | --- | --- |
| Veto for every participant | The original texts describe a construction that adds a veto to some or all rounds of incremax (Isard and Smith 1982, 102). | All actors take part in the accept-or-veto decision on the candidate. |
| Incremental moves | The participants report the maximum change they will consider on each policy axis. The smallest reported value on each axis is used to restrict the range examined in one round to a box (1982, 86–87). | The proposer moves toward its optimum, in principle within the current step size $\Delta$. |

| Component | What was confirmed in the original texts | Implementation choice of this paper |
| --- | --- | --- |
| Acceptance criterion and treatment after a veto | In the guaranteed-improvement construction, the participants move within the set of joint actions that they prefer to the current position (the improvement set) (1982, 77–78). However, this property is not required of every incremax (1982, 89). If the veto is exercised, the participants are bound only to the joint action before the first move (Isard 1968, 150). | We use VI-S, which compares candidates with the current proposal, to examine the correspondence with the guaranteed-improvement construction. The baseline specification uses VI-D, which compares candidates with the disagreement point, and we compare the results under the two criteria. Under either criterion, a vetoed candidate is not adopted, and the negotiation continues with the current proposal unchanged. |
| Distance metric of a step | A box is formed by setting a limit on the move on each axis of the policy space (1982, 87). A distance conversion among $\beta$, allocation, and net benefit such as that of this paper is not presented. | Three metrics are compared: the change in $\beta$, the change in allocation, and the change in policy net benefit. |
| Step-size adjustment after a veto | The texts we examined, Isard (1968) and the corresponding construction in Chapter 4 of Isard and Smith (1982), do not present a rule that reduces the step size by a fixed ratio after a failure. In sequential compromise, the immediately preceding compromise point becomes the next reference point (1982, 85, 87). | In the baseline specification, the shared step size is multiplied by $\rho$ when a candidate is vetoed or when a candidate adjusted at the boundary of the analysis domain becomes equal to the current proposal. At the default value $\rho = 0.5$, the step size is halved. |
| How the step size is shared | The box set by the smaller of the two participants’ reported values is a joint constraint that applies to both participants (1982, 87). There is also a construction that sets a different limit on resource use for each participant (1982, 95), but it is not a rule that reduces the step size upon failure. | In the baseline specification, all share a single step size, and the failure of one participant also reduces the room for later moves of other participants. This is compared with a specification in which the step size is managed for each proposer. |
| Step-size adjustment after a round | The permitted amount of change may change or be kept between rounds (1982, 87). However, in the constructions we checked, no rule is presented that reduces it by a fixed ratio every round. | In P2–P4, the step size is multiplied by $\rho_r$ when a round is completed. At the default value $\rho_r = 0.8$, 80% of the previous step size remains. P1 terminates no later than the end of its first list of proposers. |
| Termination condition | The procedure moves toward the efficiency frontier, but it can stop earlier if the cost of a further move exceeds the gain or if the participants are satisfied (1982, 88). This is a qualitative criterion, and a numerical threshold such as that of this paper is not presented. | The default step-size termination condition of P2–P4 is $\Delta < \varepsilon_m$. The round-complete variant checks the condition after the round is completed and the step size is reduced, and the immediate termination variant also checks the same condition immediately before every proposal. The other reasons for termination follow Algorithm S1. |
| Proposals and speaking order | In addition to the construction in which two participants each present their best point within the range where the box and the improvement set overlap and combine them at the midpoint (1982, 85–88), the original texts also present a construction in which the first proposer is drawn by lot and the participants then propose alternately (92–93) and a construction in which several groups take turns in a set order (95). | We omit the midpoint aggregation and let the one participant whose turn it is propose a candidate alone. The speaking rules of multilateral negotiation are specified as P1–P4. We compare how repeating or redrawing the order and allocating speaking opportunities change the outcomes in combination with the step-size, veto, and termination rules. |

Note: The page numbers for Isard (1968) follow the version included in the 1969 book edited by Isard.

## 2.5 Formal properties of the procedure

The propositions below summarize when this procedure can start and end, and what it guarantees under which conditions. Propositions 1–3 address the basic properties of the bargaining window, termination, and VI-S, and Propositions 4 and 5 address the mechanism by which the shared step size transmits the influence of the speaking order. Propositions 1–3 and 5 apply the properties of quasiconvex functions, geometric sequences and series, and the definition of Pareto efficiency to this procedure. Proposition 4 and Proposition 4′ in SI-2.6 are derived from the continuous example constructed in this study. Proposition S2 in SI-2.4 gives the conditions under which a unique value of $\beta$ minimizes the Kullback–Leibler divergence between an external allocation and the Boltzmann allocation. The proofs of Propositions 4 and 5 and the confirmation by rational arithmetic are presented in SI-2.6, and the automated checks that precede the basic experiments in SI-4.1.

**Proposition 1 (Interval property of the bargaining window and monotonicity in the fund).** If the analysis domain $\mathcal{B}$ is a closed interval and the total required transfers $G$ are continuous and quasiconvex, the bargaining window $W(F)$ is either the empty set or a single closed interval. Here quasiconvexity is the property that if two candidates can be afforded, the candidates between them can also be afforded. In addition, if the fund is increased with the other conditions fixed, the bargaining window does not shrink.

$$F_1 \leq F_2 \Rightarrow W(F_1) \subseteq W(F_2)$$

That is, an increase in the fund maintains or widens the range that can be selected. However, it does not determine at which point within that range agreement is reached.

**Proposition 2 (Finite termination).** Suppose that the initial step size is larger than the termination threshold ($\Delta_{0,m} > \varepsilon_m > 0$) and that the step size is reduced by a fixed ratio every round ($0 < \rho_r < 1$). Then, even if there is not a single veto, the step size after the $r$-th round ends does not exceed the following.

$$\Delta_r \leq \Delta_{0,m} \left(\rho_r\right)^r$$

Therefore, unless another stopping rule ends the procedure earlier, P2–P4 reach the termination threshold within a finite number of rounds, and the additional reduction due to vetoes does not delay this. P1 terminates no later than the end of its first list of proposers; other stopping rules may end it earlier.

**Proposition 3 (Absorbing state of VI-S).** Suppose that the current proposal is Pareto efficient within the bargaining window $W$. That is, there is no other candidate in the window that makes at least one participant better off without making anyone worse off. This proposition uses exact utility comparisons. Because VI-S accepts only such improvements, the current proposal becomes an ‘absorbing state’ that does not change afterward. The procedure cannot move to a candidate outside the window either. This is because, under the fixed transfer rule and proportional rationing of this paper, the utility of at least one actor falls short of the participation condition, which makes that actor worse off than under the current proposal inside the window. Therefore, under VI-S, the procedure may be unable to move from the beginning, depending on the starting point.

## A continuous example showing the existence of the shared step-size mechanism

The climate case includes indifferent actors, a computational grid, and a termination threshold. The following continuous model shows that the influence of the speaking order can remain through the shared step size even without these elements. In this model, the negotiation position is denoted by $x$. Of the 34 actors, 7 form group H, which prefers a high $x$ (ideal point $\theta_{\mathrm{H}} = 1.1$), and 27 form group L, which prefers a low $x$ (ideal point $\theta_{\mathrm{L}} = -0.1$). Utility is the negative of the squared distance from the ideal point and the disagreement utility is $-1.21$, so the joint bargaining window that all can accept is exactly $[0, 1]$. Within the window, the utility of group H increases toward the right and that of group L toward the left, so there are no indifferent actors.

The rules of operation are a continuous simplification of Algorithm 1. Each proposer moves from the current position toward its ideal point by the step size $\Delta$, without passing the ideal point. If the candidate is inside the window, it is accepted and the step size is kept; if it is outside the window, the current position is kept and the shared step size is multiplied by $\rho$ (a VI-D-type rule). Each actor proposes once per round, a vetoed proposal also counts as a turn used, and when the 34 turns are finished the step size is multiplied by $q$ and the same speaking order is repeated. Here $q$ plays the same role as the round decay factor $\rho_r$ above.

The comparison conditions are as follows. The initial condition is $x_0 = 0.5$, $\Delta_0 = 0.5$, $\rho = 0.5$, and $q = 0.8$, and there is no grid, no minimum one-cell move, and no termination threshold. We therefore compare the limiting outcomes of two agendas: one in which group H proposes first and one in which group L proposes first. These are limits as the rounds continue indefinitely, rather than endpoints at a finite time.

**Proposition 4 (Existence of an agenda difference).** In the example above, the limit point of the agenda in which group H proposes first in every round is $21/128 = 0.1640625$, and the limit point of the agenda in which group L proposes first is at least 0 and at most $143 \cdot 2^{-27} \approx 1.07 \times 10^{-6}$. Therefore the difference between the limits of the two speaking orders is at least $21/128 - 143 \cdot 2^{-27}$, and in particular it is larger than 0.164.

If the 7 actors of group H propose first in every round, the first proposal is accepted at $x = 1$, and the six subsequent proposals of group H are all outside the window and are vetoed, so the shared step size is reduced to 1/128. After that, no veto occurs. Conversely, if the 27 actors of group L propose first, the first proposal is accepted at $x = 0$, and the 26 subsequent proposals are vetoed, so the step size is reduced to $2^{-27}$. The limits of the two paths and their ranges are given in Proposition 4.

This difference is the difference between two fixed block agendas. It is distinguished from the agenda-composition effect (ACE, defined in 2.6.2), which takes the median over random permutations as the basis of comparison.

This result does not hold only at the single point where the first proposal exactly reaches the upper bound; in a narrow range in which the initial step size and the starting point satisfy certain conditions, the same path, in which the first acceptance is followed by six vetoes, is maintained (the example and the range are in SI-2.6). What this example shows is that an agenda difference can remain even when all actors have strict preferences and there is no grid or termination threshold, and the range of initial conditions under which the effect appears in the climate case is computed separately.

**Proposition 5 (Upper bound on the remaining distance of movement).** Suppose that the step size is multiplied by $q$ every round ($0 < q < 1$). Let the current step size be $\delta^*$, the number of proposal opportunities remaining in this round be $m$ (here $m$ is not the distance metric but the number of proposal opportunities), and the total number of proposal opportunities in one round be $n$. If each move does not exceed the step size at that time and the step size does not increase within a round, the total distance that can still be moved does not exceed the following.

$$\delta^* \left( m + \frac{nq}{1-q} \right)$$

This is the result of adding, as a geometric series, the remaining distance of movement in this round and the upper bounds on the distances of movement in the subsequent rounds. If the distance from the current position to a boundary is larger than this upper bound, that boundary cannot be reached however long the repetition continues. That is, the shared step size that has already become small can limit the capacity of later actors to move the outcome back.

Because this upper bound depends on the condition that a single move does not exceed the current step size, it is applied to the continuous comparison and is not applied as it stands to the grid algorithm, which permits a ‘minimum one-cell move’ larger than the step size. This upper bound is used to judge whether the difference between paths that differ only in the step-size adjustment rule under the same speaking order is maintained afterward.

These propositions summarize the interval property of the bargaining window and termination, and the effects of the acceptance criterion and the speaking order on the path of movement and the endpoint. On this basis, this paper changes the implementation rules under the same participation conditions and preferences and compares which rules create differences in outcomes and to whom their influence is transmitted.

## 2.6 Experimental design and evaluation indicators

### 2.6.1 Baseline specification and comparison specifications

In the baseline specification, each of the 34 actors is given one proposal opportunity per round. It is an ‘actor-symmetric’ procedure in the sense that all actors have the same proposal opportunities. The temperature target is set to $T = 1.8°C$, and the common fund $F$ is set to 1.15 times the minimum fund needed to open the bargaining window.

$$F_{\text{open}} = \min_{\beta \in \mathcal{B}} G(\beta), \quad F = 1.15\, F_{\text{open}}$$

This fund is an experimental condition, not an estimate of an amount that is appropriate as policy. It is set so that a bargaining window exists and vetoes of candidates outside the window can be observed. The minimum fund $F_{\text{open}}$ is the value computed only within the predetermined analysis domain $\mathcal{B} = [0, 0.5]$, and a specification that allows $\beta < 0$ and also resets the common fund is compared in the sensitivity analysis.

The baseline preference specification is $\varphi = 0$, which gives no additional value to carbon budget in excess of demand. If several grid points have the same maximum utility, the smallest $\beta$ is selected as the optimum. The veto criterion is VI-D, which compares with the disagreement point, and the speaking rule is P2, which repeats the initially set order. The negotiation starts at the midpoint of the window, and the distance moved is measured by the change in $\beta$. The initial step size is half the width of the window ($\lambda_0 = 0.5$). When a veto occurs, the step size is halved ($\rho = 0.5$), and when a round ends, it is further reduced to 80% of the previous step size ($\rho_r = 0.8$). Termination is decided after the round is fully completed. The spacing of the computational grid is $h = 2 \times 10^{-5}$, and the default termination threshold of the $\beta$ metric is $\varepsilon_\beta = 10^{-4}$.

The default random seed was 46. For the baseline comparison across the three distance metrics, we used seed 316 (46 + 270) to generate the same set of 500 random speaking orders for all three metrics. The number of runs and the seed of each of the other experiments are given where the experiment is reported and in the SI. In the main comparisons, the veto criterion, the speaking rule, the distance metric, the termination mode, the starting point, the way the step size is shared, the speaking rights, the treatment of indifference, or the residual-fund rule is changed while the other conditions are kept. Changing a particular rule in this way to identify its role is an ablation comparison.

Experiments that change several conditions together are also conducted separately. First, the initial step size, the round decay factor, and the veto shrink factor are each set at three levels, and a total of 27 combinations are compared. Next, the unit that determines representation and the treatment of indifferent actors are changed together. In the experiment that examines differences due to the preference structure, the total number of actors is kept at 34 while the number $k$ of actors preferring a high $\beta$ is varied from 1 to 33. For each $k$, 200 random orders are used. Sensitivity analyses that change the temperature target, the funding multiple, and the lower bound of $\beta$ are also conducted.

The block agenda that is compared with random orders is fixed so that the actors propose in descending order of their optima $\beta_i^{\mathrm{P}}$. The reverse block is set in ascending order. Among actors with the same optimum, the row order of the source data table is kept. The optima used for sorting are the values computed in the analysis domain $\mathscr{B} = [0, 0.5]$. In the block composition of the baseline specification, the optima in the extended domain $[0, 2]$ are used only to check the positions of optima outside the window and are not used to set the block order.

The large-emitter and small-emitter blocks are set in the same way, in descending and ascending order of 2024 emissions. The groups used for the loser and winner compositions are also fixed before the negotiation. An actor is classified as a ‘winner’ if its policy net benefit is positive at any one point of the baseline $\beta$ grid, and as a ‘loser’ otherwise. That is, the criterion for a winner is $\max_\beta s_i(\beta) > 0$. Within each group, the row order of the source data table is kept.

The actor data are based on the 2024 values of public data. Annual fossil $CO_2$ emissions and cumulative emissions for 1750–2024 use the country-level data of the Global Carbon Budget 2025 (Friedlingstein et al. 2026) as provided by Our World in Data. Population and nominal GDP are taken from World Bank (2026) data, and GDP is in current US dollars. The reference value of the remaining carbon budget and the initial annual emissions of the depletion pathway, $E_0 = 38.6$ $GtCO_2$, were also taken from the Global Carbon Budget 2025. The supplementation of missing data, the method of grouping countries into 34 actors, the reference values of the carbon budget by temperature target, and the emission accounting conventions are presented in SI-1.

The climate damage coefficients and the curvature of the abatement cost are calibrated values set with reference to results in the published literature (Kalkuhl and Wenz 2020; Burke et al. 2015; IPCC 2022; Black et al. 2024). The temperature of the reference pathway, in which the negotiation breaks down and current policies continue, is set to $T_{\mathrm{NA}} = 2.8$°C, on the basis of the current-policy projection of the UNEP Emissions Gap Report 2025 (UNEP 2025).

### 2.6.2 Normalization of results and two indicators

Because the width of the bargaining window differs with the experimental conditions, the final $\beta$ is converted to the relative position within the window, $x = (\beta - L)/(U - L)$, for comparison. $x = 0$ is the left end of the window and $x = 1$ is the right end. The influence of the speaking order is measured by two indicators.

First, the agenda-sensitivity index ($\mathrm{ASI}_{90}$) indicates how widely the endpoints spread across random speaking orders. It is defined as the width of the middle 90% of the outcomes, excluding the lowest 5% and the highest 5%.

$$ASI_{90} = Q_{95}[x_{\mathrm{random}}] - Q_{05}[x_{\mathrm{random}}] \tag{8}$$

Here $Q_{95}$ and $Q_{05}$ are the 95th percentile and the 5th percentile of the endpoint distribution, respectively. If $\mathrm{ASI}_{90}$ is close to 0, similar outcomes are obtained under most random orders. If it is close to 1, the outcomes spread to near both ends of the window depending on the order. However, because the indicator uses only the middle 90%, extreme outcomes that appear rarely may not be sufficiently revealed. In addition, the proportion of random runs whose endpoint lies to the right of the midpoint of the window, $P(x > 0.5)$, is reported in SI-3.9 (Table SI-13).

Second, the agenda-composition effect (ACE) indicates how much the block agenda, which gathers actors with similar preferences at the front of the order, differs from the representative outcome of the random agenda. It is defined as the absolute difference between the endpoint of the block agenda and the median of the endpoints of the random agenda.

$$ACE_{\mathrm{m}} = |x_{\mathrm{block,m}} - \mathrm{median}(x_{\mathrm{random,m}})| \tag{9}$$

$\mathrm{ACE}_m$ is always computed between outcomes that use the same distance metric $m$. The larger the value, the farther the outcome of the block agenda is from the median of the random agenda. Because the absolute value is used, it does not indicate the direction of the difference, and it is not an indicator that evaluates which outcome is more desirable.

The additional analyses that check the positions of optima outside the window and the widening of the window use the extended domain $\beta \in [0, 2]$. Before the main experiments, the computation of the bargaining window, the accept-or-veto decisions, the error bounds of the boundary search, and the Pareto improvement relations are verified automatically. The full set of settings, the pseudocode, the proofs, and the changes in results with grid refinement are presented in the SI.

# 3. Computational results and climate application

In this section, we use a computational case that combines public data for 34 countries and regions with calibrated values to examine how the final $\beta$ differs with the negotiation procedure even under the same conditions. First, we identify the initial conditions under which the agenda composition changes the outcome and the rule that creates the difference. Next, we change the veto criterion, the mode of repetition, the allocation of proposal opportunities, and the composition of preference groups and compare the results. Finally, we examine what differences the selected $\beta$ makes in the carbon budgets of countries and regions and check the scope of applicability of the results. The purpose of the analysis is not to predict the negotiating positions of actual countries but to distinguish the effects of procedural rules.

The baseline case below applies the baseline specification of Section 2.6.1 to the climate data. The temperature target of the baseline case was set to $T = 1.8$°C. With reference to the Paris Agreement goal of ‘well below 2°C above pre-industrial levels’ (UNFCCC 2015), we chose a computational condition under which procedures can be compared. At 1.5°C, the bargaining window was cut off at the boundary of the analysis domain at the baseline funding multiple, which restricted the comparison (SI-3.9).

The common fund was set to 1.15 times the minimum fund that opens the bargaining window. A margin was added to the minimum fund so that several $\beta$ satisfy the participation conditions and so that we can see which point among them the procedure selects. In this setting, the common fund is about 5.53 trillion dollars in present value over 25 years, and the computed bargaining window is $W \approx [0, 0.050]$.

The preferences, the tie-breaking rule, the starting point, and the speaking rule are the same as in the baseline specification. Under the tie-breaking rule, the ten indifferent actors take $\beta = 0$ as their representative optimum ($\varphi = 0$). All baseline runs start at the midpoint of the bargaining window and use P2, which repeats the initial speaking order. We compared the endpoints obtained from 500 different initial speaking orders. The baseline results were obtained under these conditions.

Results are expressed as the relative position $x$ within the bargaining window. $x = 0$ is the left end of the window and $x = 1$ is the right end. For readability, $\beta$ and the window boundaries are rounded where appropriate. For example, $U = 0.0496$ is sometimes shown as 0.050. Figures 2 and 10 retain 0.0496 to show the window precisely. The values of $x$, $\mathrm{ASI}_{90}$, and ACE are calculated using the unrounded window boundaries.

Figure 2 shows the acceptable ranges in panel A and the selected optima and proposal directions in panel B. Each row represents one country or regional group. The horizontal axis is the differentiation strength $\beta$ in the carbon budget allocation. At $\beta = 0$, the allocation is proportional to population. As $\beta$ increases, the fixed composite responsibility–capability index has a stronger effect on the allocation.

Acceptance depends on the benefits of avoided climate damage, abatement costs, and transfers. In panel A, green shows ranges acceptable without transfers. Blue shows ranges acceptable only with transfers under the specified transfer rule and common fund. The seven actors at the bottom require transfers to participate within the bargaining window. All actors can participate when total required transfers do not exceed the common fund $F$ (Eq. (3)). These $\beta$ values form the joint bargaining window $W = [0, 0.0496]$, shown by pale blue shading. The negotiation procedure selects a $\beta$ within this window.

Panel B enlarges the bargaining window to show the selected optima more clearly. An acceptable range shows which $\beta$ values an actor can accept, whereas an optimum shows where its policy net benefit excluding transfers is largest. An actor that requires transfers can therefore still have an optimum. Filled dots show selected optima within the window. The ten open circles identify actors whose policy net benefit is constant throughout the bargaining window. Their representative points are placed at $\beta = 0$ under the tie-breaking rule (Section 2.1). Selected optima above the window are listed in the right-hand column.

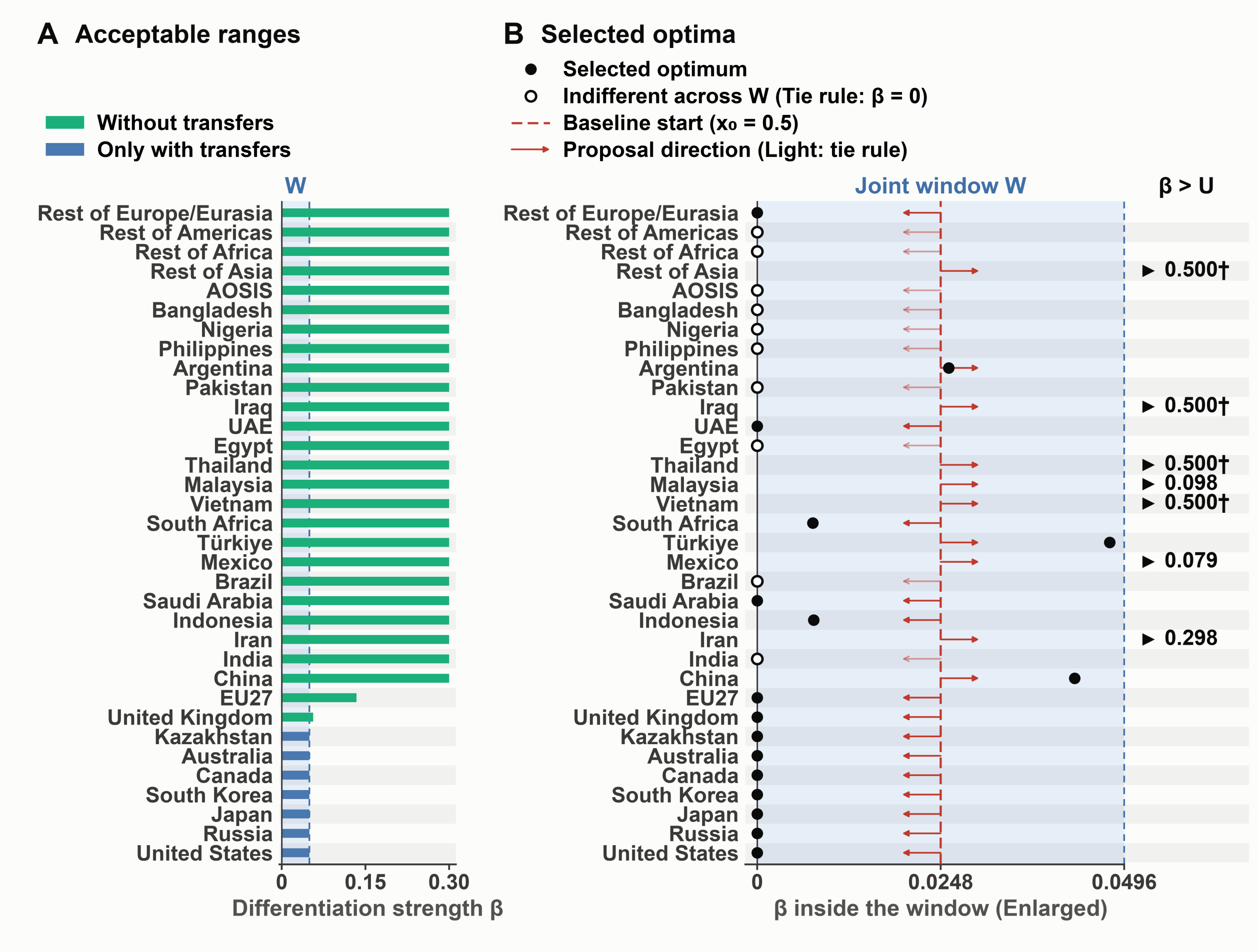

**Figure 2. Acceptable ranges, selected optima, and initial proposal directions in the baseline climate case.** Each row represents one country or regional actor, arranged in descending order of the right end of its acceptable range without transfers. Both panels use the same row order. Pale blue shading marks the joint bargaining window $W = [0, 0.0496]$. (A) Green shows ranges acceptable without transfers; blue shows ranges acceptable only with transfers under the specified transfer rule and common fund. Seven actors require transfers to participate within $W$. The display ends at $\beta = 0.30$, so longer ranges are truncated. (B) The bargaining window is enlarged. Filled dots show selected optima based on policy net benefit excluding transfers. If several $\beta$ values give an actor the same maximum policy net benefit, we select the smallest of those values. Open circles represent the ten actors indifferent throughout $W$, for whom the tie-breaking rule selects $\beta = 0$. Filled dots at $\beta = 0$ indicate strict boundary optima under the $\beta \geq 0$ constraint. The red dashed line marks the baseline starting point, $\beta = 0.0248$ ($x_0 = 0.5$). Red arrows show proposal directions toward selected optima; light red arrows show directions assigned by the tie-breaking rule to indifferent actors. Arrow lengths do not indicate step sizes. ► marks a selected optimum above $U$. Its $\beta$ value appears in the right-hand column; the triangle is not plotted at that coordinate. The label 0.500† indicates a selected optimum at the upper boundary of the analysis domain [0, 0.5]. Actor composition is given in SI-1.1.

The red dashed line marks the baseline starting point, $\beta = 0.0248$ ($x_0 = 0.5$). The arrows show the direction in which each actor would propose from this point. Red arrows point toward the selected optima. The ten light red arrows point left because the tie-breaking rule assigns $\beta = 0$ to the indifferent actors. With this rule, 24 actors propose toward lower $\beta$ and 10 toward higher $\beta$ at the starting point. The arrows show direction only: their lengths do not represent actual step sizes, and proposal directions may change as the current proposal moves.

The acceptable ranges reflect the relation between each actor’s emissions and population. The seven actors at the bottom (Kazakhstan, Australia, Canada, South Korea, Japan, Russia, and the United States) have large emissions relative to their population. Even at $\beta = 0$, their allocations fall below their reference demand. Their abatement costs exceed the benefits of avoided damage, so they have no acceptable $\beta$ without transfers within the analysis domain. Their allocation shares fall further as $\beta$ increases, and their selected optima are at the lower bound, $\beta = 0$. In contrast, the ten actors whose allocations exceed demand throughout the bargaining window, including India and Brazil, have no abatement costs and are indifferent to $\beta$ under the baseline assumption of no value for excess allocation. At the right end of the window, total transfer claims still do not exceed the common fund. Just beyond this boundary, they exceed it. Of the claims just outside the window, the United States accounts for 72%, Canada 11%, and Russia 10%.

## 3.1 Large block endpoints appear in a narrow band of initial conditions

Figure 3 shows how the influence of the agenda composition changes with the starting point and the initial step size. To check whether a large difference appears under many conditions or is concentrated in particular conditions, we changed the two values while keeping the same bargaining window and preferences. The red box is the baseline initial condition, which starts at the middle of the window and sets the initial step size to half the width of the window measured under each metric ($x_0 = \lambda_0 = 0.5$).

Figure 3A–C shows the endpoint of the block agenda in which actors preferring a high $\beta$ speak first. Under all three metrics, initial conditions producing endpoints more than 10% of the window width from the left end ($x > 0.1$) clustered in a narrow diagonal band. Under the $\beta$ metric (A), the baseline initial condition lies inside the band, and the endpoint remained at $x = 0.449$. Under the allocation metric (B) and the net-benefit metric (C), it lies outside the band, and the endpoint was $x = 0$ in both. However, in B and C as well, when the initial step size was reduced slightly from the same starting point so as to enter the band, an endpoint away from the left end appeared. The difference among the metrics at the baseline condition arose because the position of the band in which a large endpoint remains differs from metric to metric.

In Figure 3D, the red square marks the baseline starting point and initial step-size ratio (both 0.50). The number 0.447 at the right of the same row shows how far apart the two outcomes were under the $\beta$ metric. When actors who preferred a higher $\beta$ spoke first, the negotiation ended at $x = 0.449$, as shown in Figure 3A. Across 200 random speaking orders, the median endpoint was $x = 0.002$. The absolute difference between these endpoints was therefore about 0.447, or 44.7% of the bargaining window’s width. We used the same 200 random orders at all 35 initial conditions, and the median endpoint stayed near the left end of the window ($x = 0.0020$–$0.0024$). The seven orange dots on or just below the dotted line mark the conditions where the gap (ACE) exceeded 0.1. The value to the right of each orange dot gives its gap, ranging from 0.398 to 0.529. At the 28 conditions shown in gray, the gap was 0.003 or less.

In the run records, we identified the common path of the conditions in which a large endpoint remained. After the first proposal was accepted near the right end of the window ($x \approx 0.985$–$1$), proposals that crossed the boundary were vetoed six times in succession. The shared step size was halved with each veto, and only 1/64 of the initial step size remained. Because later actors moved with the reduced step size, they could not move the outcome back to the left end. In contrast, in conditions in which the first proposal was accepted but there were five or fewer vetoes, the endpoint lay near the left end ($x \leq 0.1$). The large endpoint appeared in the narrow range in which the acceptance of the first proposal and the successive vetoes combined.

Separately from Figure 3, we also examined the effects of the grid spacing and the termination criterion. Under the $\beta$ metric, we fixed the starting point at $x_0 = 0.5$ and refined only the grid while keeping the termination threshold fixed. The baseline endpoint fell from 0.449 to 0.430. One of the last two changes (0.0011) exceeded our criterion of 0.001, so we could not confirm convergence at the grid levels tested. When the grid and the termination threshold were reduced together so that moves continued down to smaller step sizes, the endpoint kept moving to the left, and we could not identify its limit. In the cross-sections tested, the endpoint inside the band was more sensitive to the numerical settings than the position and width of the band. Therefore $x = 0.449$ is a representative value obtained with the default grid and termination threshold of this study (SI-3.2–3.3).

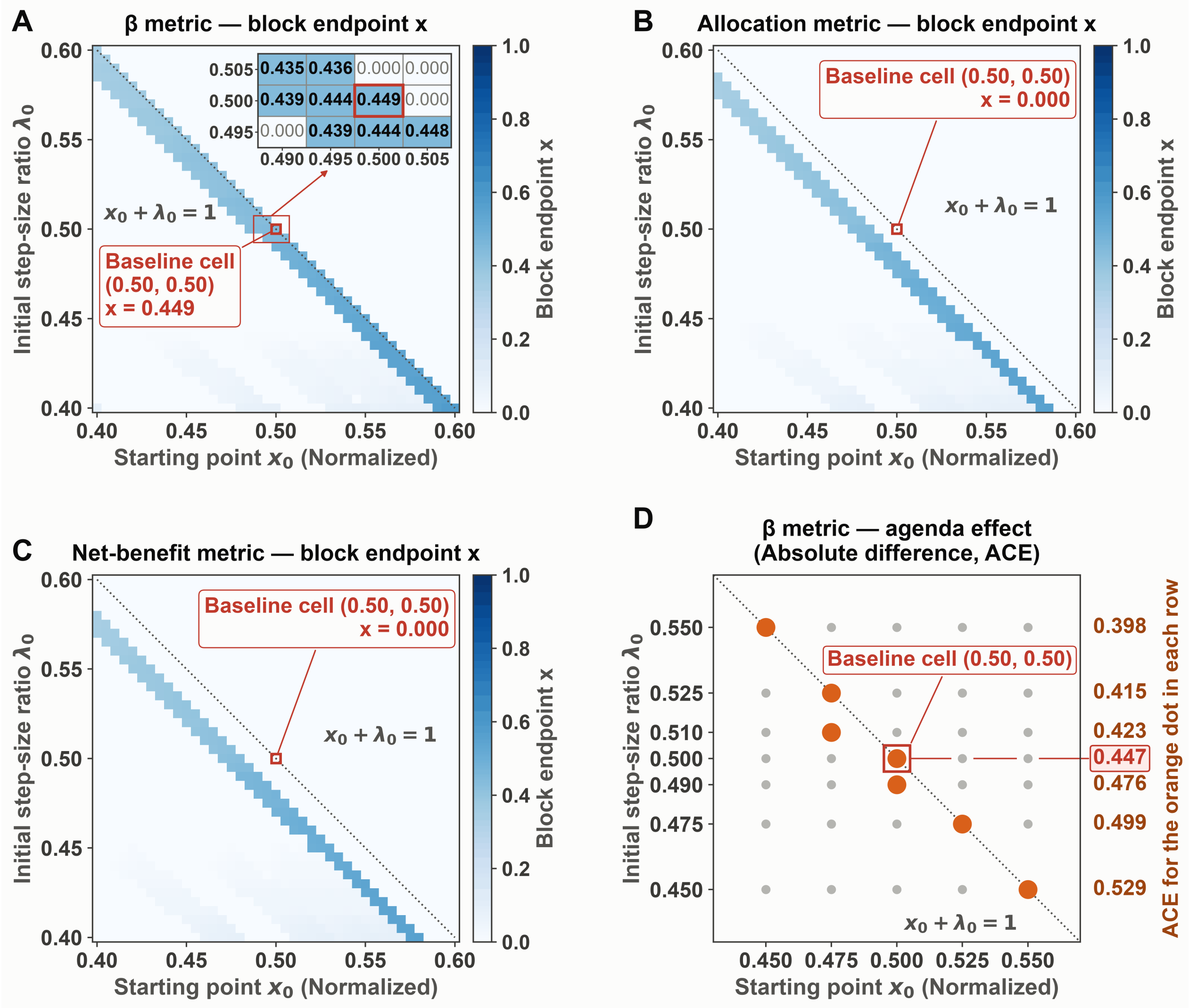

**Figure 3. Block endpoint and agenda effect by starting point and initial step size.** The red box marks the same baseline initial condition ($x_0 = \lambda_0 = 0.5$) in all panels. The horizontal axis is the relative starting point $x_0$ within the bargaining window, and the vertical axis is the ratio $\lambda_0$ of the initial step size to the window width measured under each metric. The dotted line is $x_0 + \lambda_0 = 1$. The veto criterion is VI-D, the speaking rule is P2, and termination is decided after a round is completed. (A–C) The endpoint $x$ of the block agenda in which actors preferring a high $\beta$ speak first. The darker the blue, the closer the endpoint is to the right end of the window. The starting point and the initial step size were each varied over 0.40–0.60 at intervals of 0.005, and 1,681 conditions were computed for each panel. The cells with $x > 0.1$ numbered 138 (8.2%) under (A) the $\beta$ metric, 103 (6.1%) under (B) the allocation metric, and 97 (5.8%) under (C) the net-benefit metric. These percentages are shares of the computed conditions and are not probabilities of occurrence in actual negotiations. The faint diagonal pattern below the band consists of conditions in which the endpoint remained near the left end. The inset in A enlarges the 12 cells inside the thin red frame; each cell is one run, and the number in it is the endpoint $x$. (D) The absolute difference (ACE) between the block endpoint and the median random endpoint at 35 initial conditions under the $\beta$ metric. The same 200 random speaking orders were applied to all conditions. The orange dots are the 7 conditions with a gap larger than 0.1; the number at the right of each row is the gap of the orange dot in that row. The gray dots are conditions with a gap of 0.003 or less. At the baseline initial condition, 0.449 in A is the block endpoint and 0.447 in D is the gap from the random median. The detailed settings and the run paths are presented in SI-3.1, and a figure that directly compares the two endpoints is presented in Figure SI-2.

## 3.2 The effect comes from the rule by which a failed proposal reduces the shared step size

We checked whether the large agenda effect observed in the previous section arises from the shared step-size rule. Under the $\beta$ metric of the baseline specification, the first proposal was accepted at the upper bound of the window, six boundary vetoes followed, and the shared step size was reduced to 1/64 of its initial value. When we changed the rule so that a veto reduces only the step size of the actor whose proposal was rejected, the block endpoint moved back from $x = 0.449$ to $x = 0$. When the failure of an earlier participant did not reduce the step size of later participants, the later participants were able to move the outcome back to the left end.

Table 5 shows the results of changing the candidate-handling rule to separate the role of the veto itself from that of the reduction of the step size. A vetoes proposals outside the window and reduces the shared step size. B moves a candidate outside the window to the window boundary, and reduces the shared step size if the moved candidate equals the current point and no move can be made. C moves candidates in the same way as B but does not reduce the step size upon a no-move. All three rules keep the reduction of the step size at the end of a round.

Under the $\beta$ metric in Table 5, the endpoints of A and B were both $x = 0.4488$. The six vetoes were replaced by six boundary no-moves, but the shared step size was reduced in the same way. Under the allocation and net-benefit metrics, the boundary adjustment of B led the first proposal to be accepted, and the endpoints remained at $x = 0.4367$ and 0.4355, respectively. In contrast, under C, which does not reduce the step size after a no-move, the endpoint returned to $x = 0$ under all three metrics. This comparison shows that the rule by which a failed proposal reduces the step size of all participants worked to maintain the large gap.

**Table 5. Block endpoint and number of events by candidate-handling rule**

| Distance metric | A: current rule | B: adjusted to the window boundary | C: adjusted to the window boundary; step size kept upon a no-move |
| --- | --- | --- | --- |
| $\boldsymbol{\beta}$ | 0.4488 (6/0/232) | 0.4488 (0/6/232) | 0.0000 (0/18/470) |
| **Allocation** | 0.0000 (4/0/315) | 0.4367 (0/6/232) | 0.0000 (0/18/471) |
| **Net benefit** | 0.0000 (4/0/317) | 0.4355 (0/6/232) | 0.0000 (0/18/472) |

Note: The first number in each cell is the block endpoint $x$, and the numbers in parentheses are the counts of vetoes/no-moves/accepted moves. A no-move is the case in which the candidate adjusted to the boundary equals the current point. The common settings are the baseline initial condition $x_0 = \lambda_0 = 0.5$, VI-D, P2, round-complete termination, $\rho = 0.5$, $\rho_r = 0.8$, $h = 2 \times 10^{-5}$, and the termination threshold $\varepsilon = 10^{-4}$ in terms of $\beta$. A is the result of the baseline specification. The endpoints of 500 random speaking orders, computed separately, had the same summary statistics under all three rules, with a median of 0.002 and an $\mathrm{ASI}_{90}$ of 0.006. Under the $\beta$ and allocation metrics, the endpoints compared order by order were also the same. Only under the net-benefit metric, in one of the 500 permutations, B differed from A and C by one grid cell, that is, by about 0.0004 in $x$.

We also checked whether this difference would disappear if the negotiation continued. In a continuous model with strict preferences and no grid or termination threshold, the answer depended on who proposed first. When the group preferring a higher $x$ proposed first, the position under the shared step size stayed about 0.164 away from the positions under a proposer-specific step size and under a rule with no additional reduction after a failure, and the remaining moves could not close this gap (Proposition 5; SI-3.6). When the group preferring a lower $x$ proposed first, all three rules led to positions close to 0.

Figure 4A shows how the block endpoint changes with the step-size settings. Under each distance metric, we compared 27 specifications that combine the initial step size, the round decay factor, and the veto shrink factor. In the condition that keeps 70% of the previous step size after a veto ($\rho = 0.7$), the endpoint was $x = 0$ under all three metrics. In contrast, when only 30% of the step size was kept after a veto ($\rho = 0.3$), the block endpoint lay in the right half of the window in seven of the nine combinations under the $\beta$ metric and in three of the nine under each of the other two metrics. Under the conditions tested, a rule that reduces the step size sharply after a veto limited the room for movement of later participants and could allow the influence of earlier moves to persist.

Figure 4B shows where the negotiation ended as the common fund increased. At each funding level, participants who preferred a higher $\beta$ spoke first. The light bars, read on the right axis, count the participants whose most preferred $\beta$ lay beyond the right end of the bargaining window. The red and green lines, read on the left axis, show where the block endpoint fell within the window. The red line shows the result when a step is measured by the change in $\beta$. The green line shows the result when a step is measured by the change in carbon budget allocations.

At the two lowest funding levels, 1.02 and 1.05 times the minimum fund needed to open the window, the red line stayed near the right end ($x = 0.93$ and 0.97). At 1.15 times the minimum, the red line was near the middle ($x = 0.449$), while the green line was at the left end ($x = 0$). At 1.25 times the minimum and at every higher level tested, both lines were at $x = 0$, the population-proportional allocation. A larger fund widened the range of allocations that everyone could accept. Fewer proposals crossed the boundary and were rejected, so the shared step size shrank less often. Even though participants who preferred a higher $\beta$ still spoke first, later speakers kept enough step size to move the proposal back to the population-proportional allocation.

In these results, the proposer-specific step size and the expansion of the fund reduced the agenda effect in different ways. The proposer-specific step size prevented the failure of one participant from reducing the step size of other participants as well, and the expansion of the fund reduced the boundary vetoes themselves.

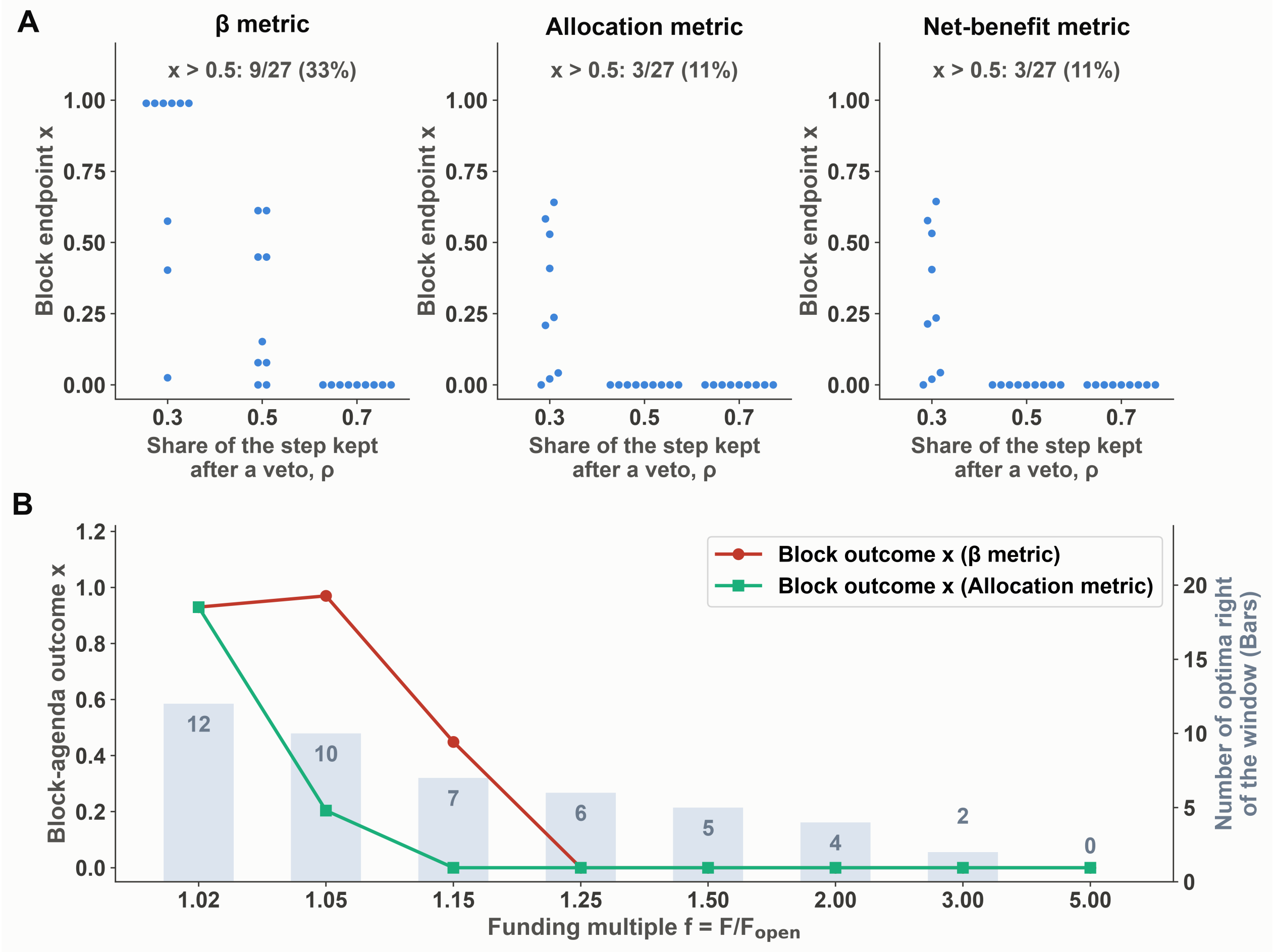

**Figure 4. Changes in the block-agenda outcome with the step-size settings and the common fund.** (A) Comparison with the step-size settings changed. The three small panels are the $\beta$, allocation, and net-benefit metrics, respectively. The horizontal axis is the fraction of the step size kept after a veto, comparing 30% kept ($\rho = 0.3$), 50% kept ($\rho = 0.5$), and 70% kept ($\rho = 0.7$). The vertical axis shows the block endpoint $x$, and a higher value is closer to the right end of the bargaining window. Each dot is one specification, and each column contains 9 results that combine 3 levels of the initial step size and 3 levels of the round decay factor. To avoid overlapping of the dots, only their horizontal positions were spread slightly. The fraction and percentage at the top indicate the cases with $x > 0.5$ among all 27 specifications of each metric. (B) Comparison with the common fund changed. The horizontal axis shows the funding multiple $f$, defined relative to the minimum fund required to open the window. The tested values of $f$ are displayed at equal distances along the axis, although their numerical intervals are unequal. The lines are the block endpoints under the $\beta$ and allocation metrics and are read on the left vertical axis. The light bars are the number of actors whose optimum lies outside the bargaining window on the right and are read on the right vertical axis; they are distinguished from the actual number of vetoes. In the comparison of fund expansion, the bargaining window and the optima were recomputed in the analysis domain [0, 2], and the block order was set according to those optima. The detailed settings and values are presented in the summary table in SI-3.17.

### 3.3 The influence of the starting point differs with the veto criterion and the residual-fund rule

We checked whether the starting point of the negotiation also affects the final outcome. We compared the results of five starting points under different veto criteria and examined whether the same results appear when the way the residual fund is paid is changed.

Figure 5A shows whether the starting point affected the outcome under VI-D, which compares each new proposal with the disagreement outcome. Each row shows one starting point. The gray diamond marks where the negotiation began, and the blue dot marks the median final $\beta$ over 500 random speaking orders. All five blue dots lie at the same position, close to zero. The blue label at the lower left reports a comparison made one speaking order at a time. We held the order fixed and ran the negotiation from each of the five starting points. All five runs ended at the same $\beta$. This held for each of the 500 orders tested. Thus, for a given speaking order, changing the starting point did not change the final allocation.

Figure 5B shows the results under VI-S, which compares each new proposal with the current proposal. The horizontal axis shows the starting $\beta$, and the vertical axis shows the median final $\beta$. On the dashed diagonal line, the two are equal. The five purple dots show what happened when only the minimum transfers needed for participation were paid and the remaining fund was left unused. From each starting point, no move could make anyone better off without making someone else worse off. Every run therefore stayed where it began. This is the absorbing state described in Proposition 3.

In Figure 5B, compare the middle purple dot with the orange square directly below it. They have the same horizontal position because both cases began with the same carbon budget allocation, at the midpoint of the window ($\beta = 0.0248$). The acceptance criterion was also the same.

What changed was how the remaining fund was used. When it was left unused, no move met the acceptance criterion, so the initial allocation stayed in place. Sharing the remaining fund equally, by population, or by emissions allowed the proposal to move. Under each of these three rules, the median final $\beta$ was zero. The orange square shows this common result. Both cases began with the same allocation. In one, the initial allocation stayed in place. In the other, the median outcome was the population-proportional allocation of the carbon budget ($\beta = 0$).

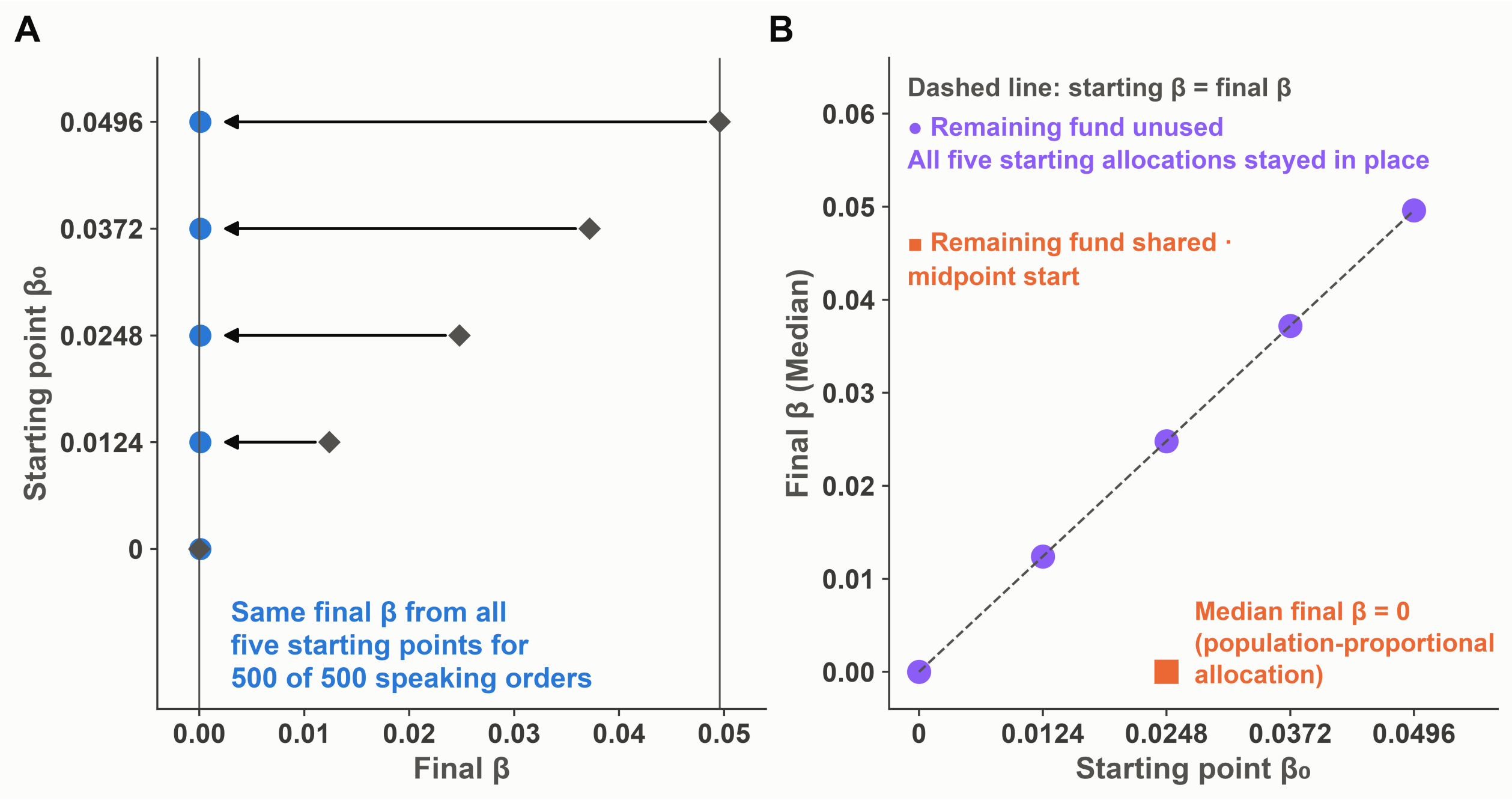

**Figure 5. Influence of the starting point by veto criterion and treatment of the residual fund.** (A) VI-D, which compares with the disagreement outcome. The horizontal axis is $\beta$, and the five starting points are shown separately on the vertical axis. ◆ is the starting point, and ● is the median of the endpoints of 500 random orders run from each starting point. The arrow indicates the move from the starting point to the median, and the band indicates the 5–95th percentile range of the endpoints. Within the same speaking order, the endpoints of the five starting points all coincided. (B) VI-S, which compares with the current proposal. The horizontal axis is the starting point $\beta_0$, and the vertical axis is the median of the endpoint $\beta$. The purple dots are the results without using the remaining fund, and they lie on the dashed line $y = x$, on which the starting point and the endpoint are the same. The orange ■ is the common median endpoint ($\beta = 0$) of the three specifications in which the remaining fund is divided equally, in proportion to population, and in proportion to emissions, from the baseline starting point. The results of checking the existence of Pareto-improving alternatives at all grid points inside the window are presented in SI-3.7.

### 3.4 Repetition reduces the influence of random orders but leaves the influence of the agenda composition

We checked whether repeating the proposal opportunities reduces the difference in outcomes due to the speaking order. First we compared random orders with agendas that place a particular group at the front, and then we changed the way speaking opportunities are allocated and the conditions of the bargaining window to examine whether the effect of repetition is maintained.

Figure 6A compares the spread of the endpoints across random orders under the four speaking rules. Under P1, each actor has only one proposal opportunity and the procedure ends. Its $ASI_{90}$ was 0.775 for the 500 random speaking orders of Figure 6A. With five further sets of 500 orders it was 0.865–0.960, and 0.960 when the 2,500 endpoints were pooled (Table SI-13). In contrast, under P2–P4, which repeat the proposal opportunities, it fell to 0.006–0.010 and changed little between sets of orders. Under the conditions tested, the influence of the randomly determined order decreased greatly over several rounds.

Figure 6B compares six agenda compositions under P2, which repeats the initial order each round. The first two pairs of bars show what happened when participants spoke in order of their selected optima, from highest to lowest $\beta$ or from lowest to highest. With high $\beta$ first, the first proposal was accepted at the right end of the window. The next six proposals went beyond that boundary and were vetoed. Each veto cut the step size in half for everyone. Later speakers could move the proposal only partway back to the left, and it ended at $x = 0.449$ ($\beta \approx 0.022$).

With low $\beta$ first, the first proposal was accepted at the left end. Participants who preferred a higher $\beta$ then moved the proposal close to the right end, and six of their proposals crossed the upper boundary and were vetoed, the same number as in the high-$\beta$-first order. Later speakers moved the proposal back to the left, and it ended at $x = 0.643$ ($\beta \approx 0.032$), to the right of the high-$\beta$-first endpoint. The other four orders gave priority to large emitters, small emitters, or participants classified as losers or winners in the model. All four ended near the left end of the window. In Figure 6A, repeated turns reduced the spread of outcomes across random speaking orders. Figure 6B shows that even with repeated turns, placing participants who favor similar values of $\beta$ first can still change the final allocation.

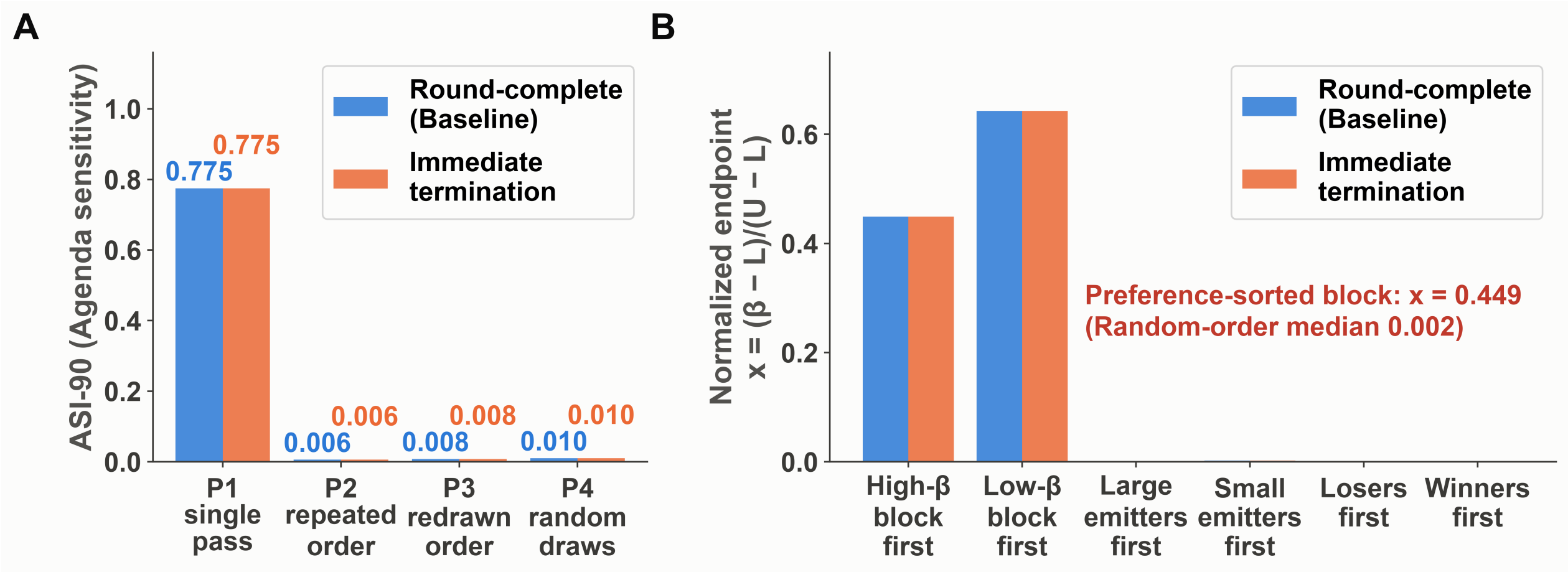

**Figure 6. Reduction of order sensitivity through repetition and the remaining effect of the agenda composition.** (A) Comparison of the speaking rules. The horizontal axis is P1–P4, and the vertical axis is the width of the middle 90% of the endpoint distribution across random orders ($ASI_{90}$). The lower the bar, the smaller the spread of the endpoints. The two colors indicate round-complete termination and immediate termination. The number above each bar is the $ASI_{90}$ for 500 random speaking orders. Under P1, the value varied between sets of random orders (SI-3.9). (B) Comparison of the agenda compositions. The horizontal axis is the six compositions, and the vertical axis is the endpoint $x$. ‘High-$\beta$ block first’ and ‘low-$\beta$ block first’ are the block and the reverse block, which arrange all 34 actors in descending and ascending order of their optima, respectively. In the six compositions shown, the results of the two termination rules coincided (SI-3.8).

Figure 7A shows the results of changing the basis on which speaking opportunities are divided. The $ASI_{90}$ under uniform speaking rights was 0.006, and it was also small, 0.012, when proposers were drawn in proportion to population. However, when they were drawn in proportion to emissions, it rose to 0.865. Under the condition in which proposal opportunities are concentrated on a small number of large emitters, the endpoints spread over a wide range of the window depending on the list of proposers drawn initially. The results differed with the basis on which the opportunities are allocated.

In this comparison, the population-weighted and emission-weighted specifications draw one round of proposers at the outset and repeat that same list in every round. They therefore differ from procedures that draw a new list each round. Even when the same weights are used, the actual composition of proposal opportunities differs depending on whether the initial list is repeated or drawn again each time.

Figure 7B shows the results of changing the temperature target and the funding multiple. When the temperature target changes, the carbon budget, the participation utility, and the minimum required fund that opens the bargaining window also change. When the multiple of the common fund was changed relative to the minimum required fund of each temperature target, $ASI_{90}$ decreased as the multiple increased for the tested temperature targets of 1.7–2.0°C. The initial step-size ratio in this comparison is $\lambda_0 = 0.25$.

In these results, repetition reduced the variation due to random orders but could not eliminate the influence of the agenda composition. The stabilizing effect of repetition also differed with the way speaking opportunities are allocated and the conditions of the bargaining window.

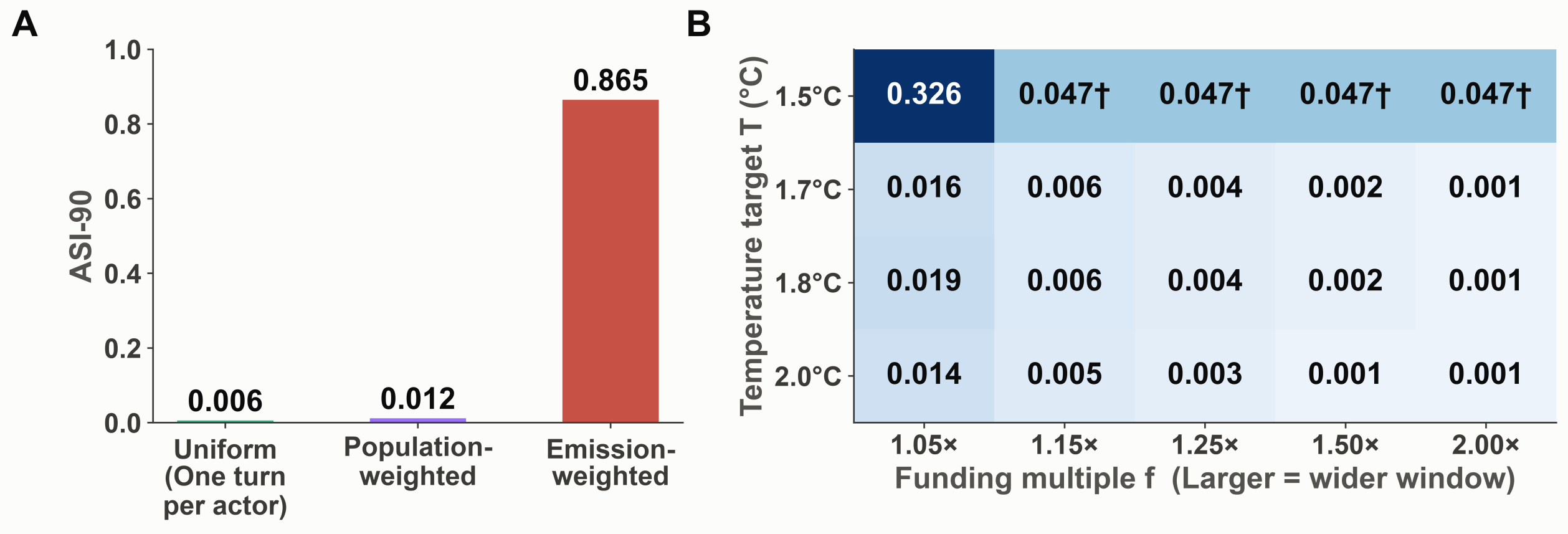

**Figure 7. Order sensitivity by allocation of speaking opportunities and conditions of the bargaining window.** (A) Comparison of the allocation of speaking opportunities. The horizontal axis is uniform, population-weighted, and emission-weighted speaking rights, and the vertical axis is $ASI_{90}$. In the population-weighted and emission-weighted specifications, the list of proposers drawn initially with the corresponding weights is repeated every round. (B) Comparison of the temperature target and the funding multiple. The horizontal axis $f$ is the multiple of the common fund relative to the minimum required fund computed for each temperature target, and the vertical axis is the temperature target $T$. The color of each cell indicates $ASI_{90}$, and a darker color means a larger spread of the endpoints. † marks specifications in which the bargaining window was cut off at the boundary of the analysis domain. The initial step-size ratio is $\lambda_0 = 0.25$. The comparison at the baseline initial step size $\lambda_0 = 0.5$ is presented in Table SI-14, and the extreme outcomes outside the middle 90% range are presented in SI-3.9.

## 3.5 The allocation of proposal opportunities and the treatment of indifference change the endpoint

We examined the effects on the outcome of who receives proposal opportunities and how the opportunities received are used. In particular, we compared the case in which indifferent actors, whose policy net benefit is the same anywhere in the bargaining window, continue to propose with the case in which they skip their proposal turns. For this purpose, we changed only the way proposal opportunities are allocated and the treatment of indifference while keeping the same bargaining window and preferences. In this study, we consider the allocation of speaking opportunities as one aspect of procedural justice. In climate negotiations, procedural justice includes parties’ ability to participate in and influence decisions (Klöck et al. 2025).

Proposal opportunities were allocated by three criteria. ‘Actor-symmetric’ gives every actor one opportunity, and ‘population-proportional’ selects actors with larger populations with higher probability. ‘Direction-balanced’ gives the same number of opportunities to the side that raises $\beta$ and the side that lowers it. Here population-proportional is a criterion for dividing proposal opportunities and is distinguished from the rule that allocates the carbon budget in proportion to population at $\beta = 0$.

The treatment of indifference was applied to the ten actors whose policy net benefit is the same across the whole bargaining window. Under the baseline tie-breaking rule, these actors propose toward $\beta = 0$ despite being indifferent (Section 2.1). Under abstention, they retain their veto rights but skip their proposal turns.

Table 6 shows the results of five specifications that combine the two rules. We compare the four combinations of two opportunity rules (actor-symmetric and population-proportional) and two treatments of indifference (proposals under the baseline tie-breaking rule and abstention). We also include direction-balanced opportunities with proposals under the baseline tie-breaking rule as a fifth specification. In all specifications, one round is 34 proposal opportunities, and the list of proposers is set anew every round. They therefore differ from P2 of the baseline specification, which repeats the initial list. Under population-proportional, 34 draws are made, so the same actor can be selected several times or not at all. A turn on which an actor abstains is not reassigned to another actor but is counted as used, and the round decay is applied after the 34 opportunities have passed.

With proposals under the baseline tie-breaking rule, the median endpoint was $\beta \approx 0$ under both actor-symmetric and population-proportional opportunities. With abstention, the median shifted to $x = 0.097$ ($\beta = 0.0048$) under actor-symmetric opportunities and to $x = 0.859$ ($\beta = 0.0426$) under population-proportional opportunities. The separate direction-balanced specification had a median of $x = 0.322$ ($\beta = 0.0160$). The largest shift occurred when population-proportional opportunities were combined with abstention.

**Table 6. Endpoints under five combinations of the allocation of proposal opportunities and the treatment of indifference**

| Specification | Allocation of proposal opportunities | Treatment of indifferent actors | Median of the final $\beta$ | Median of $x$ [5–95th percentile] |
| --- | --- | --- | --- | --- |
| Actor-symmetric | Once to every actor | Propose toward $\beta = 0$ | $\approx 0$ | 0.002 [0.000, 0.006] |
| Actor-symmetric + abstention | Once to every actor | Skip the proposal turn | 0.0048 | 0.097 [0.063, 0.125] |
| Population-proportional | Drawn with probability proportional to population | Propose toward $\beta = 0$ | $\approx 0$ | 0.002 [0.000, 0.008] |
| Population-proportional + abstention | Drawn with probability proportional to population | Skip the proposal turn | 0.0426 | 0.859 [0.713, 0.867] |
| Direction-balanced | The same number of opportunities to the side that raises $\beta$ and the side that lowers it | Propose toward $\beta = 0$ | 0.0160 | 0.322 [0.283, 0.394] |

Note: These are the results of 500 runs per specification under the same bargaining window and preferences, and they are the same data as in Figure 8A. The brackets are the 5–95th percentile range of the endpoint distribution and are not confidence intervals. $x = (\beta - L)/(U - L)$ is the relative position within the window, where 0 is the left end and 1 is the right end.

Direction-balanced is a separate comparison specification that does not include the combination with abstention. Among actors that are not exactly indifferent across the whole window, the selected optima lie to the left of the midpoint of the window for 14 actors and to the right for 10. The remaining 10 actors are exactly indifferent across the window. Assigning them to the left under the baseline tie-breaking rule gives 24 on the left and 10 on the right. One actor is selected from each of the two groups so that proposal opportunities are assigned in a balanced way.

Figure 8A shows how the position and the spread of the endpoints change when abstention is applied. The rightward move due to abstention was larger under population-proportional than under actor-symmetric. Under the baseline tie-breaking rule, indifferent actors propose toward $\beta = 0$ when selected. Abstention removes the leftward moves generated by these proposals. Under the conditions tested, this change, combined with the population-proportional draw, moved the endpoint far to the right.

The 5–95th percentile range of the endpoint distribution was also wider under population-proportional + abstention. Under the population-proportional draw, not only the speaking order but also the number of times each actor is selected varies. This variation, together with the configuration of proposals that remains after abstention, was reflected in the spread of the outcomes.

Figure 8B shows the differences that the median $\beta = 0.0426$ of population-proportional + abstention makes in the carbon budgets of the countries. Compared with the population-proportional allocation at $\beta = 0$, the allocation of the United States decreases by about 3.3 $GtCO_2$ and that of India increases by about 2.4 $GtCO_2$. The choice of proposal opportunities and of the treatment of indifference led to a substantial difference in allocation within the model.

This comparison shows that even under the same preferences and fund, combinations of the two procedural rules select different endpoints. The reference result of $\beta \approx 0$ is also a value obtained under the baseline tie-breaking rule. To judge the fairness of the five specifications, one must consider, together with these differences in outcomes, which principle of representation and which treatment of indifference to adopt.

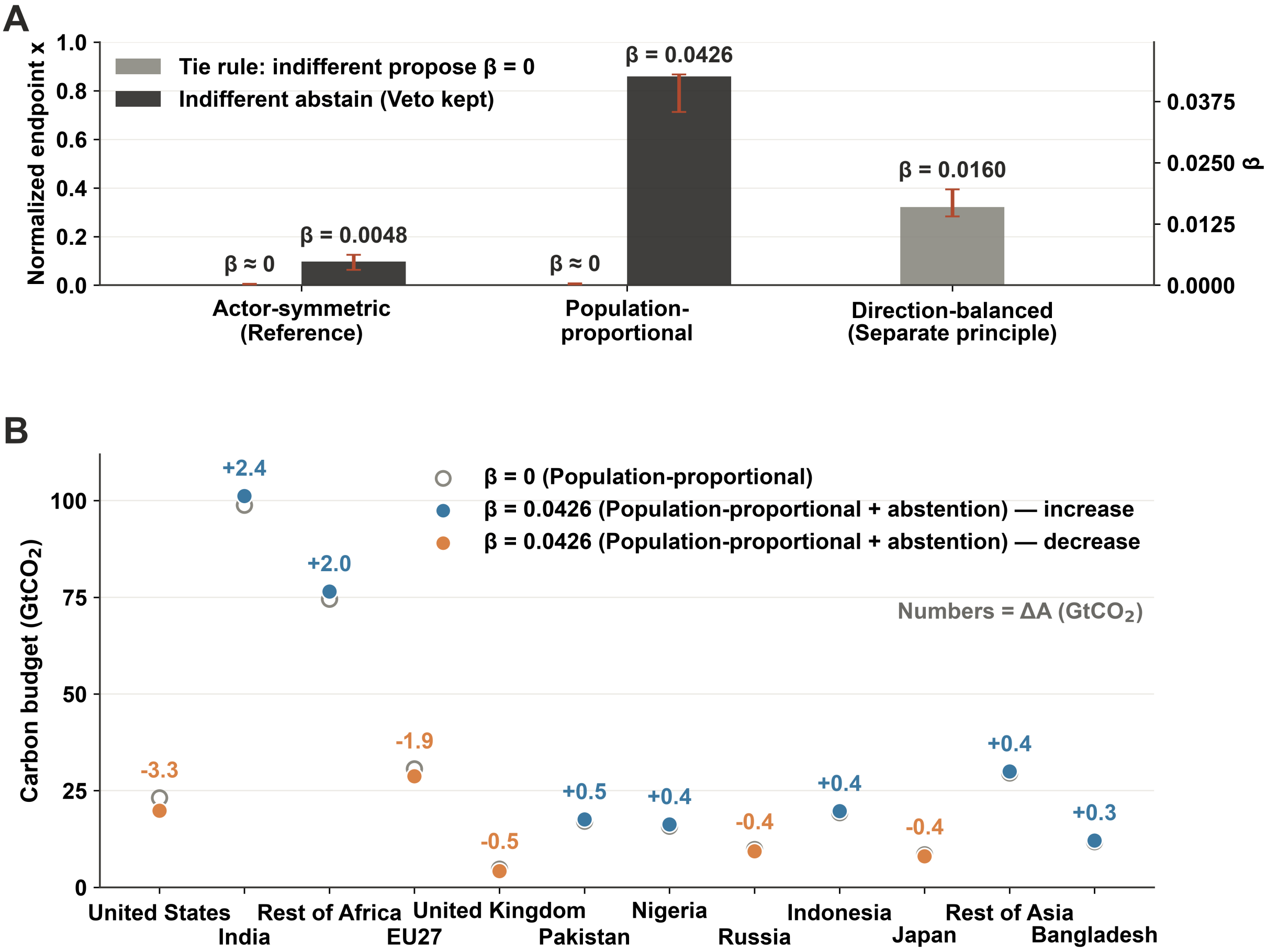

**Figure 8. Effects of the allocation of proposal opportunities and the treatment of indifference on the endpoint and the carbon budget.** (A) Comparison of the endpoints of the five procedural combinations. The horizontal axis is the way proposal opportunities are allocated, the vertical axis is the median of the endpoint $x$, and the right scale is the corresponding $\beta$. Gray is the case in which indifferent actors propose toward $\beta = 0$ according to the tie-breaking rule, and black is the case in which they skip their proposal turns. The vertical lines are the 5–95th percentile range of the endpoint distribution. Direction-balanced is a separate comparison computed only with proposals under the baseline tie-breaking rule, and all values are presented in Table 6. (B) Difference in allocation under population-proportional + abstention. The carbon budgets computed at $\beta = 0$ and at the median $\beta = 0.0426$ of population-proportional + abstention are compared. The 12 actors with the largest absolute change in allocation $|\Delta A|$ are shown. Open dots are the allocations at $\beta = 0$ and filled dots are those at $\beta = 0.0426$, and the unit of the vertical axis is $GtCO_2$. The detailed definitions are presented in SI-3.10.

### 3.6 Scope of applicability with respect to the composition of preference groups and the calibrated values

Figure 9 shows how the effect of speaking order changes with the size of the two preference groups. We used a simple model with 34 actors. The horizontal axis shows the number $k$ who prefer a higher $\beta$. The rest prefer a lower $\beta$. For example, at $k = 11$, 11 actors want to move the proposal to the right and 23 want to move it to the left. We varied $k$ from 1 to 33. For each group size, we tested 200 random speaking orders and one order in which the actors who preferred a higher $\beta$ spoke first. Each order was repeated in later rounds.

In both panels of Figure 9, the bargaining window runs from $x = 0$ to $x = 1$. What changes is where the two groups want to end up. In Figure 9A, each group wants to reach its own end of the window. Once the proposal reaches that end, the group has no reason to go farther, so no proposal crosses the boundary. In Figure 9B, each group wants to go a little farther. We placed the preferred points (optima) at $x = -0.1$ and 1.1, one-tenth of the window width beyond each end. A proposal can therefore cross a boundary. When it does, it is vetoed and the step size for everyone is reduced.

The upper blue curves in Figure 9 show how widely the final positions varied across the 200 random speaking orders. In Figure 9A, the blue curve has a sharp peak at 17 versus 17. Even when both groups have the same number of turns, their moves need not cancel out. For example, if the proposal is already at the right end, a speaker who prefers that end cannot move it farther, but a speaker who prefers the left end can move it back. At 17 versus 17, the middle 90% of the final positions spanned 87% of the window ($ASI_{90} = 0.870$). With 16 or fewer actors on the right, $ASI_{90}$ was at most 0.012. With 18, it fell to 0.012. In Figure 9B, the peak was wider. An early veto could shorten the steps available to later speakers, so the order made a large difference even at 16 versus 18 or 18 versus 16.

The lower red curves in Figure 9 show where the negotiation ended when the actors who preferred a higher $\beta$ spoke first. Compare the two open circles. In both cases, the 11 actors who wanted to move right spoke before the 23 who wanted to move left. In Figure 9A, the 23 could move the proposal all the way back to the left end ($x = 0$). In Figure 9B, early proposals crossed the right boundary and were vetoed. Each veto shortened the step for everyone. By the time the 23 spoke, they could move the proposal only a short distance back. It ended near the right end ($x = 0.954$). The group sizes and speaking order were the same in both cases. What changed was how far the later speakers could still move.

After the simple model in Figure 9, we returned to the climate case and varied the discount rate, damage estimates, and abatement costs. The gap between the high-$\beta$-first outcome and the median outcome under random orders became smaller in cases where the bargaining window widened and fewer actors had preferred points outside it. A large gap sometimes reappeared when the window was narrow. Its size also depended on the starting point, the initial step size, and which proposals were accepted or vetoed along the way. SI-3.13 gives the full results, including changes in the share of the fund that reaches recipients and cases in which no bargaining window opened.

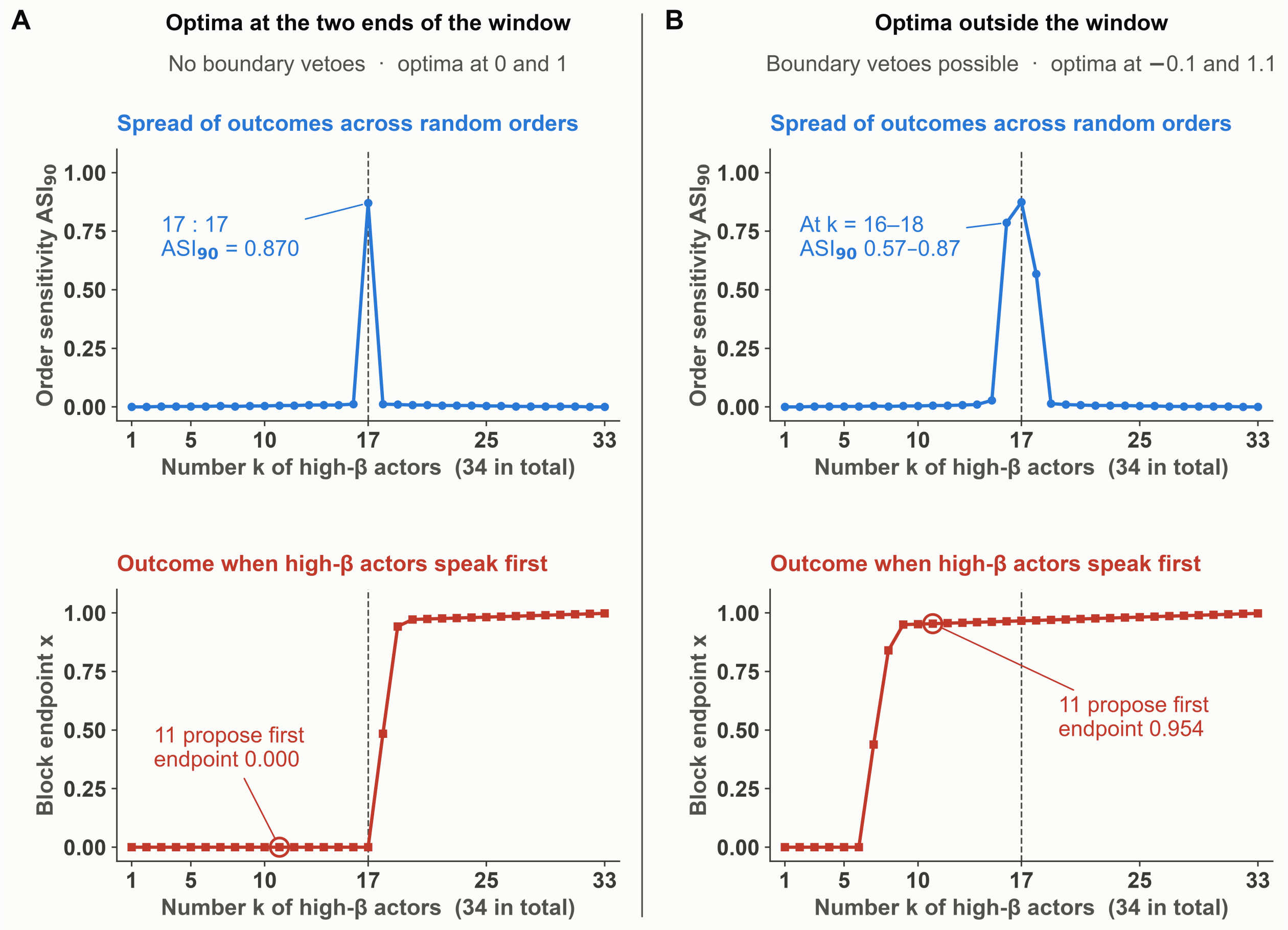

**Figure 9. Negotiation outcomes by the size of the preference groups and boundary vetoes.** The horizontal axis is the number $k$ of actors preferring a high $\beta$ among all 34, and the rest prefer a low $\beta$. The vertical dotted line is the case in which the two groups have 17 actors each. (A) Left column: the case without boundary vetoes. The optima of the two groups are at the two ends of the bargaining window, $x = 0$ and 1. (B) Right column: the case in which boundary vetoes are possible. The optima of the two groups are outside the window, at $x = -0.1$ and 1.1. The upper blue curves are $ASI_{90}$ computed with 200 random speaking orders, and a higher value means a larger spread of the endpoints. The lower red curves are the endpoint $x$ of the block agenda that places the actors preferring a high $\beta$ first. 0 is the left end of the window and 1 is the right end. The open circle marks the case in which the 11 actors preferring a high $\beta$ propose before the other 23. The full settings of the experiment are presented in SI-3.12.

## 3.7 The substantive meaning of the endpoint in the allocation of the carbon budget

We examined what differences the $\beta$ selected by the negotiation procedure makes in the carbon budgets and the required abatement of the countries. The total budget of the baseline case is 554.7 $GtCO_2$, and the block agenda that places the actors preferring a high $\beta$ first selected $\beta^* = 0.0223$. Inserting this value into Eq. (1) determines the allocation of each country and region. The derivation of the total budget is presented in SI-1.3.

Table 7 shows the reference demand, the selected allocation, and the change in allocation relative to the population-proportional allocation. First, comparing the reference demand with the allocation gives the required abatement of each actor. The reference demand $D_i$ is the cumulative demand of the stylized 2026–2050 reference pathway and does not mean a forecast of actual emissions or the abatement targets of the countries. If the allocation is smaller than the reference demand, the shortfall is the minimum required abatement in the model.

China is allocated about 96 $GtCO_2$ against a demand of about 293 $GtCO_2$, and its required abatement ratio is about 67%. The United States is allocated about 21 $GtCO_2$ against a demand of about 117 $GtCO_2$ and must abate about 81.7%. Conversely, for 11 of the 34 actors, including India, Indonesia, and the Rest of Africa, the allocation exceeds the reference demand, and no additional abatement is required in this model.

The last column of Table 7 shows the allocations that changed with the choice of $\beta$ when the total budget is kept the same. When the population-proportional allocation ($\beta = 0$) is replaced by the allocation at the block endpoint ($\beta^* = 0.0223$), the allocations of the United States and the EU27 decrease by 1.80 $GtCO_2$ and 1.01 $GtCO_2$, respectively, and the allocations of India and the Rest of Africa increase by 1.25 $GtCO_2$ and 1.06 $GtCO_2$, respectively. Because the total budget is the same, the changes in the allocations of all actors sum to 0.

**Table 7. Reference demand, final allocation, and difference in allocation due to the choice of $\beta$ (unit: $GtCO_2$, 2026–2050)**

| Actor | Reference demand $D_i$ | Allocation $A_i(\beta^*)$ | Difference relative to demand | Difference in allocation relative to $\beta = 0$, $\Delta A_i$ |
| --- | --- | --- | --- | --- |
| Rest of Africa | 15.8 | 75.6 | +379% | +1.06 |
| India | 76.2 | 100.1 | +31% | +1.25 |
| Indonesia | 19.4 | 19.5 | +1% | +0.21 |
| Rest of Asia | 33.5 | 29.8 | −11% | +0.20 |
| South Korea | 13.9 | 3.5 | −75% | −0.07 |
| Iran | 18.9 | 6.3 | −67% | +0.03 |
| Saudi Arabia | 16.5 | 2.3 | −86% | −0.06 |
| Japan | 23.0 | 8.2 | −64% | −0.20 |
| EU27 | 57.9 | 29.7 | −49% | −1.01 |
| Russia | 42.5 | 9.6 | −77% | −0.22 |
| United States | 117.1 | 21.4 | −82% | −1.80 |
| China | 293.3 | 96.1 | −67% | +0.06 |
| Total of the other 22 actors | 164.9 | 152.7 | −7% | +0.55 |
| **Total of all 34 actors** | **892.9** | **554.7** | **−38%** | **0.00** |

Note: $\beta^* = 0.0223$. The ‘difference relative to demand’ is $[A_i(\beta^*) - D_i]/D_i$; a positive value means that the allocation is larger than demand, and a negative value means that it falls short. $\Delta A_i = A_i(\beta^*) - A_i(0)$ is the difference from the population-proportional allocation. The 12 actors with the largest reference demand are shown in descending order of the difference between allocation and demand, and the other 22 are presented as a total. The sum of all $\Delta A_i$ is 0. Because the computation was performed with the values before rounding, slight differences can arise in the sums of the displayed values.

When the two ends of the bargaining window are compared, the difference in allocation becomes larger. Moving from the left end to the right end, the allocations of India and the Rest of Africa increase by 2.7 $GtCO_2$ and 2.3 $GtCO_2$, respectively, and those of the United States and the EU27 decrease by 3.8 $GtCO_2$ and 2.2 $GtCO_2$, respectively. Even within the same bargaining window, which $\beta$ is selected affects the share of each actor. In some specifications in which the fund is tighter, the block endpoint lay near the right end. The full comparison of the two ends of the window is presented in Table SI-17.

Such a choice of allocation is possible when a bargaining window in which all can participate is open. Table 8 examines whether the same fund can open the bargaining window when the benefits of avoided damage are realized later. In the baseline calibration, these benefits increase gradually and reach their full modeled level in 2051 ($t = 25$). If this time is delayed to 2076 and 2101, the present value of the avoided damage decreases by about 17% and 30%, respectively. As the benefit that participants obtain becomes smaller, the common fund required to satisfy the participation conditions of all increases.

In Table 8, the case in which the fund is fixed and the case in which it is reset must be distinguished. When the baseline fund of 5.527 trillion dollars was kept, in the two scenarios in which the realization of the benefits is delayed the fund fell short of the minimum required amount and the bargaining window did not open. In contrast, when the minimum required fund of each scenario was recomputed and 1.15 times that amount was provided, the bargaining window opened. The latter is a comparison in which the fund was increased to secure a range in which participation is possible, and the block endpoint selected by the procedure within it differed from scenario to scenario.

**Table 8. Minimum required fund and bargaining window by the timing of avoided-damage benefits (monetary unit: trillion dollars in 2026 present value)**

| Year of full realization | Minimum required fund $F_{open}$ | Surplus or shortfall relative to the baseline fund 5.527 | Bargaining window at the baseline fund | Result when the fund is reset to $1.15 \cdot F_{open}$ |
| --- | --- | --- | --- | --- |
| 2051 | 4.806 | +0.721 | [0, 0.0496] | 5.527; block $x$ 0.449 |
| 2076 | 5.809 | -0.282 | None | 6.680; window width 0.0558, block $x$ 0.435 |
| 2101 | 6.661 | -1.134 | None | 7.660; window width 0.0433, block $x$ 0.822 |

Note: The realized fraction of the benefits of avoided damage is $\min(t/\tau, 1)$, and $t = 0$ is 2026. The minimum required fund is computed from the net benefit that reflects the abatement cost for 2026–2050 and the avoided damage up to 2200. The block endpoint was computed under the $\beta$ metric after re-sorting by the optima of each scenario, and the actual order was the same as the baseline block. The common fund $F$ is assumed to be provided from outside, and the cost of contributions by country is not included in the participation utility.

Figure 10 connects the negotiation procedure and the allocation result of the baseline case in a single run. A shows the run conditions, and B shows the position of $\beta^* = 0.0223$ selected by the procedure. C1 shows the reference demand and the selected allocation, and C2 shows the share that changed from the population-proportional allocation. C1 and C2 are separated in order to distinguish the abatement required under the selected allocation from the allocation of each country that changed with the choice of $\beta$.

The difference is clear for the United States. In C1, the required abatement ratio of the United States is about 81.7%, but an abatement of about 80.2% is required even under population-proportional division. The −1.80 $GtCO_2$ in C2 is the change in the United States’ allocation when $\beta^*$ is selected instead of $\beta = 0$. This reduction corresponds to an increase of 1.53 percentage points in the required abatement ratio. The increase for the EU27 is 1.75 percentage points. In this case, the median endpoint across random agendas is close to $\beta = 0$. C2 therefore also approximates the allocation difference between the block agenda and the median random outcome.

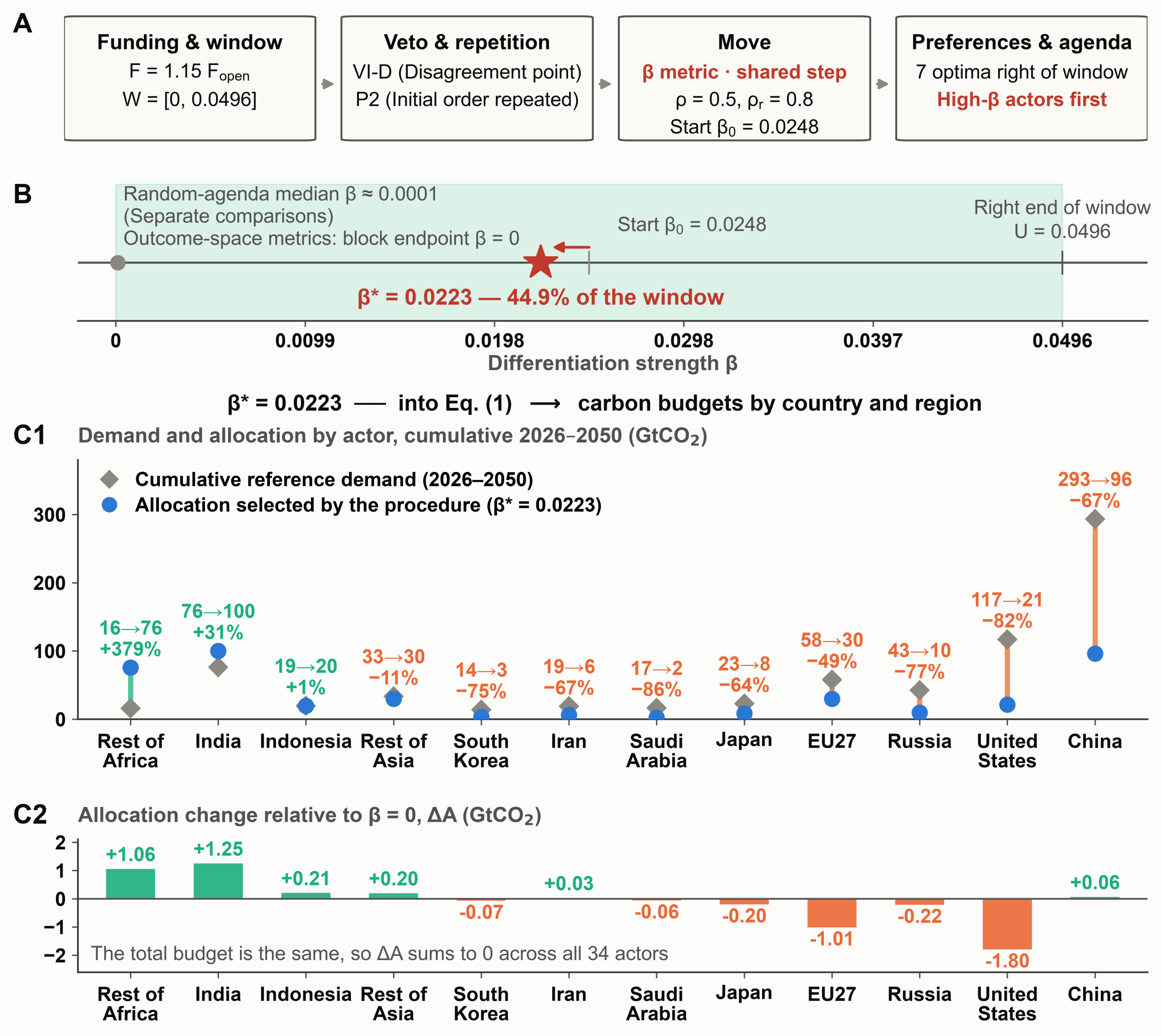

**Figure 10. The baseline block run, from the procedural rules to the selection of $\beta$ and the allocation of the carbon budget.** (A) Run conditions. This is the block agenda that places the actors preferring a high $\beta$ first under the baseline fund specification. The 7 actors whose optimum lies outside the window on the right speak first. (B) The selected endpoint. $\beta^* = 0.0223$ is marked with ★ in the bargaining window [0, 0.0496]. This position is about 44.9% of the window width away from the left end. Six boundary vetoes alone reduced the shared step size to 1/64 of its initial value. Over the whole run, 232 moves were accepted. Because the step size had been reduced, however, the later actors aiming for $\beta = 0$, including those that propose $\beta = 0$ under the baseline tie-breaking rule, could not move the outcome back to the left end. (C1) Reference demand and allocation. ◇ is the cumulative demand $D_i$ of the reference pathway, and ● is the allocation $A_i(\beta^*)$ at $\beta^*$. The labels show reference demand → allocation ($GtCO_2$) and the difference between allocation and reference demand as a percentage of reference demand. The 12 actors with the largest reference demand are shown in descending order of $A_i(\beta^*) - D_i$. Orange marks an allocation smaller than demand, for which abatement is needed; green marks an allocation at least as large as demand, a surplus. A surplus is not a forecast of additional emissions. The reference demand of all 34 actors is about 893 $GtCO_2$, and the total of the allocated budgets is 554.7 $GtCO_2$. (C2) Difference in allocation due to the choice of $\beta$. This is $\Delta A_i = A_i(\beta^*) - A_i(0)$, which compares the population-proportional allocation with the allocation at the block endpoint when the total budget is kept the same. A positive value is a share that increased relative to the population-proportional allocation, and a negative value is a share that decreased. The values are presented in Table 7.

### 3.8 Sensitivity and scope of applicability

In the baseline climate case, the negotiation ended at different allocations depending on whether actors who preferred a higher $\beta$ spoke first or the speaking order was chosen at random. Would the two outcomes still differ if we changed the assumptions? To answer this question, we varied what actors value, how much funding is available, and how the procedure is implemented. We measured the effect of speaking order by ACE, the absolute gap between the endpoint under the high-$\beta$-first order and the median endpoint under random orders. Both endpoints are measured relative to the width of the bargaining window.

The largest change came from how actors value an allocation that exceeds their demand. In the baseline case ($\varphi = 0$), ten actors receive enough to meet their demand throughout the window. An additional allocation gives them no further benefit. They therefore have no preference among the options in the window, and the tie-breaking rule directs them to propose toward $\beta = 0$. We first kept these preferences and changed only what the actors did on their turn. They could abstain, stay at the current proposal when it was already among their best options, or propose in a random direction. Under the baseline initial conditions, veto criterion (VI-D), speaking rule (P2), and $\beta$ metric, the gap remained large. Across these treatments and the baseline rule, ACE ranged from about 0.45 to 0.63. We then gave the excess allocation a positive value ($\varphi = 0.01$). All ten actors now strictly preferred a higher $\beta$. Both the high-$\beta$-first order and random orders led to outcomes near the right end, and ACE fell below 0.003 under all three distance metrics. We kept the window and the way step sizes were measured fixed so that this comparison captured the change in preferred points and proposal directions. Changing what these actors wanted had a much larger effect on the gap than changing what they did when they were indifferent (SI-3.15 and SI-3.16).

A second question was whether the large gap depended on excluding negative values of $\beta$. We first allowed negative $\beta$ and kept the fund at its original amount. The gap remained large under the $\beta$ metric (ACE = 0.403). We then recalculated the minimum fund needed to open a bargaining window over the wider range of $\beta$ and provided 1.15 times that amount. The entire window now lay below zero, and ACE fell to 0.02–0.03. Thus, allowing negative $\beta$ still left a large gap when the fund was held fixed. The smaller gap appeared when we also reset the fund, which changed the range of allocations open to negotiation (SI-3.17).

The remaining checks help explain why the final allocation can change. Changing how total demand was distributed across actors changed both their preferences and the bargaining window. Changing the weights in the equity index changed the $\beta$ each actor preferred. Changing how a step was measured changed where proposals landed and which ones were vetoed. When we changed how the emissions pathway was calculated over time, we also recalculated the minimum fund, so both the carbon budget and the amount of funding changed. Finally, in four cases we compared the high-$\beta$-first order using the $\beta$ metric and the baseline initial conditions. We set the grid spacing and the termination threshold to the same fractions of each window’s width. Even at this common precision, the four cases ended at substantially different points. The baseline result therefore tells us when speaking order can matter. How much it matters depends on what the actors want, which allocations the fund makes possible, and how the rules allow the negotiation to move among them (SI-1.3, SI-3.17, and SI-3.18).

# 4. Discussion and conclusion

In this study, we developed a computational version of Walter Isard’s Veto-Incremax and applied it to the allocation of a carbon budget among 34 countries and regions. We used Boltzmann fair division to place different ways of dividing the same total budget on a single axis. We combined historical responsibility for emissions and ability to pay into an equity index. Participants then negotiated the value of $\beta$, which determines how strongly this index affects the allocation. At $\beta = 0$, the budget is divided in proportion to population. As $\beta$ increases, the allocation shifts in favor of participants with lower historical responsibility and lower ability to pay. Transfers from a common fund made it possible to reach allocations that everyone could accept or widened the range of such allocations. We call this range the bargaining window. Even within the same window, the final allocation depended on who spoke first and whose step size was reduced after a veto.

In the baseline case, the negotiation began at the middle of the window. We measured the size of each step by the change in $\beta$, and all participants shared the same step size. When participants who preferred a higher $\beta$ spoke first, the first proposal was accepted at the upper end of the window. The next six proposals crossed that boundary and were vetoed. Each veto reduced the step size even for those who had yet to speak. Participants who preferred a lower $\beta$ then moved the proposal to the left. The negotiation ended 44.9% of the way across the window from the left end ($x = 0.449$), slightly to the left of its starting point. With the same speaking order, the negotiation reached the population-proportional allocation at the left end when each veto reduced only the proposer’s step size. A separate continuous model with strict preferences also showed that, under the shared step-size rule, differences between speaking orders can persist even when everyone speaks once per round (Proposition 4). Giving everyone the same number of turns can therefore leave participants with different opportunities to change the proposal.

The population-proportional allocation provides a point of comparison for what this outcome meant for each country. In the baseline case with a shared step size, when participants who preferred a higher $\beta$ spoke first, the United States received 1.80 $GtCO_2$ less and India received 1.25 $GtCO_2$ more than under the population-proportional allocation. US reference demand exceeded its allocation in both cases, so the smaller budget increased the emissions cuts required of the United States by the same amount. The model thus shows whose share changes under a given rule and by how much. To judge which allocation is fairer, one must also consider how much weight to give historical responsibility and ability to pay, and how to share the opportunity to change the proposal.

The outcome also depended on what participants used as the basis for accepting a new proposal. In the model, participation utility is the policy net benefit plus the effect of financial transfers. Under VI-D, each participant compares the utility of the new proposal with the utility they would receive if negotiations broke down. The proposal can be accepted if everyone would be at least as well off as under disagreement. Under VI-S, each participant compares the new proposal with the current one. Everyone’s participation utility must stay the same or rise, and at least one participant’s utility must rise. When only the minimum transfers needed for participation were paid, no move met this condition, and the negotiation stayed at its starting point. From the same starting point, a move acceptable to everyone became possible when the remaining fund was shared equally, in proportion to population, or in proportion to emissions. The size of the fund helped determine which allocations everyone could accept. The way the remaining fund was shared affected whether participants could move from the current proposal to another allocation within that range.

We drew on two principles of Isard’s Veto-Incremax (Isard 1968). Every participant has a veto, and the parties seek a compromise in small steps. In the original procedure, each participant states the largest change they will consider on each policy issue. The smallest of these limits becomes the common limit for that issue (Isard and Smith 1982, 86–89). This was the basis for our use of a shared step size. We set separate rules for whose step size to reduce after a veto, how much to reduce it in the next round, and when to end the negotiation. Chung (2003) examined how participants reach a compromise by making concessions in policy areas that matter less to them. Here we examined how the rule applied after one participant’s proposal is vetoed changes what the next participant can propose. Park et al. (2012) argued that the participating countries should agree on the value of $\beta$ in Boltzmann fair division. This study provides a procedure by which they can reach one value and shows how the rules of that procedure affect each country’s share.

The effect of speaking order depended on where the negotiation began and how large a step participants could take at the start. We measured step size by the change in $\beta$ and tested 35 combinations of starting point and initial step size. For each combination, we compared the endpoint reached when participants who preferred a higher $\beta$ spoke first with the median endpoint under random speaking orders. The gap exceeded 10% of the window width in seven cases. These seven cases lay within a narrow band of starting points and initial step sizes. The endpoint reported above, 44.9% of the way across the window, was obtained with the baseline grid and termination threshold. When we tested finer grids of $\beta$ values, we could not confirm that the endpoint converged to a single value.

The outcome also changed with participants’ preferences. In the baseline case, ten participants received enough to meet their demand at every point in the bargaining window. An additional allocation gave them no further policy net benefit. We kept the baseline starting point and initial step size and changed only how these ten participants used their turns. With their preferences fixed, a large gap remained between the endpoint reached when participants who preferred a higher $\beta$ spoke first and the median endpoint under random speaking orders (SI-3.15). When we gave an allocation in excess of demand a small positive value ($\varphi = 0.01$), all ten came to prefer a higher $\beta$. From the same starting point and with the same initial step size, the median endpoint under random speaking orders also moved close to the upper end of the window when the step size was shared. The gap between the two outcomes nearly disappeared. With these preferences, the spread of outcomes across the random speaking orders also depended on the step-size rule. The endpoints were more widely spread when each proposer had a separate step size than when all participants shared one (SI-3.16).

Applying this model to actual climate negotiations calls for a closer look at how the fund is raised and what strategies participants use. First, we held the equity index fixed and assumed that the common fund was provided from outside. If countries contribute to the fund, their net benefit from a given carbon allocation will depend on how much they pay. Including these costs could change the range of allocations everyone can accept. Second, participants in the model propose moves toward the allocations they prefer. In actual negotiations, they may link issues, form coalitions, or use a veto to seek a concession. Negotiation records could help researchers identify proposals made at similar stages of the talks, some of which were accepted and others vetoed. Researchers could then compare the size of the change proposed by the next speaker in each case and trace which alternatives remained under discussion.

Isard and Smith (1980) described the search for a procedure suited to a conflict as situation–procedure matching. Before choosing a procedure, parties to a climate negotiation could hold the total carbon budget and the common fund fixed. They could compare each country’s allocation when participants who prefer a higher $\beta$ speak first with its allocation at the median endpoint under random speaking orders. They could then repeat both calculations with the same speaking orders, reducing only the proposer’s step size after a veto, to see whether the differences in country allocations narrow. The method could also be applied to other negotiations in which the allocation options can be placed on a common scale, such as the division of water among regions during a drought. We hope this study helps negotiating parties see how much each participant can change a proposal when their turn comes and choose together the rules that best suit their situation.

# Acknowledgments

This paper is dedicated to Professor Walter Isard (1919–2010). The starting point of the procedure is his Veto-Incremax, and the starting point of the allocation is the joint research with him (Isard and Park 2009; Park et al. 2012). When I first heard about this procedure from him, I did not fully understand its meaning. This was because I did not know how to translate the ‘small steps’ he spoke of into concrete computation. Only long afterward did I decide to set the size of those steps myself in multilateral carbon budget negotiations and to compute how the outcome changes with the negotiation rules. This paper is that belated answer, and a small first step added to the teaching he left.

This work was supported by the Ministry of Education of the Republic of Korea and the National Research Foundation of Korea (NRF-2026S1A5B5A16005080).

The author used Claude for coding assistance and English-language editing. The author reviewed the manuscript and computational results, approved submission, and takes full responsibility for the work.

# Data and code availability

The data and code used in this study are available from the corresponding author upon reasonable request.

# How Negotiation Rules Shape Carbon Budget Allocations:

## A Computational Version of Isard’s Veto-Incremax Using Boltzmann Fair Division

## - Supplementary Information (SI) -

**Ji-Won Park[1]***

[1]School of Business Administration and Economics, University of Ulsan, Ulsan, Republic of Korea

* Corresponding author: Ji-Won Park. Email: jp429@cornell.edu

This Supplementary Information explains how we calculate and check the results for the carbon budget negotiations among 34 countries and regions.

- SI-1 describes the data and assumptions used to calculate each actor’s allocation at a given $\beta$ and any transfer it needs to participate.
- SI-2 explains which parts of Isard’s original procedure we use, which rules we add, and how the negotiation proceeds. It also gives the proofs.
- SI-3 shows how the outcome changes when we vary conditions such as the starting point, the speaking order, or the rule for adjusting the step size after a veto.
- SI-4 describes the checks we made before running the main experiments, including how we checked the boundaries of the bargaining window and the decisions to accept or reject proposals.

Figure SI-1 shows the two stages of the calculation. First, we find the range of $\beta$ values for which the common fund can cover the transfers needed for all actors to participate. This range is the bargaining window. We then apply the negotiation rules to find the final $\beta$ within that window.

Unless otherwise indicated, the following baseline specification is used. The temperature target is $T = 1.8°C$, the common fund is 1.15 times the minimum required fund ($F = 1.15\ F_{\text{open}}$), and the bargaining window is $W = [0, 0.0496]$. The veto criterion is VI-D, the speaking rule is P2, and termination is decided after a round is completed. The starting point and the initial step-size ratio are $x_0 = \lambda_0 = 0.5$, the veto shrink factor is $\rho = 0.5$, and the round decay factor is $\rho_r = 0.8$. The grid spacing is $h = 2 \times 10^{-5}$, the termination threshold in terms of $\beta$ is $\varepsilon\beta = 10^{-4}$, and the default random seed is 46. The conditions changed in each experiment and the number of runs are given in the corresponding section.

The position of an outcome is expressed as the relative position within the bargaining window, $x = (\beta - L)/(U - L)$. $x = 0$ is the left end and $x = 1$ is the right end, and in the baseline specification $\beta = 0.0496\mathrm{x}$. We use two indicators to distinguish the effects of speaking order. $\mathrm{ASI}_{90}$ is the 5–95th percentile width of the endpoint distribution obtained from random speaking orders and indicates how widely the outcomes spread. ACE is the absolute difference between the block endpoint and the median random endpoint and indicates how far the outcome of placing a particular group first lies from the representative outcome of the random agenda.

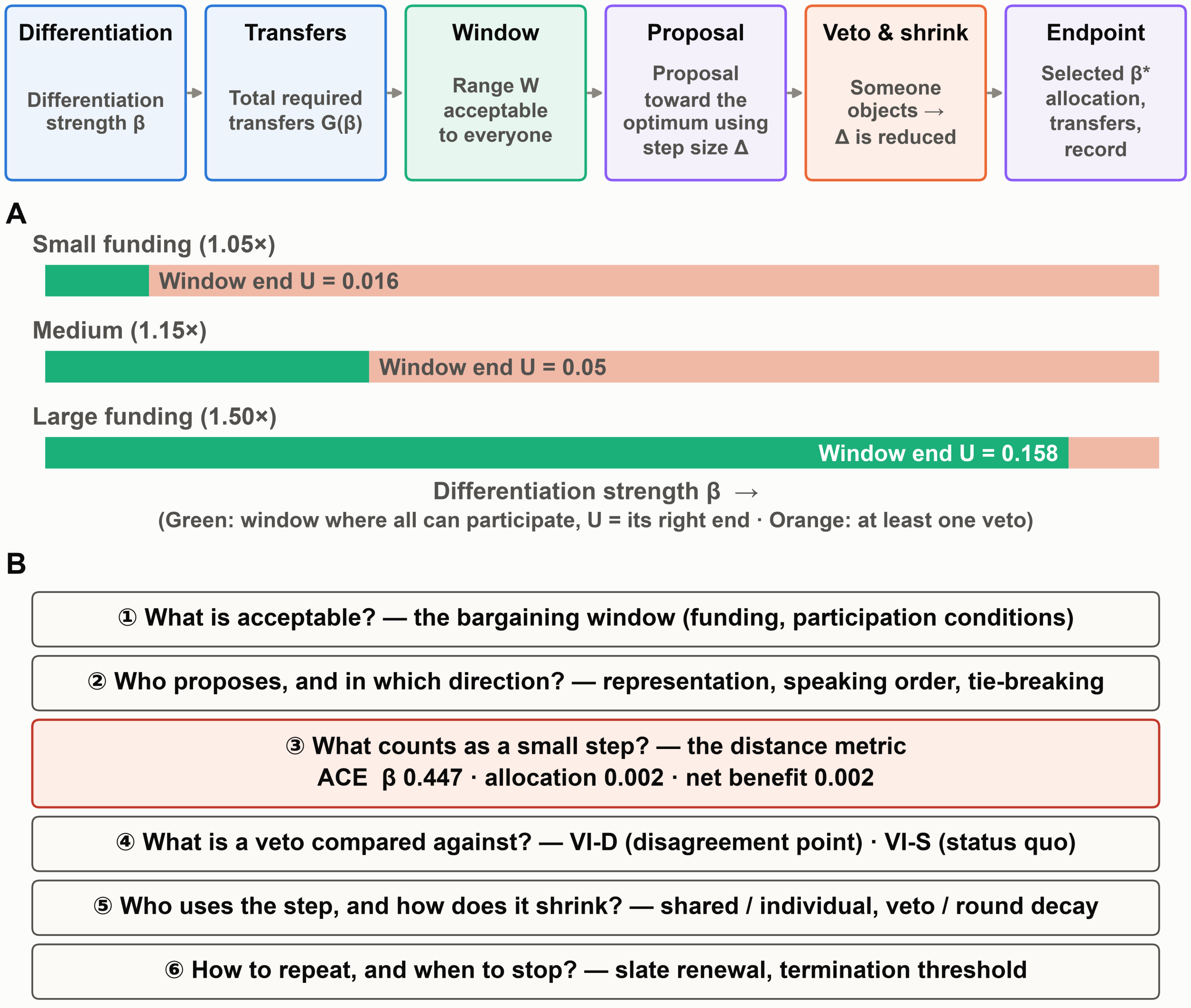

**Figure SI-1. Computation of the bargaining window and selection of the endpoint by the negotiation procedure.** The bargaining window $W$ consists of candidates $\beta$ for which the total required transfers $G(\beta)$ do not exceed the common fund $F$. The negotiation starts inside this window and determines the endpoint by repeating proposals, acceptances and vetoes, and adjustments of the step size. (A) At each funding level, the green bar extends from $\beta = 0$ to the upper bound $U$ of the bargaining window. As the common fund increases, $U$ moves to the right. Orange marks proposals above $U$ that at least one actor would veto. (B) The six procedural choices needed for computation and the agenda effect that appeared under each distance metric at the baseline initial condition.

# SI-1. Data and model

## SI-1.1 Composition of the actors (supplements main text Section 2.6.1 and Figure 2)

The negotiation involves 28 individual countries and 6 collective actors that group several countries, 34 actors in total. The individual countries were selected from among the top emitters of fossil $CO_2$ in 2024. The collective actors are the EU27, AOSIS, the Rest of Asia, the Rest of Africa, the Rest of Americas, and the Rest of Europe/Eurasia.

The composition was arranged so that no country is counted twice. The EU27 is the total of the 27 member states of the European Union, and the member states are not included again as individual actors. The United Kingdom is a separate actor. AOSIS groups all 39 official member states of the Alliance of Small Island States, including the Cook Islands, and these countries were excluded from the other regional groups. A ‘Rest of’ region is the total of the remaining countries and territories in that region that are not included in an individual actor, the EU27, or AOSIS. The remaining countries and territories of Oceania other than Australia and the AOSIS members (such as New Zealand) were included in the Rest of Asia. Greenland is included in the Rest of Americas for emissions, population, and GDP.

The sum of the emissions of the 34 actors matches the portion of world total emissions attributed to countries, that is, world total emissions excluding international aviation and shipping. Bunker emissions from international aviation and shipping are not assigned to any actor, and the related accounting treatment is explained in SI-1.3. The totals of population and GDP include estimates that supplement missing data and are therefore approximate. The method of supplementation is presented in Table SI-1.

In the model, each collective actor has one veto. Its members may take different positions in actual negotiations. SI-3.12 keeps the 34 actors fixed and varies the sizes of the preference groups.

## SI-1.2 Data dictionary and input data (supplements main text Section 2.6.1)

Table SI-1 summarizes the meaning and units of the data used in the computation, the data sources, and the treatment of missing values. Emissions, population, GDP, and cumulative emissions use public data. The damage coefficients and the abatement-cost curvature coefficients are calibrated values set by the researcher with reference to the literature, and the basis for their assignment is explained in SI-1.4.

**Table SI-1. Items, units, data sources, and treatment of missing values of the input data**

| Column name | Meaning | Unit | Data source and basis | Treatment of missing values |
| --- | --- | --- | --- | --- |
| actor | Name of the negotiating actor | — | Constructed by the author (SI-1.1) | — |
| E2024_Mt | Fossil $CO_2$ emissions in 2024 | Mt/yr | Country-level fossil emissions of the Global Carbon Budget 2025 (Friedlingstein et al. 2026), as processed by Our World in Data (2025) | Data are available for all actors, so there is no separate treatment of missing values |
| POP_M | Population | million persons | World Bank (2026), 2024 value of WDI indicator SP.POP.TOTL. Accessed: 2026-07-31 | For Taiwan, we used 23.4 million, the 2024 value in the World Economic Outlook database of October 2026 (International Monetary Fund 2026). Niue, which is not a World Bank member and has a population of about 2 thousand (United Nations 2024), was assigned a population value of 0 for aggregation. This does not mean that its actual population is 0; the effect on the total is negligible. For the Cook Islands, also a non-member, we used the UN population estimate for 2023 (about 14 thousand; see the note below the table). |
| GDP_T | Nominal GDP in current US dollars | trillion US dollars | World Bank (2026), 2024 value of WDI indicator NY.GDP.MKTP.CD. Accessed: 2026-07-31 | For the 4 economies without a 2024 value (the Channel Islands, Greenland, the Isle of Man, and San Marino), we substituted the 2023 value. For the 6 countries without a 2024 value in the World Bank data (Cuba, North Korea, Syria, Yemen, Eritrea, and South Sudan), we used the 2024 GDP at current prices in US dollars from the National Accounts Estimates of Main Aggregates (United Nations Statistics Division 2026). For Taiwan, we used the 2024 GDP in the Statistical Yearbook of the Republic of China 2025 (DGBAS 2026, Table 39). For the Cook Islands, see the note below the table. GDP for each collective actor is the sum for its constituent countries. |
| CUM_Gt | Cumulative fossil $CO_2$ emissions, 1750–2024 | Gt | Country-level cumulative fossil emissions of the Global Carbon Budget 2025, as processed by Our World in Data (2025) | No separate treatment of missing values |
| gamma_pctGDP_perC | GDP damage rate per 1°C rise in temperature | %/°C | Calibration parameter. The values assigned by country, the literature values taken as the reference, and the assignment rule are presented in SI-1.4. | — |
| b_mac | Abatement-cost curvature coefficient | — | Coefficient assigned by the author around the reference value 1. The arithmetic mean is 0.90 and the GDP-weighted mean is 1.09. The relative multiples by income group in the IMF working paper were used as a reference (SI-1.4). | — |

Note: The population of the Cook Islands, which is not a World Bank member, was supplemented with the 2023 estimated population of 14,244 in the version of the 2024 revision of the UN World Population Prospects provided by Our World in Data (United Nations 2024). Its reference year therefore differs from that of the 2024 population of the other actors. GDP is about US$410 million, obtained by converting the 2024 nominal GDP of 684.2 million New Zealand dollars reported by the Cook Islands Statistics Office (2025) into

US dollars (SI-1.4). Emissions and cumulative emissions use the country-level data of Our World in Data (2025) and are 0.08 Mt in 2024 and 2.68 Mt cumulatively for 1750–2024, respectively. The data of the Cook Islands are included only in the AOSIS total and are reflected in the AOSIS row of Table SI-2. For Niue and the 7 small territories without 2024 GDP data (American Samoa, Gibraltar, Guam, Saint Martin, the Northern Mariana Islands, the British Virgin Islands, and the United States Virgin Islands), GDP was treated as 0 in the aggregation. This does not mean that the actual GDP of these territories is 0.

Table SI-2 gives the computational input values obtained by aggregating these data into the 34 actors. Population and GDP use 2024 values in principle, and missing values were supplemented according to the rules in Table SI-1. $\gamma_i$ and $b_i$ in the last two columns are the damage coefficient and the assigned abatement-cost curvature coefficient, respectively.

**Table SI-2. Computational input values of the 34 actors**

| Actor | E2024 (Mt) | Population (million) | GDP (trillion US$) | Cumulative $CO_2$ 1750–2024 (Gt) | $\gamma_i$ (%GDP/°C) | $b_i$ |
| --- | --- | --- | --- | --- | --- | --- |
| China | 12289.037 | 1408.975 | 18.73 | 285.087 | 0.5 | 0.7 |
| United States | 4904.12 | 340.004 | 29.298 | 434.867 | 0.3 | 1.3 |
| India | 3193.478 | 1450.936 | 3.761 | 66.073 | 1.2 | 0.6 |
| Russia | 1780.524 | 143.67 | 2.186 | 122.808 | -0.1 | 0.9 |
| Japan | 961.867 | 123.975 | 4.19 | 69.612 | 0.35 | 1.5 |
| Iran | 792.631 | 91.568 | 0.475 | 21.811 | 0.7 | 0.8 |
| Indonesia | 812.22 | 283.488 | 1.396 | 17.42 | 1.0 | 0.7 |
| Saudi Arabia | 692.134 | 35.3 | 1.254 | 19.02 | 0.8 | 0.9 |
| South Korea | 583.679 | 51.751 | 1.875 | 20.708 | 0.35 | 1.4 |
| Canada | 533.34 | 41.262 | 2.27 | 35.644 | 0.0 | 1.3 |
| Brazil | 483.012 | 211.999 | 2.186 | 18.199 | 0.7 | 0.8 |
| Mexico | 460.988 | 130.861 | 1.83 | 22.016 | 0.7 | 0.9 |
| Türkiye | 513.035 | 85.519 | 1.359 | 12.888 | 0.5 | 0.9 |
| South Africa | 439.83 | 64.007 | 0.401 | 22.827 | 0.8 | 0.8 |
| Australia | 386.732 | 27.194 | 1.757 | 20.04 | 0.4 | 1.2 |
| Vietnam | 370.931 | 100.988 | 0.476 | 5.669 | 1.0 | 0.6 |
| United Kingdom | 312.906 | 69.281 | 3.696 | 80.079 | 0.2 | 1.4 |
| Kazakhstan | 287.006 | 20.593 | 0.291 | 14.937 | 0.1 | 0.8 |
| Malaysia | 290.224 | 35.558 | 0.422 | 7.042 | 0.9 | 0.8 |
| Thailand | 267.76 | 71.668 | 0.529 | 8.308 | 0.9 | 0.8 |
| Egypt | 258.368 | 116.538 | 0.389 | 7.471 | 0.9 | 0.7 |
| UAE | 221.988 | 10.986 | 0.552 | 5.824 | 0.8 | 0.9 |
| Iraq | 233.636 | 46.042 | 0.28 | 5.351 | 1.0 | 0.8 |
| Pakistan | 179.8 | 251.269 | 0.372 | 5.74 | 1.3 | 0.6 |
| Argentina | 171.059 | 45.696 | 0.638 | 9.152 | 0.5 | 0.9 |
| Philippines | 174.878 | 115.844 | 0.462 | 3.984 | 1.2 | 0.7 |
| Nigeria | 135.824 | 232.679 | 0.252 | 4.711 | 1.2 | 0.6 |
| Bangladesh | 108.318 | 173.562 | 0.45 | 2.001 | 1.4 | 0.6 |
| EU27 | 2426.166 | 450.228 | 19.501 | 300.902 | 0.3 | 1.4 |
| AOSIS | 193.808 | 68.032 | 1.163 | 8.36 | 2.5 | 0.9 |
| Rest of Asia | 1401.69 | 434.385 | 3.432 | 54.087 | 1.0 | 0.8 |
| Rest of Africa | 661.121 | 1093.776 | 1.84 | 18.93 | 1.3 | 0.7 |
| Rest of Americas | 523.085 | 232.193 | 2.013 | 22.597 | 0.8 | 0.9 |
| Rest of Europe/Eurasia | 360.918 | 81.071 | 2.025 | 49.081 | 0.3 | 1.1 |

Note: The frozen input data used in the computation are summarized. E2024 is the fossil $CO_2$ emissions in 2024, and cumulative $CO_2$ is the cumulative fossil emissions for 1750–2024. The definition, data source, and treatment of missing values of each item follow Table SI-1.

## SI-1.3 Computational steps and basic assumptions of the model (supplements main text Sections 2.1, 3.7, and 3.8)

Steps ①–⑥ show how much of the carbon budget each country or region would receive at a proposed value of $\beta$ and how much funding would be needed for all participants to take part. We first estimate how much each actor would emit if negotiations broke down and how much carbon budget would be available to divide if the parties reached agreement (①–②). We then use the equity index to calculate each actor’s allocation at each $\beta$. By comparing the benefits of avoided climate damage with the costs of abatement in present-value terms, we identify which $\beta$ each actor prefers (③–⑤). Next, we add up the minimum transfers needed for all actors to participate. The values of $\beta$ for which the common fund can cover these transfers form the bargaining window (⑥). The negotiation procedure in the main text selects the final $\beta$ within this window. Step ⑦ checks how the window and the outcome change when we use 24 instead of 25 as the cutoff for calculating emissions set aside for the years after 2050 and adjust the size of the common fund accordingly.

### ① Analysis period and reference demand: how much is emitted if the negotiation breaks down?

The period over which the allocation of the carbon budget and the abatement cost are computed is the 25 years from 2026 to 2050. The GDP growth rate is set to 2% per year, and the baseline discount rate is set to $\delta$ = 3.5%.

The reference demand $D_i$ is the cumulative amount that actor $i$ is assumed to emit in this period if the negotiation breaks down. If the allocation is smaller than the reference demand, the shortfall is the required abatement in the model. The reference demand is computed by multiplying the 2024 emissions of each actor by the common cumulative conversion factor $M_{\mathrm{NA}}$.

$$D_i = \frac{E_i(2024)M_{\mathrm{NA}}}{1000}, M_{\mathrm{NA}} = 23.87.$$

$E_i(2024)$ is annual emissions in Mt. Dividing by 1000 gives the reference demand $D_i$ in Gt. The cumulative conversion factor is defined as follows.

$$M_{\mathrm{NA}} = \frac{\sum_{t=2026}^{2050} E_t^{\mathrm{NA}}}{E_{2024}}.$$

Because the same factor is applied to all actors, each actor’s 2024 share of world emissions is maintained until 2050 on the disagreement pathway. $M_{\mathrm{NA}} = 23.87$ was computed as follows. We used UNEP’s estimate of global greenhouse gas emissions in 2024 (57.7 $GtCO_2e$) and its current-policy projections for 2030 and 2035 (58 and 54 $GtCO_2e$, respectively). We interpolated linearly between these years and assumed that emissions remained at the 2035 level through 2050. We divided each annual value from 2026 through 2050 by the 2024 value and summed the 25 ratios to obtain 23.87 (UNEP 2025). Average emissions over the 25 years are thus about 95.5% (23.87/25) of the 2024 level. Holding emissions at the 2035 level after 2035 and applying this ratio for all greenhouse gases to the fossil $CO_2$ emissions of each actor are assumptions of this study. The temperature of the disagreement pathway, $T_{\mathrm{NA}}$ = 2.8°C, was matched to the current-policy projection of the UNEP Emissions Gap Report 2025 (UNEP 2025).

## ② Total carbon budget: how much can be divided among the countries?

We start with the remaining carbon budgets reported in Global Carbon Budget 2025. At the beginning of 2026, the budgets associated with a 50% probability of meeting each temperature target are as follows.

- 1.5°C: 170 $GtCO_2$
- 1.7°C: 525 $GtCO_2$
- 2.0°C: 1,055 $GtCO_2$

Linear interpolation between these three points gives the remaining budget $B(T)$ for each temperature target. We then subtract the emissions reserved for after the analysis period and the reserves for land use and international transport to obtain $N(T)$, the budget to be allocated among countries for 2026–2050.

First, the ‘tail,’ the emissions after the analysis period, is computed. If annual emissions are assumed to decline linearly from $E_0$ and reach 0, the total cumulative emissions are the area of a triangle. The depletion period for which this area equals $B(T)$ is as follows.

$$\mathrm{span} = \frac{2B(T)}{E_0}, E_0 = 38.6\ \mathrm{GtCO_2/yr}.$$

If the depletion period is longer than 25 years, the total budget also contains emissions after 2050. This part is the area of a small triangle with base $\mathrm{span} - 25$ and height $E_0(\mathrm{span} - 25)/\mathrm{span}$.

$$\mathrm{tail} = \frac{E_0(\mathrm{span}-25)^2}{2\mathrm{span}}(\mathrm{span} > 25).$$

If the depletion period is 25 years or less, the tail is not subtracted.

Next, the reserves to be left for land use and international transport are subtracted. The land-use reserve of 50 $GtCO_2$ is the share left for net land-use emissions in 2026–2050. This is an accounting assumption for computing the allocation of the 34 actors centered on fossil $CO_2$. The international transport reserve is the share for emissions from international aviation and shipping, which are not assigned to any actor. Applying the cumulative conversion factor of the disagreement pathway to the annual international transport emissions of 1.192 $GtCO_2$ in the GCB gives about 28.5 $GtCO_2$.

$$1.192 \times M_{\mathrm{NA}} = 1.192 \times 23.87 \approx 28.5\ \mathrm{GtCO_2}.$$

Therefore the total budget to be allocated among countries is as follows.

$$N(T) = B(T) - \mathrm{tail} - 50 - 28.5.$$

At the baseline temperature target $T$ = 1.8°C, the remaining budget is B = 701.7 Gt, the tail is 68.5 Gt, and the final budget for allocation is $N$ = 554.7 Gt.

The order of computation also affects the result. The baseline computation computes the tail first and subtracts the reserves afterward. If the reserves are subtracted first, the depletion period and the tail change, and $N$(1.8°C) becomes 591.4 Gt, which is 6.6% larger than the baseline value.

The accounting basis of emissions is gross fossil and cement $CO_2$ emissions before subtracting the cement carbonation sink. Accordingly, $E_0$ = 38.6 $GtCO_2/yr$ is used. The 2024 value of GCB 2025 after subtracting the carbonation sink is 37.8 $GtCO_2$. The model does not compute future carbonation uptake as separate negative emissions and does not increase the available budget on that basis.

The total emissions of the country and regional data were also checked on the same basis. Subtracting international aviation and shipping of 1.192 $GtCO_2$ from total emissions of 38.6 $GtCO_2$ gives 37.408 $GtCO_2$, and the sum of the data table is 37.406 $GtCO_2$. The difference of 0.002 $GtCO_2$ arises mainly from the rounding of the world total. If the world total written to three decimal places, 38.599 $GtCO_2$, is used, the portion attributed to countries is 37.407 $GtCO_2$, and the remaining 0.001 $GtCO_2$ also arises from the rounding of the two totals (38.599 and 1.192). Computed with the unrounded source data, the difference between the portion attributed to countries and the sum of the data table is 0.000003 $GtCO_2$.

## ③ Equity index: how is the same carbon budget divided?

The equity index $\chi$ combines each country or region’s historical responsibility for emissions and its ability to pay. An actor has a higher $\chi$ when its responsibility and ability to pay, taken together, are relatively low. Each actor’s $\chi$ stays fixed during the negotiation. The participants choose $\beta$, which determines how strongly these differences affect the allocation. Consider two countries with the same population. At $\beta = 0$, they receive equal allocations. At a positive $\beta$, the country with the higher $\chi$ receives more. As $\beta$ increases, its allocation grows relative to that of the other country.

We measure historical responsibility by cumulative emissions per capita and ability to pay by GDP per capita. Since the two variables differ in units and scale, we first put them on a common scale. For each variable, we calculate the median and the median absolute deviation (MAD) across the 34 actors. We subtract the median from each value and divide by the MAD. At this stage, each country or region counts once, regardless of its population. The MAD is less sensitive to extreme values than the standard deviation. We then give the two standardized variables equal weight.

$$\chi = -\frac{1}{2}\text{MADstd}(\text{per capita cumulative emissions}) - \frac{1}{2}\text{MADstd}(\text{per capita GDP}).$$

Both terms carry a negative sign. Of two countries with the same GDP per capita, the one with lower cumulative emissions per capita therefore has a higher $\chi$. Likewise, if their cumulative emissions per capita are the same, the country with lower GDP per capita has a higher $\chi$.

Finally, we use population shares to set the reference point and scale of the index. Let $q_i$ be the population of actor $i$ and $w_i$ its share of the total population. We rescale $\chi$ so that its population-weighted mean is 0 and its population-weighted variance is 1.

$$w_i = \frac{q_i}{\sum_j q_j}, \sum_i w_i \chi_i = 0, \sum_i w_i \chi_i^2 = 1.$$

Equation (1) in the main text uses each actor’s population and equity index, together with the negotiated value of $\beta$, to determine its allocation $A_i(\beta)$. Changing the measures or weights used to construct the equity index can change the allocations even at the same positive value of $\beta$.

## ④ Present value: how are benefits and costs at different times compared?

Abatement costs and the benefits of reduced climate damage arise over many years. To compare them on the same basis, they are converted to present values. Because both costs and damages are computed as ratios to GDP, the present-value factor reflects the GDP growth rate $g = 0.02$ and the discount rate $\delta = 0.035$ together. The 2024 GDP and emissions values are used unchanged as the starting values for 2026 ($t = 0$); no adjustment is made for the intervening years.

Abatement costs are assumed to arise during the 25 years from 2026 to 2050, and the following factor is applied.

$$AF(\delta) = \sum_{t=0}^{24} \left(\frac{1+g}{1+\delta}\right)^t.$$

The climate benefit is assumed to be realized gradually over 25 years and to be maintained thereafter. The realized fraction is $\min(t/25, 1)$, and the present value of the benefit is summed up to 2200.

$$\Lambda(\delta) = \sum_{t=0}^{174} \min\left(\frac{t}{25}, 1\right)\left(\frac{1+g}{1+\delta}\right)^t.$$

Because 2026 is $t = 0$, the benefit is fully realized in 2051, at $t = 25$. Thereafter the realized fraction remains 1, and the computation continues to 2200, at $t = 174$. This speed of realization is a time assumption set in the model and is not a value estimated from an actual temperature pathway.

The ‘billion dollars/year’ in Table SI-3 is a simple annual average of the present value, obtained by dividing the 25-year present value by 25. It is distinguished from the equivalent annual cost (annuity), which converts the amount into a constant annual payment reflecting the discount rate.

## ⑤ Policy net benefit: what does an actor gain and how much does it bear by participating in an allocation?

The policy net benefit is the benefit of reduced damage obtained by achieving the temperature target minus the abatement cost.

First, the benefit of reduced damage is computed from the difference between the temperature of the disagreement pathway, $T_{\mathrm{NA}}$, and the temperature target $T$. Because $\gamma_i$ is the GDP damage rate per 1°C change in temperature, the avoided temperature rise $T_{\mathrm{NA}} - T$ is multiplied by the reference GDP $Y_i$ and the damage coefficient, and the present-value factor is applied.

$$H_i = \gamma_i Y_i (T_{\mathrm{NA}} - T)\Lambda(\delta).$$

Because gamma_pctGDP_perC in the data table is in units of %GDP/°C, the formula uses this value divided by 100 as $\gamma_i$.

Next, the allocation $A_i(\beta)$ is compared with the reference demand $D_i$ to obtain the required abatement. If the allocation is smaller than the demand, the actor must abate by the shortfall, and if the allocation is at least the demand, the required abatement in the model is 0. The abatement rate relative to the reference demand is as follows.

$$m_i = \frac{\max\{D_i - A_i(\beta), 0\}}{D_i}.$$

The cost of additional abatement is assumed to increase as the abatement rate increases. The marginal abatement cost relative to GDP is set to $a_{\mathrm{MAC}} + b_i\mathrm{cm}$, and this is integrated from an abatement rate of 0 to $m_i$ to compute the total abatement cost.

$$\Delta C_i = Y_i AF(\delta)\left[a_{\mathrm{MAC}} m_i + \frac{1}{2} b_i c m_i^2\right], a_{\mathrm{MAC}} = 0.003, c = 0.025.$$

Therefore the policy net benefit is as follows.

$$s_i(\beta) = H_i - \Delta C_i = \gamma_i Y_i (T_{\mathrm{NA}} - T)\Lambda(\delta) - Y_i AF(\delta)\left[a_{\mathrm{MAC}} m_i + \frac{1}{2} b_i c m_i^2\right].$$

This value is the difference between the benefits and costs that arise from the policy itself and does not yet include transfers or compensation.

## ⑥ Minimum required transfer: how much must be transferred for participation?

Actors whose policy net benefit alone does not satisfy the participation condition need transfers. If the reservation utility of actor $i$ is $\bar{u}_i$ and the delivery efficiency of transfers is $\eta_{\mathrm{F}}$, the minimum required transfer is as follows.

$$T_i(\beta) = \frac{[\overline{u}_i - s_i(\beta)]_+}{\eta_F}.$$

If the policy net benefit is at least the reservation utility, the required transfer is 0. If it is lower, the shortfall divided by the delivery efficiency must be paid. The baseline specification sets $\bar{u}_i = 0$ and $\eta_{\mathrm{F}} = 1$, assuming that the full amount of the transfers paid is reflected in the participation utility.

Summing the minimum required transfers of all actors at each $\beta$ gives the total claim $G(\beta)$. A $\beta$ for which the common fund $F$ can cover this amount satisfies the participation conditions of all actors. If the analysis domain is $\mathcal{B}$, the joint bargaining window is as follows.

$$G(\beta) = \sum_i T_i(\beta), W = \{\beta \in \mathcal{B}: G(\beta) \leq F\}.$$

The starting point is set inside the bargaining window computed in this way, and the negotiation procedure of the main text is applied to obtain the final $\beta$.

## ⑦ Check of the time-axis convention: what happens if the cutoff of the tail is set to 24 instead of 25?

The baseline computation regards 2026–2050 as a continuous period of 25 years and sets the cutoff at 25 when computing the tail. On the other hand, the yearly computational grid is $t = 0, \ldots, 24$, so the last time point 24 could also be used as the cutoff. To check the effect of this choice on the results, the two conventions were compared with the same procedure and the same default seed (46). The sets of 500 random speaking orders differ between the two computations. When both are recomputed with the same set, the median final $\beta$ is 0.0001 under both conventions and all three metrics. Because the window widths differ, the median $x$ is 0.00195 with a cutoff of 24 and 0.00202 with a cutoff of 25; both round to 0.002, as in Table SI-3.

Table SI-3 shows the results for cutoffs 25 and 24. In this comparison, the dollar amount of the fund was not fixed. Under each convention, the minimum fund $F_{\mathrm{open}}$ that opens the bargaining window was recomputed, and the common fund was set to 1.15 times that amount ($F = 1.15\ F_{\mathrm{open}}$). It is therefore a comparison in which the carbon budget and the fund provided change together.

Changing the cutoff to 24 reduces the total budget from 554.7 $GtCO_2$ to 542.1 $GtCO_2$, by about 2.3%. The minimum required fund and the bargaining window also change, and the block endpoint under the $\beta$ metric moves from $x = 0.449$ to 0.951. In both specifications, the median random endpoint under the three metrics is $x = 0.002$, and the block endpoint under the $\beta$ metric remained to the right of those under the other two metrics. This result is a comparison of the two time-axis and fund specifications presented in the table, and the baseline of the main text is the cutoff of 25.

**Table SI-3. Comparison of tail cutoff 25 (baseline) and 24 (alternative)**

| Item compared | Cutoff 25: baseline specification | Cutoff 24: alternative specification |
| --- | --- | --- |
| $N(1.8°C)$, $GtCO_2$ | 554.7 | 542.1 |
| Annualized minimum fund $F_{\text{open}}$, billion dollars/year | 192.2 | 197.2 |
| Bargaining window | [0, 0.0496] | [0, 0.0513] |
| Baseline coding of proposal direction: low $\beta$ : high $\beta$ | 24:10 | 22:12 |
| Number of optima outside the window | 7 | 9 |
| Median of the random endpoint $x$: all three metrics | 0.002 | 0.002 |
| Block endpoint $x$ under the $\beta$ metric | 0.449 | 0.951 |
| Block endpoint $x$ under the allocation metric | 0.000 | 0.036 |
| Block endpoint $x$ under the net-benefit metric | 0.000 | 0.047 |

Note: The annualized minimum fund is the 25-year present value divided by 25. The coding of proposal direction includes the baseline tie-breaking rule.

## SI-1.4 Basis for the calibrated values and construction of the data (supplements main text Section 2.6.1)

For a given temperature target and carbon budget allocation, the benefits and costs differ across countries and regions. Step ⑤ of SI-1.3 uses two coefficients to calculate these differences. The damage coefficient $\gamma_i$ helps us estimate how much each actor’s economic damage would change if the temperature target were met, compared with the outcome if negotiations broke down. The abatement-cost coefficient $b_i$ determines how quickly the cost of cutting one more unit of emissions rises as the actor’s abatement rate increases. In Step ⑤, we subtract the abatement cost from the benefit of avoided climate damage to obtain each actor’s policy net benefit. If this net benefit falls below the level the actor requires to participate, Step ⑥ calculates the minimum transfer needed to reach that level. Below, we explain what earlier studies found and which calibrated values we chose for this model in light of those findings. Table SI-2 gives the values used for each actor.

### ① Damage coefficient $\gamma_i$: the overall size of the damage and the differences among countries

We used Kalkuhl and Wenz (2020) as a reference for the overall scale of damage. That study analyzes data for more than 1,500 regions and reports that if temperature rises by about 3.5°C by the end of the century, world output in 2100 could decrease by about 7–14%. Simply dividing this by the temperature rise gives about 2–4%/°C. However, this converted value is for comparing the scale of the damage and is not a constant damage rate that applies to all temperature ranges.

The world GDP-weighted mean of the $\gamma_i$ values assigned in this study is 0.48%GDP/°C. This is a low damage level, about 1/4 of 2%, the lower bound of the converted range above. We chose the country-specific damage coefficients for this model using the scale of damage and the regional patterns reported in the literature.

We used the nonlinear relation between temperature and economic activity reported by Burke et al. (2015) as a reference for differences among countries. Their study finds that the effects of warming depend on existing climate conditions and that losses can be larger in hot regions in both high-income and low-income countries. On this basis, we assigned relatively high coefficients to hot low-income regions and low or negative coefficients to cold regions.

For example, the coefficient is −0.1 for Russia, 0.0 for Canada, 1.4 for Bangladesh, and 2.5%GDP/°C for AOSIS. A negative coefficient means that the model allows an economic gain from a rise in temperature.

### ② Abatement-cost coefficient $b_i$: the scale of the cost and the differences among income groups

We used Section C.12.2 of the Summary for Policymakers in IPCC AR6 WGIII (IPCC 2022) as a reference for the scale of abatement costs. This report states that on pathways that limit warming to 2°C, world GDP in 2050 could be 1.3–2.7% lower than on the reference pathway.

We assess the scale of costs in the model using the annual cost rate when all reference demand is abated ($m_i = 1$). Dividing the abatement cost $\Delta C_i$ in SI-1.3 by $Y_i \mathrm{AF}(\delta)$ and setting $m_i = 1$ gives the following expression.

$$a_{\mathrm{MAC}} + \frac{1}{2} b_i c.$$

If $b_i = 1$, the annual cost is 1.55% of GDP. Over the range assigned by country, $b_i \in [0.6, 1.5]$, it is 1.05–2.18%. The IPCC figure gives the difference in GDP levels in 2050. Our measure gives annual abatement cost as a share of GDP. We use the two figures to compare the approximate scale of the costs.

We used the results by income group in Black et al. (2024, IMF WP/24/45) as a reference for relative differences among countries. The shadow carbon prices that induce the 2030 target abatement presented in that study are about 145 dollars/$tCO_2$ for high-income countries, about 90 dollars/$tCO_2$ for upper-middle-income countries, and about 35 dollars/$tCO_2$ for low-income and lower-middle-income countries. With upper-middle-income countries set to 1, the ratio is about 1.6 : 1.0 : 0.4 (Black et al. 2024, 10).

With reference to these differences, the $b_i$ of each country was assigned within the range 0.6–1.5 around the reference value 1. The arithmetic mean of the assigned values is 0.90 and the GDP-weighted mean is 1.09. Because the shadow carbon price and the cost curvature coefficient are different concepts, the price ratios of the literature were used only as a reference for setting the relative differences among countries.

### ③ Construction and verification of the computational input table

We collected country-level annual and cumulative emissions from GCB 2025/OWID, population, GDP, and income classifications from the World Bank API, and the list of 39 AOSIS countries (AOSIS n.d.). We grouped the countries into 34 actors using the lists of the 27 EU27 countries and the 39 AOSIS countries, together with a mapping between ISO3 country codes and continents. For each ‘Rest of’ region, we calculated annual and cumulative emissions by subtracting the emissions already counted in other actors from the relevant continental totals. We calculated population and GDP by summing the values for the countries and territories assigned to that region. We handled missing values as shown in Table SI-1. We converted the Cook Islands GDP into US dollars at about 0.60 US dollars per 1 New Zealand dollar. In a subsequent check, we used about 0.605 US dollars per New Zealand dollar, the reciprocal of the 2024 annual average official exchange rate (World Bank 2026). After aggregation into AOSIS and rounding to three decimal places in trillion US dollars, the GDP input value was unchanged. Rebuilding the input table from the source data and processing rules alone reproduced every column of the frozen input table. The frozen input table also matched Table SI-2 for all 34 actors × 6 numerical columns.

### ④ Limits on interpreting the calibrated values

The benefit of avoided damage and the abatement cost are computed over different periods. The benefit is included up to 2200, but the abatement cost includes only the 25 years from 2026 to 2050. This difference in time horizons can favor benefits over costs.

In SI-3.13, we test sensitivity to this calibration by varying the damage and cost multipliers. This changes the magnitudes of damage and cost; it does not align their calculation periods.

## SI-2. Comparison with the original texts, algorithm, and proofs

This section explains how we turn Isard’s procedure into a negotiation over $\beta$. Table SI-4 in SI-2.1 shows which rules come from the original texts and which we added. SI-2.2 describes one proposal at a time: who proposes, how the participants accept or veto the proposal, and when the negotiation ends. SI-2.3 explains how we measure a step and set the termination threshold under each distance metric.

SI-2.4 and SI-2.5 address a separate question. If an allocation is made by another rule, how closely can a Boltzmann allocation match it? SI-2.4 gives the conditions under which a unique $\beta$ (the equivalent $\beta$) gives the closest match and proves this result. SI-2.5 applies the comparison and reports the difference that remains. Finally, SI-2.6 proves Propositions 4 and 5 of the main text. These results explain how speaking order can leave a lasting difference even without a grid or a termination threshold.

## SI-2.1 Comparison of Isard’s original procedure and the computational procedure of this study (supplements main text Sections 1.1 and 1.4 and Table 4)

Table SI-4 compares the components of the original texts with the baseline specification and the alternative specifications of this study. The purpose of this comparison is to make clear which principles of the original texts were kept and which rules were added for computation.

Our main source for direct comparison is Chapter 4 of Isard and Smith (1982). Unless otherwise specified, page numbers refer to that chapter. We classify the findings from the original texts into three categories.

- **Stated:** the procedure or principle in question is presented in the original texts. Actual computation may additionally require input values such as preferences and reported values, and a numerical implementation.
- **Qualitative rule present:** the general approach and structure of the procedure are described, but they do not specify a unique numerical rule for the implementation used here.
- **Not found in the sources reviewed:** we did not find the rule in the materials examined directly. This does not establish that it is absent from other original texts.

This classification includes the author’s interpretation. Chapter 4 of the 1982 book presents constrained optimization formulas, computational programs, and step-by-step procedures. The table distinguishes whether, among these, the specific numerical rules used in this study are also presented. Isard (1968) was compared using the version included (pp. 148–162) in Vietnam: Some Basic Issues and Alternatives (Schenkman, 1969), edited by Isard, and the page numbers also follow this version.

The difference between the original texts and this study appears clearly in the shared step size. In Isard and Smith’s procedure, the participants report how far they are willing to move on each policy axis. The smaller of the two reported limits on each axis sets the range for the next proposal. In our baseline specification, all participants share one step size on the $\beta$ axis, and we add a rule that reduces it after a veto. When one participant’s proposal is vetoed, the next participant therefore has a smaller step available. The effect of this added rule on the room for movement of later participants and on the final outcome is the central object of analysis in the main text.

The veto criteria are also distinguished. In the guaranteed-improvement construction of the original texts, the participants move within the set of joint actions that they prefer to the current position (pp. 77–78). However, guaranteed improvement is not a necessary condition of every incremax, and variants that do not guarantee it are also permitted (p. 89). VI-D, the baseline specification of this study, evaluates candidates against the disagreement point. VI-S, the alternative specification, evaluates them against the current proposal and is used to examine the correspondence with the guaranteed-improvement construction. The freeze under VI-S in Section 3.3 of the main text is a result obtained under the one-dimensional $\beta$ axis when only the minimum required transfers were paid and the residual fund was left unused.

All comparison specifications retain every participant’s veto. Indifferent actors who abstain skip only their proposal turn. The move of a continuous candidate is within the step size $\Delta$, and the upper bound including the one-cell move exception of the grid is $\Delta + h_m$ ($h_m$ is the maximum distance between neighboring grid points under metric $m$, and under the $\beta$ metric it is the grid spacing $h$). In the 500 random runs and the block run of the baseline specification, this exception was not triggered. The automated checks concerning the veto of every participant (the VI-D acceptance decision and the set of vetoing actors outside the window) are presented in SI-4.1, and the termination diagnosis with $\rho_r = 1$, which removes the round decay, in SI-3.8.

**Table SI-4. Components of the original texts and the baseline and alternative specifications of this study**

| Element | What was confirmed in the original texts (related literature) | Baseline specification of this study and the alternatives compared |
| --- | --- | --- |
| Veto for every participant | Stated. A property that can be added to incremax — Isard (1968, 150); Isard and Smith (1982, 102) | Baseline: the veto of every participant is kept in all specifications. Alternative: alternatives that remove the veto are not computed |
| Incremental moves | Stated. The range of movement in one round is restricted through limited commitment — Isard and Smith (1982, 86–87) | Baseline: implemented as a move within the current step size $\Delta$. The grid exception is explained below. Alternative: incremental moves themselves are kept |

| Element | What was confirmed in the original texts (related literature) | Baseline specification of this study and the alternatives compared |
| --- | --- | --- |
| Joint action space and best points | Stated. A continuous joint action space and the best point of each participant — Isard and Smith (1982, 67–71) | Baseline: the one-dimensional $\beta$ axis, the optima $\beta_i^{\mathrm{P}}$, and the acceptance intervals $W_i$. Alternative: removal of the lower bound of $\beta$ (SI-3.17) |
| Acceptance criterion and treatment after a veto | In the guaranteed-improvement construction, the participants move within the set of joint actions that they prefer to the current position (the improvement set) (pp. 77–78); in Isard (1968), no participant is worse off and at least one is better off under the joint proposal reached on a move than under the preceding joint proposal (1968, 150), and Rule 1 requires that no proposal leave any participant worse off than the preceding joint proposal (1968, 156). It is not a necessary condition of every incremax (p. 89). If the veto is exercised, the participants are bound only to the joint action before the first move (1968, 150) | Baseline: VI-D, which takes the disagreement point as the reference. Alternative: VI-S, which takes the current proposal as the reference. The correspondence with the guaranteed-improvement construction is explained in main text Section 1.4 and Table 4, and the results under the two criteria are compared in main text Section 3.3 and SI-3.7. Under either criterion, a vetoed candidate is not adopted and the current proposal is kept |
| Distance metric of a small step | Qualitative rule present. A box is formed from the range of movement on each axis of the policy space, but the one-dimensional distance computation rule of this study is not presented — Isard and Smith (1982, 87) | Baseline: the path distance under the $\beta$ metric. Alternative: allocation and net-benefit path metrics using seven distance definitions (main text Section 2.3 and SI-3.17) |
| Step-size update after a veto | In Isard (1968) and the constructions of Chapter 4, which were checked, there is no numerical rule that reduces the step size by a fixed ratio. In the 1968 paper, the permitted change is stated anew at each move (1968, 158). The reference point of a round is the immediately preceding compromise point (pp. 85, 87) | Baseline: the shared step size is multiplied by $\rho$ when a candidate is vetoed or when a candidate adjusted at the boundary of the analysis domain becomes equal to the current proposal, with $\rho = 0.5$. Alternative: $\rho \in \{0.3, 0.5, 0.7\}$ (SI-3.17) |
| How the step size is shared | Qualitative rule present. The box set by the minimum of the two participants’ reported values is a joint constraint on movement. There is also a construction that sets a different limit on resource use for each participant (p. 95) — Isard and Smith (1982, 87) | Baseline: all share a single step size. Alternative: 2 kinds of proposer-specific step size (main text Section 3.2 and SI-3.4) |
| Round decay | No numerical rule in the range checked (Isard 1968; Chapter 4). The permitted change is said to be either changed or kept between rounds (p. 87) | Baseline: in P2–P4, the step size is multiplied by $\rho_r$ when a round is completed, with $\rho_r = 0.8$. P1 terminates no later than the end of its first list of proposers. Alternative: $\rho_r \in \{0.7, 0.8, 0.9\}$. Separately, $\rho_r = 1$ is used to check the condition that guarantees finite termination (SI-3.8) |
| Speaking rules | Qualitative rule present. Two participants propose their best points and combine them at the midpoint. A construction in which the first proposer is drawn by lot and the participants then propose alternately and a construction in which several groups take turns in a set order are also presented — Isard and Smith (1982, 85–88, 92–93, 95) | Baseline: one participant at a time proposes alone, and P2, which repeats the initial order, is used. Alternative: P1, P3, and P4, block agendas, and weighted speaking rights (main text Section 3.4, SI-3.8, and SI-3.9; for the weighted speaking rights, Figure 7A of the main text and SI-3.10 ①) |
| Unit of representation for proposal opportunities | A construction in which several groups take turns and limits on resource use by participant are presented (p. 95). Rules that weight proposal opportunities by population or the like, or that deal with the abstention of indifferent participants, are not mentioned in the range checked | Baseline: every actor is given the same proposal opportunities. Alternative: population-proportional and direction-balanced, and abstention of indifferent actors (main text Section 3.5, SI-3.10, and SI-3.11) |
| Termination condition | Qualitative rule present. The procedure moves toward the efficiency frontier but can stop earlier if the cost of a further move exceeds the gain or a satisfactory level is reached. There is no numerical threshold — Isard and Smith (1982, 88) | Baseline: in P2–P4, terminates if $\Delta < \varepsilon_m$ after a round is completed and the step size is reduced. Alternative: paired comparison with the immediate termination variant, which decides termination immediately before a proposal (SI-3.8) |
| Starting point | Stated. The procedure starts from the current position, and the no-program, no-control state, among others, is given as an example — Isard and Smith (1982, 77–79) | Baseline: the center of the bargaining window. Alternative: five starting points inside the window (main text Section 3.3, Figure 5A) |
| Proposal behavior | Qualitative rule present. Each participant proposes the best point within the region where the restricted box and the improvement set overlap, and the proposals are combined at the midpoint — Isard and Smith (1982, 87–88) | Baseline: mechanical proposals that move in the direction of the optimum. Alternative: strategic proposals are not compared. To isolate the effect of the procedure, proposal behavior is controlled, and strategic proposals are left for future work (main text Sections 2.4 and 4) |

## SI-2.2 Algorithm S1 — execution order and detailed rules (supplements main text Section 2.4)

Algorithm S1 is the basic implementation in which all participants share a single step size. It repeats the process of generating a candidate from the current proposal, deciding whether it is accepted, and reducing the step size if necessary. The alternatives with a proposer-specific step size or with candidates adjusted at the boundary of the bargaining window are explained in the sections on the corresponding experiments.

### Conversion of the step size and the termination threshold

Because the units differ from one distance metric to another, the initial step size and the termination threshold are converted to match the length of the bargaining window under each metric. First, the effective threshold is set so that the termination threshold in terms of $\beta$ does not become smaller than the grid spacing.

$$\varepsilon_\beta^{\text{eff}} = \max(\varepsilon_\beta, h).$$

The termination threshold and the initial step size converted to the selected distance metric $m$ are as follows.

$$\varepsilon_m = \varepsilon_\beta^{\text{eff}} \frac{\Psi_m(U) - \Psi_m(L)}{U - L}.$$

$$\Delta_{0,m} = \lambda_0[\Psi_m(U) - \Psi_m(L)].$$

$\Psi_m$ is the path coordinate of the selected metric. In the pseudocode below, $\Delta$ denotes the current step size under that metric, $\Delta_0$ the initial step size $\Delta_{0,m}$, and $\varepsilon$ the termination threshold $\varepsilon_m$. The converted values for each metric are presented in SI-2.3, and the results of changing the grid spacing and the termination threshold in SI-3.2–3.3.

This conversion applies when the width of the bargaining window is positive ($L < U$). The case in which the bargaining window is a single point is handled according to the exception rule below.

### Algorithm S1. Basic implementation of Veto-Incremax that selects $\beta$

**Input**

- Computational conditions: temperature target $T$, common fund $F$, transfer rule
- Analysis domain $\mathcal{B}$, bargaining window $W = [L, U]$, starting point $\beta_0 \in W$
- Optima of the actors $\{\beta_i^{\text{P}}\}$
- Veto criterion: VI-D or VI-S
- Speaking rule: P1, P2, P3, or P4, and the speaking weights
- Distance metric $m$, initial step size $\Delta_0$, termination threshold $\varepsilon$
- Veto shrink factor $\rho \in (0, 1)$, round decay factor $\rho_r \in (0, 1]$
- Termination mode: immediate or round-complete
- Maximum number of proposals

**Execution order**

Below, $\leftarrow$ means that the value on the right is set as the new value of the variable on the left. For example, $\Delta \leftarrow \rho\Delta$ is the update that reduces the step size by multiplying the current step size by $\rho$.

1. Set the current proposal $\beta \leftarrow \beta_0$ and the step size $\Delta \leftarrow \Delta_0$. Initialize the veto record $V$ and the counters, and prepare the initial sequence of speaking turns $\sigma$ according to the speaking rule and the weights.
2. Repeat the following.
3. In the immediate termination mode, check whether $\Delta < \varepsilon$. If the condition is satisfied, record the current proposal as the endpoint and terminate.
4. Check whether all the preceding speaking turns have been processed and a round boundary has been reached. The round decay is not applied before the first round starts.
5. Under P1, terminate if all the prepared speaking turns have been used.
6. Under P2, when a round boundary is reached, the same speaking order is used again. Under P3, the order of the next round is drawn anew.
7. Under P4, a round is regarded as finished each time $n$ speaking turns have been processed.
8. At a round boundary of P2–P4, reduce the step size by $\Delta \leftarrow \rho_r\Delta$. Terminate if the reduced step size satisfies $\Delta < \varepsilon$.
9. Select the next proposer $i$ and use one speaking turn. Under P4, draw with replacement each time.
10. If the optimum $\beta_i^{\text{P}}$ equals the current proposal $\beta$, do not generate a candidate and go on to the next turn. However, if the optima of all actors equal the current proposal, record all_at_target as the reason for termination and terminate.

11. Increase the count of candidate proposals by one. Choose the farthest grid point $\beta'$ that can be reached from the current proposal within the step size $\Delta$ in the direction of the optimum $\beta_i^{\mathrm{P}}$, without passing the optimum and while remaining in the analysis domain $\mathcal{B}$. If there is no new grid point within the step size, apply the one-cell move exception below.
12. If the candidate is cut off at the boundary of the analysis domain so that $\beta' = \beta$, keep the current proposal and reduce the step size by $\Delta \leftarrow \rho\Delta$. Skip the accept-or-veto decision and go to line 18.
13. Decide whether the candidate is accepted according to the selected veto criterion.
14. VI-D: accept if $\beta' \in W$.
15. VI-S: accept if $\beta' \in W$, $a_j(\beta') \geq a_j(\beta)$ for all actors, and $a_j(\beta') > a_j(\beta)$ for at least one actor.
16. If it is accepted, change the current proposal by $\beta \leftarrow \beta'$ and increase the count of acceptances. Keep the step size.
17. If it is vetoed, keep the current proposal. Record the step, the proposer, the candidate, and the set of vetoing actors in $V$, increase the count of vetoes, and then reduce the step size by $\Delta \leftarrow \rho\Delta$.
18. Terminate if the count of candidate proposals reaches the upper limit. Otherwise, return to line 2. Termination based on the step size is decided in lines 3 and 8.

## Output

Record the endpoint $\beta^*$, the veto record $V$, the counts of acceptances and vetoes, and the reason for termination. The allocation $A(\beta^*)$ and the transfers $\tau^*(\beta^*)$ at the endpoint are also computed.

We count speaking turns separately from candidate proposals. A round consists of a fixed number of speaking turns. Weighted draws can select the same actor more than once, and under P4 a round ends after $n$ turns. An actor already at its optimum uses a turn without generating a candidate. Thus, the numbers of speaking opportunities, candidate proposals, and accepted moves can differ.

If there is no new grid point within the step size, the neighboring grid point one cell away in the direction of the optimum is presented as the candidate (one-cell move exception). In this case the actual distance moved can exceed $\Delta$, and this candidate also goes through the same accept-or-veto decision. Because the analysis domain $\mathcal{B}$ is the whole range of $\beta$ over which candidates can be computed and the bargaining window $W$ is the range that satisfies the participation conditions of all actors, candidates outside the bargaining window can also be generated in the basic implementation and are vetoed under VI-D (the alternative that moves candidates to the window boundary is in SI-3.5). The cases in which the current proposal does not change are of two kinds. If an actor is at its optimum and passes its turn, the step size is kept, and if $\beta' = \beta$ at the boundary of the analysis domain, the case is treated as a boundary no-move and the step size is multiplied by $\rho$. However, in the basic implementation the candidate does not pass the optimum and the optimum is a grid point inside the analysis domain, so this boundary no-move does not occur, and the branch is kept as a safeguard. It is a different case from the no-move of SI-3.5, in which a candidate moved to the boundary of the bargaining window becomes equal to the current proposal.

The round decay is applied once after a round is completed and before the next proposer is selected, and it is applied even if there was no veto in that round. The round-complete mode checks whether $\Delta < \varepsilon$ after the decay (line 8), and the immediate mode also checks the same condition immediately before every proposal (line 3), so it can terminate in the middle of a round. The upper limit of 4,000 candidate proposals is a safety device that prevents runs from continuing in, for example, the diagnostic specification with the round decay turned off ($\rho_r = 1$), and it is not reached in the baseline specification (whether the upper limit is reached and whether earlier states are revisited are in SI-3.8). If the bargaining window is a single point ($L = U$), $\beta^* = L$ is returned immediately without converting the step size. In all specifications in which the bargaining window opened and the negotiation procedure was run, $L < U$.

The VI-S condition in the pseudocode is written as a mathematical inequality. In the numerical implementation, both the VI-S acceptance test and the exhaustive Pareto comparison on the grid use a tolerance of $10^{-12}$. This is for the numerical comparison of utility values and is separate from the termination threshold $\varepsilon$, which judges whether the step size has become sufficiently small. In this Supplementary Information, ‘seed 46’ means the default seed, and the random speaking orders are generated in each experiment with a seed obtained by adding a value specific to the experiment to the default seed. The comparison of the baseline specification under the three distance metrics and rows 3 and 5 of Table SI-21 used 46 + 270, Table SI-19 used 46 + 700–702 by metric, and Table SI-20 used 46 + 900.

## SI-2.3 Conversion of the step size and the termination threshold by metric (supplements main text Section 2.3)

In the baseline specification, all three metrics use a relative initial step size of 0.500 and a relative termination threshold of about 0.00202 (SI-2.2). The window lengths under the $\beta$, allocation, and net-benefit metrics are 0.0496, 0.0156, and 0.5978, respectively, and the converted termination thresholds $\varepsilon_m$ are $1.00 \times 10^{-4}$, $3.15 \times 10^{-5}$, and $1.21 \times 10^{-3}$, respectively. These displayed values are rounded, and the agreement of the relative fractions is determined by the conversion formula. Because the effective termination threshold is $\max(\varepsilon_\beta, h)$, on a coarse grid reducing $h$ changes not only the spacing with which candidates are represented but also the termination criterion.

## SI-2.4 Proposition S2 — uniqueness of the Kullback–Leibler projection (supplements main text Sections 1.3 and 2.5)

Let $\tilde{p}$ denote the allocation shares of an external allocation, and let $p_i(\beta) = A_i(\beta)/N$ denote the allocation shares that the Boltzmann rule produces at $\beta$ ($N = \Sigma_j A_j(\beta)$ is the total carbon budget to be allocated, SI-1.3). The difference between the two sets of allocation shares is measured by the following Kullback–Leibler (KL) divergence.

$$D_{\mathrm{KL}}(\tilde{p} \| p(\beta)) = \sum_i \tilde{p}_i \ln\left(\frac{\tilde{p}_i}{p_i(\beta)}\right)$$

Here ln is the natural logarithm, and terms with $\tilde{p}_i = 0$ are set to 0. The related computations are presented in SI-2.5.

### Proposition S2. Uniqueness of the KL projection

Suppose that each component of the external allocation shares $\tilde{p}$ is nonnegative and that the components sum to 1. Suppose that all base weights $q_i$ are positive and that the equity indices $\chi_i$ are not all equal. If the admissible domain $\mathcal{B}$ of $\beta$ is a nonempty compact interval, that is, a closed and bounded interval, the following equivalent $\beta$ exists uniquely.

$$\hat{\beta} = \mathrm{argmin}_{\beta \in \mathcal{B}} D_{\mathrm{KL}}(\tilde{p} \| p(\beta))$$

Proof. Let $Z(\beta) = \Sigma_i\, q_i \exp(\beta\, \chi_i)$. Then the part of the KL divergence that depends on $\beta$ is $\ln Z(\beta) - \beta\, \Sigma_i\, \tilde{p}_i\, \chi_i$, and its second derivative is $\frac{\mathrm{d}^2}{\mathrm{d}\beta^2} D_{\mathrm{KL}}(\tilde{p} \| p(\beta)) = \mathrm{Var}_{p(\beta)}(\chi) > 0$. Because all $q_i$ are positive and the $\chi_i$ are not all equal, this variance is positive, and the objective function is strictly convex in $\beta$. In addition, the objective function is continuous and the admissible domain $\mathcal{B}$ is compact, so a minimizer exists, and because of strict convexity the minimizer is unique (a general property of one-dimensional exponential families). ■

### A solution found in the interior of the admissible interval and a solution found at the boundary

If the minimizer is in the interior of the admissible interval, the first derivative of the KL divergence is 0. In this case the external allocation and the Boltzmann allocation have the same mean equity index weighted by the allocation shares.

$$\sum_i \tilde{p}_i\, \chi_i = \sum_i p_i(\hat{\beta}) \chi_i.$$

This relation is called ‘moment matching.’ It means that the mean equity index is the same, and it does not mean that the allocation share of every actor is also the same.

The situation is different if the minimizer is at the boundary of the admissible interval, because a closer Boltzmann allocation may lie outside the admissible interval. At a boundary, moment matching is not required, although it may still hold. The one-sided optimality condition (KKT condition) requires that the KL divergence cannot be reduced further by changing $\beta$ in a permitted direction.

‘Current emission-proportional — window constraint’ in Table SI-5 is an example. If $\beta$ is searched only inside the bargaining window, the solution is the left boundary $\hat{\beta} = 0$, and the moment error is 0.642. In contrast, the equivalent $\beta = -0.402$ in the same table is a value obtained by allowing the negative region outside the baseline analysis domain [0, 0.5]. The two values are therefore results of computations with different ranges of search for $\beta$.

Even when the equivalent $\beta$ is unique, the projected allocation may differ from the original allocation: varying $\beta$ alone need not reproduce every country’s share in an external allocation. We therefore report the equivalent $\beta$ together with the projection error, which measures the remaining difference from the original allocation.

### Computational properties of the Boltzmann allocation path

The Boltzmann allocation path used in Section 1.3 of the main text has the following properties.

First, when $\beta$ is changed continuously, the allocation also changes continuously. When population is used as the base weight, $\beta = 0$ is the population-proportional allocation, and as $\beta$ increases, the fixed composite responsibility–capability index is reflected more strongly. Accordingly, different allocations can be compared on a single continuous path.

Second, take the population shares as the reference distribution. For any finite $\beta$, fix the mean equity index at the value produced by $p(\beta)$. Among all allocation-share distributions with that mean, $p(\beta)$ is the unique distribution that maximizes the relative entropy; that is, it has the smallest KL divergence from the reference distribution. This is a computational property related to the maximum entropy principle (Jaynes 1957).

Third, the ratio of the allocations of two actors is as follows.

$$A_i/A_j = (q_i/q_j) \cdot \exp\{\beta(\chi_i - \chi_j)\}$$

If $q$ is population, the ratio of per capita allocations simplifies as follows.

$$(A_i/q_i)/(A_j/q_j) = \exp\{\beta(\chi_i - \chi_j)\}$$

Therefore actors with the same equity index are allocated the same amount per capita. In addition, even if one actor is divided into several actors with the same equity index, the total allocation of that group does not change as long as the equity index is kept and the sum of the base weights is preserved.

## SI-2.5 Equivalent $\beta$ and projection error of external allocations (supplements main text Section 1.3)

We checked whether allocations proposed outside the Boltzmann rule can be compared on the same $\beta$ axis. An external allocation was expressed as shares by actor, and the $\beta$ with the smallest KL divergence between that distribution and the Boltzmann allocation shares was set as the equivalent $\hat{\beta}$. The definition and the uniqueness condition are presented in Proposition S2.

In the comparison not restricted to the bargaining window, $\beta \in [-2, 0.5]$ was searched at intervals of 0.001. In the window-constrained comparison, only the candidates of this grid inside the baseline bargaining window were used. No speaking orders or random runs were used. The uniqueness of Proposition S2 concerns a continuous admissible interval, and the values in Table SI-5 are approximations found on this grid.

We use four indicators to assess how well the equivalent $\beta$ represents an external allocation. The KL divergence measures the difference between distributions and is minimized to find the closest Boltzmann allocation. The total variation distance is half the sum of the absolute differences in actors’ allocation shares. Under the same total budget, it gives the fraction of the budget that must be transferred among actors to match the two allocations. The moment error is the absolute difference between the two allocations’ mean equity indices. A residual is the external allocation share minus the share at the equivalent $\beta$; a positive residual means that the actor receives a larger share in the external allocation.

Table SI-5 shows that, without the bargaining-window constraint, the current emission-proportional allocation has an equivalent $\beta$ of −0.402. Its total variation distance is 0.268, so moving from the current emission-proportional allocation to the Boltzmann allocation at this $\beta$ would require reallocating about 26.8% of the total budget. China’s residual of +0.1762 means that its share in the external allocation is 17.62 percentage points larger than in the projected allocation. Restricting the search to the baseline bargaining window gives an equivalent $\beta$ of 0 and increases the total variation distance to 0.365. The equal per capita allocation, used as a verification case, coincides with $\beta = 0$, and all errors are 0. Judging fairness requires a separate criterion. Here we report both the equivalent $\beta$ and the projection error. The equivalent $\beta$ locates the closest Boltzmann allocation within the range considered, and the projection error measures how much the allocation shares still differ at that point.

**Table SI-5. Equivalent $\beta$ and projection error of external allocations.**

| Allocation examined | Equivalent $\hat{\beta}$ | KL | Total variation distance | Moment error | Main residuals |
|---|---|---|---|---|---|
| Current emission-proportional | −0.402 | 0.212 | 0.268 | 0.00030 | China +0.1762, Rest of Africa −0.0751, India −0.0411 |
| Equal per capita: for verification | 0.000 | 0.000 | 0.000 | 0 | — |
| Current emission-proportional: window constraint | 0.000 | 0.359 | 0.365 | 0.6419 | — |

Note: The current emission-proportional allocation is based on the 2024 emission shares. A residual is not an amount of carbon budget but a difference in allocation shares. ‘—’ means that the residual in question is not presented separately in the table.

## SI-2.6 Continuous model with strict preferences — proofs of Propositions 4 and 5 (supplements main text Sections 2.5 and 3.2)

This section shows that the influence of the speaking order can remain through the shared step size even without indifferent actors, a computational grid, and a termination threshold. First, it proves that two speaking orders reach different limit points with the same participants and the same initial condition (Proposition 4). Next, it presents sufficient conditions on the initial condition under which the same path is maintained (Proposition 4′) and proves an upper bound on the total distance that can be moved afterward (Proposition 5).

### ① Model and notation

There are 34 actors. The optimum of the 7 actors of group H is $\theta\mathrm{H} = 1.1$, and the optimum of the 27 actors of group L is $\theta\mathrm{L} = -0.1$. Utility decreases with distance from the optimum, and the utility and the reservation utility are as follows.

$$u_i(x) = -(x - \theta_i)^2, \quad \overline{u} = -1.21.$$

Under these conditions, the acceptance interval of group H is [0, 2.2] and that of group L is [−1.2, 1]. The joint bargaining window in which the two intervals overlap is [0, 1]. Within the window, H strictly prefers higher $x$ and L strictly prefers lower $x$, so there are no indifferent actors.

On its turn, an actor proposes a candidate that moves from the current point $x$ toward its optimum by the step size $\Delta$, without passing the optimum.

$$y = x + \mathrm{sign}(\theta_i - x)\min\{\Delta, \ |\theta_i - x|\}.$$

If the candidate is inside [0, 1], it is accepted and the step size is kept. If it is outside the window, the candidate is vetoed with the current point kept, and the step size is multiplied by $\rho$. A vetoed proposal also uses one speaking turn. When the 34 turns are finished, the step size is multiplied by $q$ and the same order is repeated.

The initial condition and the reduction factors are as follows.

$$x_0 = 0.5, \quad \Delta_0 = 0.5, \quad \rho = \frac{1}{2}, \quad q = \frac{4}{5}.$$

This model has no candidate clipping, grid, minimum one-cell move, termination threshold $\varepsilon$, or upper limit on the number of proposals. We therefore compare the limit points as the procedure continues indefinitely, rather than the endpoints at which the procedure stops at a set time.

In the computation, the values up to 100 rounds and 300 rounds were checked with exact rational arithmetic. These numbers of rounds are times of observation and not termination conditions of the model. Below, the lowercase $x_1$ denotes the position at which the first proposal is accepted, and the uppercase $X_r$ denotes the position after $r$ rounds are completed.

### ② Proposition 4: the case in which group H proposes first

Consider the order in which the 7 actors of H propose first and the 27 actors of L follow. We first obtain the position and the step size of the first round and then confirm that no additional veto occurs afterward.

**Proof.** The first proposal reaches the right end of the window as follows and is therefore accepted.

$$y = 0.5 + \min(0.5, \ 0.6) = 1$$

The six subsequent proposals of H all attempt to move to the right from the current point $x = 1$. Each candidate satisfies $1 + \min(\Delta, \ 0.1) > 1$, so all are vetoed. The step size is halved six times and becomes, in turn,

1/4, 1/8, …, 1/128.

After that, each of the 27 actors of L moves to the left by 1/128. Therefore the position after the first round is completed is as follows.

$$X_1 = 1 - \frac{27}{128} = \frac{101}{128}$$

Applying the round decay, the step size of the next round is $q/128$.

Let us compute the path assuming that there is no additional veto afterward. The step size of the $r$-th round after the first round is $q^r/128$. Because the 7 actors of H move to the right and the 27 actors of L move to the left by the same amount, the net change in one round is $-\frac{20q^r}{128}$.

Therefore the position after $R$ rounds are completed is as follows.

$$X_R = \frac{101}{128} - \frac{20}{128}\sum_{r=1}^{R-1} q^r$$

As the number of rounds $R$ increases without bound, this path converges to the following positive limit.

$$x_\infty = \frac{101}{128} - \frac{20}{128}\frac{q}{1-q} = \frac{101}{128} - \frac{80}{128} = \frac{21}{128} = 0.1640625.$$

We now confirm that all candidates on this path are actually inside the window. The highest point immediately after the proposals of H are finished in the second round is

$$\frac{101}{128} + \frac{7q}{128} = 0.8328125 < 1$$

and the highest points of the subsequent rounds are lower. For every round after the first, the end position is the lowest point of that round and remains above the positive limit obtained above. Therefore no candidate outside the window occurs after the first round, and the path above holds without additional vetoes. ■

In the rational computation as well, there were 0 vetoes after the first round up to 300 rounds, and the values at 100 and 300 rounds agreed exactly with the finite-round formula above.

### ③ Proposition 4: the case in which group L proposes first

Now suppose that the 27 actors of L propose first and the 7 actors of H follow. In this case the step size becomes very small in the first round, so the range of the limit is obtained from the upper bound on the distance that can be moved afterward.

**Proof.** The first proposal reaches the left end of the window, $x = 0$, and is accepted. The 26 subsequent proposals of L all satisfy $-\min(\Delta, 0.1) < 0$ and are therefore vetoed. Hence the step size at this point is $\Delta = 2^{-27}$.

In the first round, 7 speaking turns of H remain. Applying the upper bound on the distance of movement of Proposition 5 below, the total distance that can be moved after this point is at most $2^{-27}\left(7+\frac{34q}{1-q}\right) = 143 \cdot 2^{-27} \approx 1.0654 \times 10^{-6}$.

The current point is 0, and all points accepted afterward are also inside the bargaining window. In addition, because the remaining total distance of movement is finite, the limit of the path exists. Therefore the limit lies in the following range.

$$x_\infty \in [0,\ 143 \cdot 2^{-27}]. \quad ■$$

In the rational computation, the positions at 100 and 300 rounds were not exactly 0 but very small positive numbers, of the order of $10^{-524}$ and $10^{-1567}$, respectively. Adding the upper bound on the remaining distance of movement to the position at 100 rounds narrows the upper bound of the limit to about $6.3 \times 10^{-523}$. However, this computation does not prove that the limit is exactly 0.

Combining the results of the two agendas, the difference between the limits of H-first and L-first is at least the following.

$$\frac{21}{128} - 143 \cdot 2^{-27} = \frac{22019953}{134217728} \approx 0.16406143$$

Therefore the difference between the two limits is larger than 0.164. This is the difference between two deterministic speaking orders and is distinguished from ACE, which is computed with the median over random permutations as the reference.

### ④ Proposition 4′: initial conditions under which the same path is maintained

In the H-first example above, the first proposal exactly reached the upper bound $x = 1$. The following proposition presents conditions under which six successive vetoes and a positive limit appear even when the first proposal does not exactly reach the upper bound. The composition of the actors and the reduction factors are the same as in ①, and only the starting point and the initial step size are changed.

**Proposition 4′.** In the H-first agenda, let the initial step size be $\lambda$. If the initial condition satisfies $0 < x_0 < 1, \ \lambda > 0, \ x_1 = x_0 + \lambda \leq 1$ and $x_1 > \max\left\{1 - \frac{\lambda}{32}, \ \frac{107\lambda}{64}\right\}$, the first proposal is accepted at $x_1$. Six successive vetoes then occur, after which the path converges to the following positive limit without further vetoes.

$$x_\infty = x_1 - \frac{107\lambda}{64} > 0$$

**Proof.** Because $x_0 + \lambda \leq 1$, the first proposal is accepted at $x_1$ inside the window.

The step sizes used in the next six proposals are $\lambda, \lambda/2, \ldots, \lambda/32$. The condition for crossing the window boundary even with the smallest step size is $x_1 + \frac{\lambda}{32} > 1$, which is the same as the first sufficient condition. Because the optimum of H, 1.1, is also outside the window, all six candidates lie outside the window even when the candidates are restricted so as not to pass the optimum.

The step size after six vetoes is $\lambda/64$. The total distance that the 27 actors of L move to the left in the first round is $27\lambda/64$. The sum of the net declines of the subsequent rounds is $\frac{20\lambda}{64}\sum_{r=1}^{\infty} q^r = \frac{80\lambda}{64}$, so the limit is as follows.

$$x_\infty = x_1 - \frac{27\lambda}{64} - \frac{80\lambda}{64} = x_1 - \frac{107\lambda}{64}$$

By the second sufficient condition, this value is positive.

It can also be confirmed that the path does not cross the upper bound again afterward. The position immediately after the proposals of H are finished in the next round is $x_1 - \frac{27\lambda}{64} + \frac{7q\lambda}{64} < x_1 \leq 1$, and the highest points afterward are lower. The end position of each round is also higher than the positive limit above. Therefore all subsequent candidates are inside the window and there is no additional veto. ■

The position after $R$ rounds are completed is as follows.

$$X_R = x_1 - \frac{27\lambda}{64} - \frac{20\lambda}{64}\sum_{r=1}^{R-1} q^r$$

The difference between this value and the limit is $\frac{20\lambda}{64}\frac{q^R}{1-q}$. Table SI-6 compares this finite-round formula with the values computed at 300 rounds for three initial conditions.

In the cross-section $\lambda = 0.5$, the analytic interval of $x_0$ that satisfies the sufficient conditions is $x_0 \in (0.484375, \ 0.5]$. Of the 101 initial conditions obtained by varying $x_0$ over 0.47–0.52 at intervals of 0.0005, 32 satisfied the sufficient conditions, and under these conditions the positive limit formula above holds. The positions at 200 rounds of the remaining 69 conditions were all less than $10^{-6}$. From this computation alone, it cannot be judged that the limit outside the sufficient conditions is exactly 0.

This numerical check covers the H-first order on the $\lambda = 0.5$ cross-section. SI-3.1 reports the separate grid experiments for the climate case, including the share of cells in the band under the $\beta$ metric (8.2%) and the ACE values.

### ⑤ Proposition 5: upper bound on the remaining total distance of movement

Proposition 5 bounds how much farther the procedure can move after the current step size has become small. Let the current step size be $\delta^*$, the number of speaking turns remaining in the current round be $m$, and the total number of speaking turns in one round be $n$. Suppose that the step size is multiplied by $q$ each time a round ends, with $0 < q < 1$.

Assume that each move does not exceed the step size at that time and that the step size does not increase within a round. A rule that keeps the step size upon acceptance and keeps or reduces it upon failure satisfies this condition.

**Proposition 5.** The total distance of movement after the current time does not exceed the following.

$$\delta^*\left(m + \frac{nq}{1-q}\right)$$

**Proof.** Each of the $m$ moves remaining in the current round is at most $\delta^*$, so their sum is at most $m\delta^*$.

The step size of the next round is at most $\delta^* q$, and that of the round after is at most $\delta^* q^2$. Therefore the sum of the distances of the $n$ moves in the $r$-th subsequent round is at most $n\delta^* q^r$.

Adding the remaining moves of the current round and the moves of all subsequent rounds gives the following.

$$\text{remaining total distance} \leq \delta^*(m+n\sum_{r=1}^{\infty} q^r) = \delta^*\left(m+\frac{nq}{1-q}\right).$$

The additional reduction due to failures only reduces the step size further and therefore does not cause this upper bound to be exceeded. ■

For example, in the first round of the L-first agenda, immediately after the 27th speaking turn has been processed, we have $\delta^* = 2^{-27}, \; m = 7, \; n = 34$. Therefore the upper bound on the remaining distance of movement is $143 \cdot 2^{-27}$, and the position observed at 300 rounds is also within this bound.

This proposition depends on the condition that a single move does not exceed the current step size. Because the ‘minimum one-cell move’ of the grid algorithm can permit a move larger than the step size, this upper bound is not applied as it stands to an algorithm with that exception.

**Table SI-6. Three initial conditions for which the sufficient conditions were checked**

| $(x_0, \lambda)$ | Position of first acceptance $x_1$ | Sufficient conditions | Predicted limit | Agreement between the 300-round computation and the finite-round formula | Successive vetoes | Vetoes after the first round |
| --- | --- | --- | --- | --- | --- | --- |
| (0.49, 0.5) | 0.9900 | Hold | 0.154062500 | Exact agreement | 6 | 0 |
| (0.5, 0.495) | 0.9950 | Hold | 0.167421875 | Exact agreement | 6 | 0 |
| (0.48, 0.51) | 0.9900 | Hold | 0.137343750 | Exact agreement | 6 | 0 |

Note: ‘Exact agreement’ means that the value from the rational computation and the finite-round formula are the same. It does not mean that the position at a finite round is exactly equal to the limit.

# SI-3. Supplementary experiments for the results of the main text

This section examines why different speaking orders led to different allocations in Section 3 of the main text and whether the difference remains when the conditions change. In SI-3.1–3.3, we vary the starting point and the initial step size and check how much the endpoint depends on the grid spacing and the termination threshold. In SI-3.4–3.7, we examine how far the proposal can move when we change whose step size is reduced after a veto, how proposals outside the bargaining window are handled, or how the residual fund is shared.

In SI-3.8–3.11, we examine the termination rules, the speaking rules, and the allocation of proposal opportunities. We also examine how we identify indifferent actors and handle their proposal turns. In SI-3.12–3.14, we vary the sizes of the preference groups, the calibrated values, and the timing of the benefits of avoided damage. We also compare each actor’s allocation at the two ends of the bargaining window. In SI-3.15–3.18, we check how much the results change when we vary the tie-breaking rule, the value of allocation in excess of demand, the fund, and the precision of the calculation, among other settings.

## SI-3.1 Map of starting points and initial step sizes, and proposal paths (supplements main text Section 3.1 and Figure 3)

In the baseline case under the $\beta$ metric, the negotiation ended well away from the left end of the bargaining window when participants who preferred a higher $\beta$ spoke first. To see whether this also happened under other initial conditions, we kept the fund and the bargaining window fixed and varied the starting point and the initial step size. The block agenda in which actors preferring a high $\beta$ speak first was run with VI-D, P2, and round-complete termination. The grid spacing is $h = 2 \times 10^{-5}$, the termination threshold in terms of $\beta$ is $\varepsilon\beta = 10^{-4}$, and the step size and the termination threshold of the other distance metrics were converted to match the window length under each metric.

Figure 3A–C of the main text shows the results for $41 \times 41 = 1{,}681$ initial conditions obtained by varying the starting point $x_0$ and the initial step-size ratio $\lambda_0$ each over 0.40–0.60 at intervals of 0.005. Because $\lambda_0$ is the ratio of the initial step size to the total length of the window measured under each metric, the $\beta$ position of the first candidate can differ with the distance metric even for the same $\lambda_0$. Endpoints more than 10% of the window width away from the left end ($x > 0.1$) were gathered in a narrow band under all three metrics. There were 138 conditions under the $\beta$ metric (8.2%, $x_0 + \lambda_0 \in [0.985, 1.000]$), 103 under the allocation metric (6.1%, [0.975, 0.985]), and 97 under the net-benefit metric (5.8%, [0.970, 0.980]), and the endpoints inside the band were $x$ = 0.34–0.58. These percentages are shares of the conditions counted in the search range and are not the probability that a large effect occurs in actual negotiations.

The gap from the random agenda was checked at 35 conditions that combine $x_0 \in \{0.45, 0.475, 0.50, 0.525, 0.55\}$ and $\lambda_0 \in \{0.45, 0.475, 0.49, 0.50, 0.51, 0.525, 0.55\}$. To keep differences in sampled speaking orders from affecting the comparison, we used the same 200 random permutations for all initial conditions (seed 46). Under P2, each run repeated its initial order in every round. Under the $\beta$ metric, the median random endpoint was 0.0020–0.0024, $ASI_{90}$ was 0.006–0.007, and ACE$\beta$, the absolute difference between the block endpoint and the random median, was 0.002–0.529. Under the allocation and net-benefit metrics as well, ACE reached 0.39–0.50 at the initial conditions on the band. Figure SI-2 shows this gap under the $\beta$ metric by the positions of the two endpoints. The block endpoint 0.4488 and the ACE$\beta$ 0.4468 under the $\beta$ metric at the baseline initial condition (0.50, 0.50) are the same as 0.449 and 0.447 of the main text when rounded (the value computed in the baseline specification is 0.44879). However, the comparison here used 200 random permutations, and the comparison of the baseline specification in the main text used 500.

In the run records, the 138, 103, and 97 runs under the $\beta$, allocation, and net-benefit metrics in which a large endpoint ($x > 0.1$) remained all followed the same sequence of events. After the first candidate was accepted near the upper bound of the window, the proposals of six actors preferring a high $\beta$ were vetoed in succession, the shared step size became 1/64 of its initial value within the first round, and the subsequent moves could not move the outcome back to the left end. However, a large endpoint was not determined merely by the first candidate being accepted near the upper bound. Under the $\beta$ metric, there were 8 conditions in which the first candidate was accepted at $x \geq 0.985$ but there were only five vetoes and the endpoint fell to $x \leq 0.1$. Meanwhile, at the baseline initial condition, the first candidates under the allocation and net-benefit metrics were at $x = 1.0125$ and 1.0173, respectively. Both lay beyond the upper bound of the window and were vetoed at the first proposal, and the baseline endpoint under these two metrics was $x = 0$. The final position also depends on the subsequent accepted moves, the round decay, and the termination threshold.

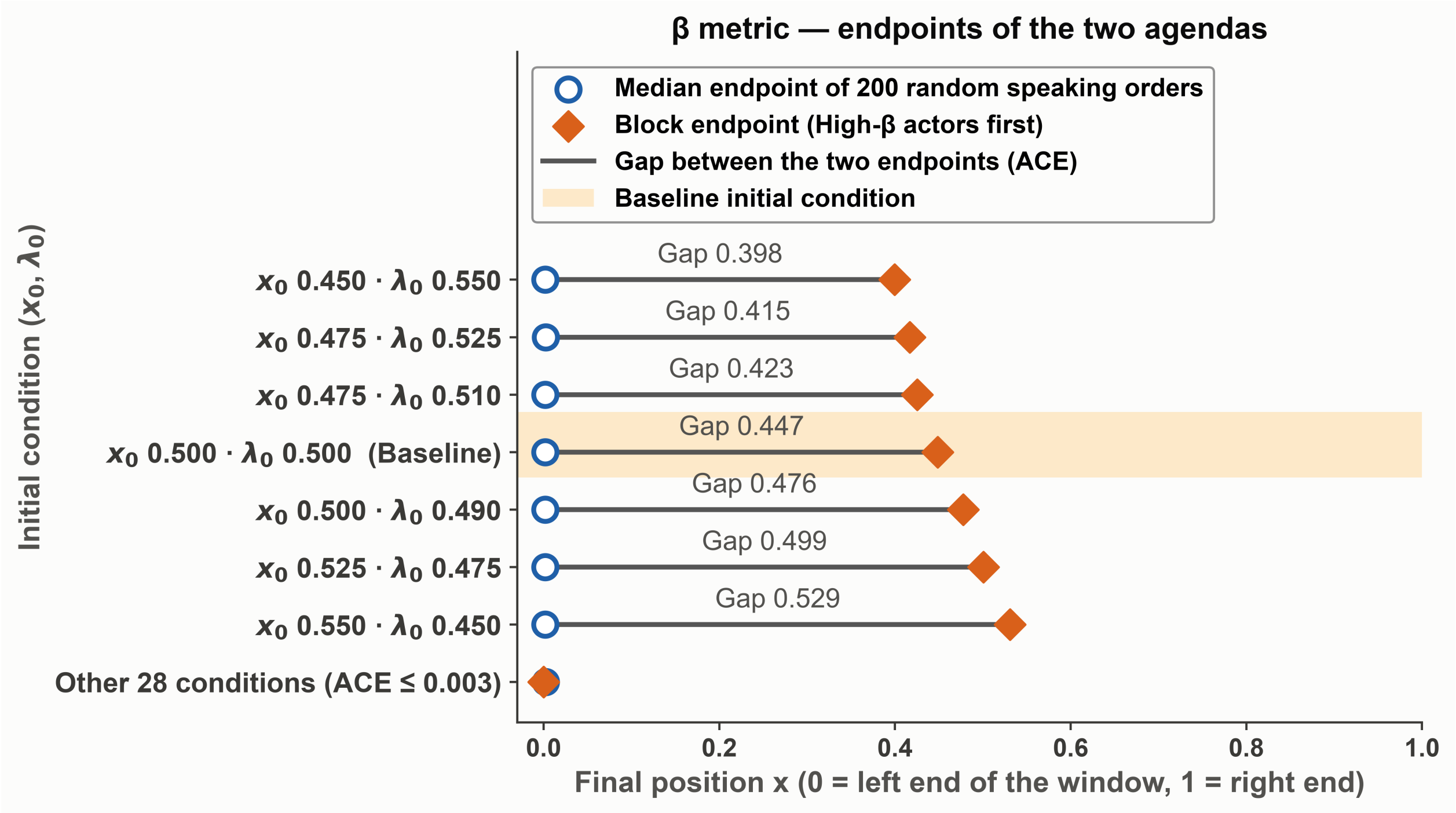

**Figure SI-2. Block endpoints and median random endpoints under the $\beta$ metric.** For each initial condition, the blue circle shows the median endpoint from the same set of 200 random speaking orders. The orange diamond shows the endpoint when actors who prefer a higher $\beta$ speak first. The length of the line between the two points gives the agenda effect (ACE) shown in Figure 3D of the main text. The shaded row marks the baseline initial condition: the negotiation starts at the midpoint of the window ($x_0 = 0.5$), and the initial step size is half the window width ($\lambda_0 = 0.5$). The gap in this case is 0.447. Of the 35 initial conditions tested, the 7 with a gap larger than 0.1 are shown in order from smallest to largest gap. In the other 28 conditions, every block endpoint was zero and every gap was 0.003 or less. The blue circle in the last row shows the largest random-order median among those conditions ($x = 0.0024$).

## SI-3.2 Veto band and block endpoint by grid spacing and termination threshold (supplements main text Section 3.1)

We examined how grid spacing and the termination threshold affect the results. Grid spacing sets how finely $\beta$ is represented, while the termination threshold determines when the procedure stops as the step size decreases. With the $\beta$ metric and the starting point $x_0 = 0.50$ fixed, the initial step-size ratio $\lambda_0$ was varied over 0.47–0.51 at intervals of 0.0005. Here 0.0005 is the interval for searching the initial conditions and is different from the grid spacing $h$ with which the candidate $\beta$ is represented. The grid spacings $h \in \{10^{-4}, 5\times10^{-5}, 2\times10^{-5}, 10^{-5}\}$ and the termination thresholds $\varepsilon \in \{2\times10^{-4}, 10^{-4}, 5\times10^{-5}\}$ were combined, and the conditions in which six successive vetoes occurred were distinguished from the conditions in which the endpoint remained at $x > 0.1$. In the baseline specification the two sets coincide, but they do not necessarily coincide under other numerical settings.

Table SI-7 shows the interval of $\lambda_0$ in which six successive vetoes occurred and the block endpoint under representative settings (the baseline specification is $h = 2\times10^{-5}$, $\varepsilon = 10^{-4}$). The position of the veto band and its grid-based width changed only slightly with the settings, but the position at which the procedure stops inside the band moved to the left as the termination threshold was lowered. On the baseline grid, the endpoint at $\lambda_0 = 0.50$ was 0.619, 0.449, and 0.398 at termination thresholds of $2\times10^{-4}$, $10^{-4}$, and $5\times10^{-5}$, respectively. For the $\beta$ metric at $x_0 = 0.5$, the numerical settings affected the final position within the veto band more than they affected the band’s position or width.

**Table SI-7. Position of the band and block endpoint by grid spacing and termination threshold.**

| $h$ | $\varepsilon$ | Effective $\varepsilon$ | Interval of $\lambda_0$ of the 6-veto band | Grid-based width in $\lambda_0$ | $x(\lambda_0 = 0.50)$ | Range of endpoint $x$ |
|---|---|---|---|---|---|---|
| $1\times10^{-4}$ | $1\times10^{-4}$ | $1\times10^{-4}$ | 0.488–0.502 | 0.0145 | 0.534 | 0.526–0.558 |
| $2\times10^{-5}$ | $2\times10^{-4}$ | $2\times10^{-4}$ | 0.4855–0.500 | 0.015 | 0.619 | 0.609–0.620 |
| $2\times10^{-5}$, baseline specification | $1\times10^{-4}$, baseline specification | $1\times10^{-4}$ | 0.4855–0.500 | 0.015 | 0.449 | 0.441–0.478 |
| $2\times10^{-5}$ | $5\times10^{-5}$ | $5\times10^{-5}$ | 0.4855–0.500 | 0.015 | 0.398 | 0.390–0.410 |
| $1\times10^{-5}$ | $5\times10^{-5}$ | $5\times10^{-5}$ | 0.4855–0.500 | 0.015 | 0.385 | 0.382–0.390 |

Note: These are the results for the cross-section of the $\beta$ metric with $x_0 = 0.50$, and the search interval of $\lambda_0$ is 0.0005. The effective termination threshold is $\max(\varepsilon, h)$. The ‘grid-based width in $\lambda_0$’ is the largest $\lambda_0$ in the six-veto band minus the smallest, plus the search interval 0.0005. It is not the length of a continuous interval. The last column is the range of endpoints inside the band of 6 successive vetoes. Of the 12 settings tested, only 5 representative ones are presented.

## SI-3.3 Grid refinement with a fixed or decreasing termination threshold (supplements main text Section 3.1)

We checked in two stages how much the block endpoint depends on the computational precision and the termination criterion. In stage 1, the termination threshold was fixed and only the grid was refined. In stage 2, the grid and the termination threshold were reduced together so that moves continued down to smaller step sizes.

With the baseline fund and bargaining window kept, three initial conditions were compared under the $\beta$ metric: the baseline condition $(x_0, \lambda_0) = (0.5, 0.5)$, a condition inside the band adjacent to the baseline (0.5, 0.495), and a condition outside the band just above it (0.5, 0.505).

The common procedure is the block agenda in which actors preferring a high $\beta$ come first, with VI-D, P2, and round-complete termination, and $\rho = 0.5$ and $\rho_r = 0.8$. The analysis domain was kept at [0, 0.5]. The comparison was carried out after confirming that the baseline endpoint $x = 0.44879$ is reproduced under the default settings $h = 2\times10^{-5}$ and $\varepsilon = 10^{-4}$. Because the random agenda was not run, no new ACE was computed.

The criterion for judging stability was set before the computation. If the changes in the endpoint in two successive refinements were both $|\Delta x| \leq 0.001$, the result was judged ‘stable in the observed range.’ If this criterion was not met, up to two levels were added in that stage, and if it was still not met after that, the result was recorded as ‘convergence not confirmed.’ This is a criterion for judging whether the change became small in the range tested and is not a proof of mathematical convergence.

In stage 1, $\varepsilon = 10^{-4}$ was kept and $h$ was reduced from $2\times10^{-5}$ to $6.25\times10^{-7}$. In Table SI-8, the baseline endpoint fell from 0.4488 to 0.4298. The changes in the last two refinements were 0.001119 and 0.000353; the former exceeded the 0.001 criterion for ‘stable in the observed range’, so stability could not be concluded. For the neighboring condition inside the band, the last two changes were 0.001170 and 0.000907; the former again exceeded the criterion. The last computed values, 0.4298 and 0.4310, therefore cannot be interpreted as limit values.

In stage 2, $h/\varepsilon = 0.025$ was kept while the two values were reduced together from $(\varepsilon, h) = (10^{-4}, 2.5\times10^{-6})$ to $(6.25\times10^{-6}, 1.5625\times10^{-7})$. The baseline endpoint kept falling from 0.4313 to the last computed value 0.3229, and the last two changes (0.015019, 0.007582) were also larger than the criterion. The neighboring condition inside the band also did not meet the stability criterion, and its last endpoint was 0.3248.

The number of accepted moves in the baseline condition increased from 232 to 640, because moves with smaller step sizes continued as the termination threshold was lowered. In the condition outside the band ($\lambda_0 = 0.505$), the endpoint was 0 at all levels run.

At both the baseline initial condition and the neighboring condition inside the band, the block endpoint remained away from the left end across the refinements tested. Its position varied with the termination threshold. Whether the endpoints converge as $\varepsilon$ approaches zero, and to what value, remains open.

**Table SI-8. Block endpoint when the grid spacing and the termination threshold were reduced in stages.**

| Stage | $\varepsilon$ | $h$ | Baseline $x$ | Inside-band $x$ | Outside-band $x$ | Baseline: number of accepted moves | Baseline: final step size/window width |
| --- | --- | --- | --- | --- | --- | --- | --- |
| 1 | 0.0001 | $2 \times 10^{-5}$ | 0.4488 | 0.4435 | 0.0000 | 232 | 0.00164 |
| 1 | 0.0001 | $6.25 \times 10^{-7}$ | 0.4298 | 0.4310 | — | 232 | 0.00164 |
| 2 | 0.0001 | $2.5 \times 10^{-6}$ | 0.4313 | 0.4330 | 0.0000 | 232 | 0.00164 |
| 2 | $6.25 \times 10^{-6}$ | $1.5625 \times 10^{-7}$ | 0.3229 | 0.3248 | — | 640 | 0.00011 |

Note: These are the results for the cross-section of the $\beta$ metric with $x_0 = 0.5$. Baseline, inside the band, and outside the band are $\lambda_0 = 0.5$, 0.495, and 0.505, respectively, and ‘—’ is a level that was not run for that initial condition. Stage 1 is grid refinement with $\varepsilon$ fixed and stage 2 is simultaneous reduction with $h/\varepsilon = 0.025$ kept, and only the reference (first) setting and the last setting of each stage are presented, with the intermediate settings omitted. To distinguish the purposes of the two stages, the common setting $(\varepsilon, h) = (10^{-4}, 2.5 \times 10^{-6})$ is shown as the first of stage 2.

## SI-3.4 Step-size adjustment rule — shared step size versus proposer-specific step size (supplements main text Section 3.2)

To check whether the failure of one participant’s proposal also reduces the room for movement of other participants, we changed the way the step size is managed. With the baseline fund and bargaining window kept, the same block agenda and the same 500 random speaking orders were run under P2. The round decay factor $\rho_r$ was also kept the same.

In the shared mode, all use a single step size, and it is reduced whenever anyone’s proposal is vetoed. In the proposer-specific mode, each starts from the initial step size $\Delta_0$, and only the step size of the actor whose proposal was rejected is reduced. As an auxiliary comparison, a specification in which each initial step size is reduced to $\Delta_0/n$ was also computed. However, matching the sum of the individual initial step sizes to $\Delta_0$ does not make the total room for movement the same as in the shared mode.

In the proposer-specific mode as well, the same decay factor $\rho_r$ is applied to all individual step sizes when a round ends. In the round-complete mode, the procedure terminates when even the largest individual step size after the decay is smaller than the termination threshold of the metric in question, and the other reasons for termination follow Algorithm S1.

Table SI-9 compares the block endpoint and the results of the random agenda under the three modes. Under the shared mode, the block endpoint was $x = 0.449$. Under the proposer-specific mode in which each actor starts from $\Delta_0$, it was $x = 0$. The accepted moves increased from 232 to 426, and ACE$\beta$, the gap from the random median, decreased from 0.447 to 0.001. The boundary vetoes instead increased from 6 to 10. Therefore what mattered in this comparison was not the number of vetoes itself but whether the veto of one participant also reduces the step size of other participants. In the auxiliary specification in which each starts from $\Delta_0/n$ as well, the block endpoint was $x = 0$ and ACE$\beta$ was 0.002.

This result is a comparison at the time each procedure terminated in the baseline specification. To separate the difference in the time of termination from the effect of the way the step size is managed, a comparison after proceeding to the same round is presented in SI-3.6.

**Table SI-9. Block endpoint and results of the random agenda by the way the step size is managed.**

| Step-size management | Block endpoint $x$ ($\beta$ metric) | Block: number of boundary vetoes | Block: number of accepted moves | Random median $x$ | $ACE_\beta$ |
| --- | --- | --- | --- | --- | --- |
| Step size shared by all (baseline specification) | 0.449 | 6 | 232 | 0.002 | 0.447 |
| Proposer-specific step size: each starts from $\Delta_0$ | 0.000 | 10 | 426 | 0.001 | 0.001 |
| Proposer-specific step size: each starts from $\Delta_0/n$ | 0.000 | 0 | 244 | 0.002 | 0.002 |

## SI-3.5 Separating the rule that adjusts candidates to the window boundary from the no-move rule (supplements main text Section 3.2 and Table 5)

We examined separately the effects of rejecting candidates outside the window and reducing the shared step size after rejection. Holding the baseline fund, bargaining window, and speaking rule P2 fixed, we compared the following three ways of handling candidates.

- **A — current rule:** candidates are restricted only to the analysis domain $\mathcal{B}$. If a candidate is outside the bargaining window and is vetoed, the shared step size is multiplied by $\rho$.
- **B — adjustment to the window boundary:** a candidate outside the window is moved to the boundary grid point of the bargaining window. If the adjusted candidate equals the current point and no move can be made, the shared step size is multiplied by $\rho$.
- **C — adjustment to the window boundary with the step size kept upon a no-move:** candidates are handled as in B, but the step size is not reduced even if no move can be made at the boundary.

In all three modes, the decay of the step size at the end of a round, the speaking turns and the division into rounds, and the rule of terminating when all actors are at their optima are the same. For the block agenda, we tested eight initial conditions with $x_0 = 0.5$ under each of the three distance metrics, giving 24 combinations. These initial conditions include the baseline condition and, for each metric, the two ends of the band of large endpoints and the cells just outside it. For the random agenda, we used the same 500 speaking orders at the baseline initial condition.

In Table SI-10, the endpoint under the $\beta$ metric at the baseline condition was $x = 0.449$ for both A and B. Whether proposals outside the window are treated as vetoes or as no-moves at the boundary, the same endpoint remained when the shared step size was reduced. Under the allocation and net-benefit metrics, B moved the first candidate to the upper bound of the window so that it was accepted, and the endpoints, which were $x = 0$ under A, changed to 0.437 and 0.435, respectively. The effect of the boundary adjustment differed with the initial condition and the distance metric: under the $\beta$ metric at $(x_0, \lambda_0) = (0.5, 0.49)$, the endpoint was 0.478 under A but 0 under B. In contrast, under C, which does not reduce the step size after a no-move, the endpoint was $x = 0$ in all 24 combinations. The results of the random agenda hardly changed, and under all three metrics and all three modes the median endpoint was 0.0020 and $ASI_{90}$ was 0.006.

**Table SI-10. Block endpoint $x$ by candidate-handling mode under eight initial conditions and three distance metrics**

| Initial condition $(x_0, \lambda_0)$ | $\beta$ metric: A / B / C | Allocation metric: A / B / C | Net-benefit metric: A / B / C |
| --- | --- | --- | --- |
| (0.5, 0.5), baseline | 0.449 / 0.449 / 0.000 | 0.000 / 0.437 / 0.000 | 0.000 / 0.435 / 0.000 |
| (0.5, 0.49) | 0.478 / 0.000 / 0.000 | 0.000 / 0.477 / 0.000 | 0.000 / 0.471 / 0.000 |
| (0.5, 0.485) | 0.000 / 0.000 / 0.000 | 0.474 / 0.000 / 0.000 | 0.000 / 0.475 / 0.000 |
| (0.5, 0.505) | 0.000 / 0.436 / 0.000 | 0.000 / 0.426 / 0.000 | 0.000 / 0.423 / 0.000 |
| (0.5, 0.475) | 0.000 / 0.000 / 0.000 | 0.472 / 0.000 / 0.000 | 0.470 / 0.000 / 0.000 |
| (0.5, 0.47) | 0.000 / 0.000 / 0.000 | 0.000 / 0.000 / 0.000 | 0.479 / 0.000 / 0.000 |
| (0.5, 0.48) | 0.000 / 0.000 / 0.000 | 0.469 / 0.000 / 0.000 | 0.473 / 0.000 / 0.000 |
| (0.5, 0.465) | 0.000 / 0.000 / 0.000 | 0.000 / 0.000 / 0.000 | 0.000 / 0.000 / 0.000 |

Note: Each cell is in the order A / B / C. A is the mode that vetoes candidates outside the window and reduces the shared step size, B is the mode that moves candidates to the window boundary and reduces the shared step size upon a no-move, and C is the mode that makes the same adjustment of candidates as B but keeps the step size upon a no-move. The numbers of events at the baseline condition

are presented in Table 5 of the main text.

## SI-3.6 Comparison of step-size rules at the same round (supplements main text Section 3.2 and Proposition 5)

We checked whether the difference in results due to the way the step size is managed arose merely because the procedures stopped at different times. For this purpose, in the continuous model with strict preferences and no termination threshold, the three rules were run to the same round and the positions were then compared. We then computed the upper bound on the distance that can still be moved and examined whether the difference could disappear if the repetition continued.

As in the model of Section 2.5 of the main text, 7 actors of group H, which prefers a high $x$, and 27 actors of group L, which prefers a low $x$, participate. The bargaining window is [0, 1] and the starting point is $x_0 = 0.5$. The two agendas, H-first and L-first, are compared, and random draws and the fund are not included in the model. The ways of managing the step size are as follows.

- **S — shared step size:** all share a step size with an initial value of 0.5, and the shared step size is halved when a proposal is vetoed.
- **P — proposer-specific step size:** each uses a step size with an initial value of 0.5, and only the step size of the actor whose proposal was rejected is halved.
- **N — no additional reduction after a failure:** all share a step size with an initial value of 0.5, but the step size is kept even when a proposal is vetoed.

All three rules veto candidates outside the window, and a vetoed proposal also uses one speaking turn. When the 34 turns are finished, the step size is multiplied by $q = 0.8$. The veto shrink factor of S and P is $\rho = 0.5$, and there is no grid and no termination threshold.

The position was observed immediately after the last speaking turn of each round was processed and before the round decay was applied. If the shared step size at that time is $\Delta$ and the individual step sizes are $\Delta_i$, the upper bounds on the subsequent distance of movement according to Proposition 5 are as follows ($n = 34$).

$$\text{bound for S and N} = \frac{nq\Delta}{1-q}, \quad \text{bound for P} = \frac{q\sum_i \Delta_i}{1-q}.$$

The upper bound for P applies the argument of Proposition 5 to each proposer and holds in the setting of this section, in which each proposer speaks once per round. This bound limits the total distance of all future moves. If the current distance between two paths exceeds the sum of their remaining-distance bounds, their future positions remain separated by a positive distance even if both move toward each other.

In Table SI-11, at round 50 of the H-first agenda, S was at $x = 0.164074$ and P and N were at $x = 0$, and the differences in position between S and P and between S and N were each larger than the sum of the upper bounds on the distance of movement of both. Even taking all remaining possibilities of movement into account, the subsequent difference in position remains at least 0.1638 between S and P and at least 0.1628 between S and N, so it does not disappear even if the repetition is continued further.

In the L-first agenda, the limits under all three rules lay at 0 or above and within $10^{-8}$. The upper bound of the limit obtained by adding the upper bound on the distance of movement to the position of S at round 100, about $3.09 \times 10^{-524}$, was about $6.3 \times 10^{-523}$, the upper bound of the limit obtained from the round-100 data of P was about $4.1 \times 10^{-9}$, and that of N was about $9.4 \times 10^{-9}$ when the computation was carried to round 103 (these are ranges guaranteed by the observed position and the remaining distance of movement and are not a proof that the limit is exactly 0).

The effect of the step-size rule differed between the two speaking orders tested. With H first, the position under the shared step-size rule remained separated from the positions under the other two rules. With L first, the limits under all three rules lay between 0 and $10^{-8}$.

**Table SI-11. Position $x$ at the same round and the upper bound on the subsequent distance of movement.**

| Agenda | Round | S: $x$ (upper bound) | P: $x$ (upper bound) | N: $x$ (upper bound) | S−P | $\lvert S−P \rvert$ > sum of upper bounds |
| --- | --- | --- | --- | --- | --- | --- |
| H-first | 50 | 0.164074 ($1.9 \times 10^{-5}$) | 0 (0.0002) | 0 (0.0012) | +0.164074 | Yes |
| H-first | 100 | 0.164063 ($2.7 \times 10^{-10}$) | 0 ($3.2 \times 10^{-9}$) | 0 ($1.7 \times 10^{-8}$) | +0.164063 | Yes |
| L-first | 100 | $3.09 \times 10^{-524}$ ($6.0 \times 10^{-523}$) | $4.14 \times 10^{-10}$ ($3.7 \times 10^{-9}$) | $9.32 \times 10^{-10}$ ($1.7 \times 10^{-8}$) | about $-4.14 \times 10^{-10}$ | No |

Note: The values in parentheses are the upper bounds on the total distance of movement after the time of observation. ‘Yes’ in the last column means that the difference between the two paths cannot be eliminated even by subsequent moves. ‘No’ means that this inequality alone cannot guarantee that a difference remains. The result confirming that the limit of N in L-first is within $10^{-8}$ is based

on the round-103 data, not on round 100 in the table.

## SI-3.7 Starting point, residual-fund rule, and the possibility of moving under VI-S (supplements main text Section 3.3 and Figure 5)

The influence of the starting point was checked first. With the baseline fund and bargaining window, the starting points $x_0 = 0$, 0.25, 0.5, 0.75, and 1 (relative positions within the window) were compared. For VI-D, which compares with the disagreement outcome, the same 500 random speaking orders were applied in common to the five starting points, and within the same speaking order the five endpoints coincided exactly in all permutations (Figure 5A of the main text). Under VI-S with only the minimum required transfers, we performed 200 runs from each starting point. No move was accepted in any run, so the procedure remained at its starting point (Figure 5B of the main text).

Next, by changing the rule for treating the residual fund, we checked whether the reason moves stop under VI-S is that it judges against the current proposal, or whether it also depends on the way the fund is paid.

The residual fund is the amount of the common fund $F$ that remains after the minimum transfers $G(\beta)$ required for all participants have been paid. In the baseline specification it is not spent. The five rules compared are: not spent, equal per actor, proportional to population, proportional to emissions, and proportional to the minimum-transfer claims.

Using the baseline fund and bargaining window, we started at the midpoint of the window. For each residual-fund rule, we ran VI-D and VI-S 300 times each under P2. Together with this, all 2,481 grid points inside the window were examined to check whether, at each point, there is an improving alternative that is not unfavorable to anyone.

If an alternative is no worse than the current point for all participants and better for at least one participant, the current point is said to be Pareto dominated by that alternative. In Table SI-12, when the residual fund was not spent or was divided in proportion to the minimum-transfer claims, there was no Pareto-dominated grid point, and all runs of VI-S stayed at the starting point, so the median endpoint was $x = 0.500$. When the residual fund was shared equally, in proportion to population, or in proportion to emissions, an improving alternative existed at 2,480 of the 2,481 grid points in the baseline window. Under each of these three rules, every VI-S run moved from the starting point. The median endpoint was $x = 0$ under each rule, and the share of runs ending near the left boundary ranged from 94.0% to 95.7%. Under VI-D, the median endpoint ranged from 0.000 to 0.002 across all five transfer rules.

**Table SI-12. Pareto dominance and procedure results by rule for treating the residual fund.**

| Treatment of the residual fund | Number of Pareto-dominated grid points | VI-S path-freeze rate | VI-S unchanged-endpoint rate | VI-S median $x$ | VI-S near-left-end rate* | VI-D median $x$ |
| --- | --- | --- | --- | --- | --- | --- |
| Not spent, baseline specification | 0/2,481 | 1.000 | 1.000 | 0.500 | 0.000 | 0.000 |
| Equal | 2,480/2,481 | 0.000 | 0.000 | 0.000 | 0.957 | 0.002 |
| Proportional to population | 2,480/2,481 | 0.000 | 0.000 | 0.000 | 0.940 | 0.000 |
| Proportional to emissions | 2,480/2,481 | 0.000 | 0.000 | 0.000 | 0.953 | 0.002 |
| Proportional to claims | 0/2,481 | 1.000 | 1.000 | 0.500 | 0.000 | 0.002 |

Note: The path-freeze rate is the proportion of runs with no accepted move at all, and the unchanged-endpoint rate is the proportion of runs in which the endpoint is less than $5 \times 10^{-4}$ in terms of $\beta$ away from the starting point. For each residual-fund rule, we ran VI-D and VI-S 300 times each. Under VI-D, a given speaking order leads to the same endpoint under all five residual-fund rules. The median endpoints of 0.000–0.002 reflect the separate samples of 300 speaking orders drawn for the five rules. The baseline comparison used 500 speaking orders.

*The near-left-end rate is the proportion of runs in which the final $\beta$ is less than $5 \times 10^{-4}$ away from the left boundary $L$ of the window. With the baseline window width of 0.0496, this corresponds to $x$ less than about 0.0101, and it is distinguished from the proportion that reached exactly $x = 0$.

## SI-3.8 Paired comparison of the termination rules and the round decay (supplements main text Section 3.4 and Figure 6)

Round-complete termination, which stops after a round is completed, and immediate termination, which checks the termination condition before each proposal, were compared in pairs with the same initial speaking order and the same draw conditions. We used the baseline fund and bargaining window, VI-D, and the $\beta$ metric. For each speaking rule P1–P4, we ran each termination rule 500 times. The endpoints of all 500 pairs matched exactly under all four speaking rules. P1 ended after all of the first list of speakers had been used, and P2–P4 terminated under both termination rules when the step size became smaller than the threshold at a round boundary.

In the six agenda compositions of Figure 6B of the main text as well, the endpoints of the two termination rules were the same (high optima first $x = 0.449$, low optima first 0.643, large emitters first 0.000, small emitters first 0.002, losers first 0.000, winners first 0.000).

The role of the round decay was also checked. Under P2, 300 runs at each of $\rho_r = 0.7$, 0.8, and 0.9 gave $ASI_{90}$ values of 0.007, 0.006, and 0.006, respectively. At $\rho_r = 1$, which removes the round decay, all 200 runs reached the upper limit on the number of proposals and revisited a previous state with the same current point, position in the speaking order, and step size. The median proposal number at the first revisit was 29. The condition $0 < \rho_r < 1$ of Proposition 2 guarantees finite termination by reducing the step size every round even without vetoes, and this guarantee disappears if the decay is removed. This agreement and these results are limited to the conditions tested.

## SI-3.9 Tail distribution of the speaking rules, multiple seeds, and the initial step size (supplements main text Sections 2.6.2 and 3.4 and Figures 6A and 7B)

We checked whether the reduction of order sensitivity through repetition appears only in a particular random sample. We also examined whether large endpoints remain outside the middle 90% range shown by $ASI_{90}$. Separately, in the comparison that changes the temperature target and the funding multiple, we checked how much the results differ with the initial step size.

### ① Comparison of several random samples and rare endpoints

With the baseline fund and bargaining window, we ran each of P1–P4 500 times for each of five random seeds, giving 2,500 runs per speaking rule. Table SI-13 shows the endpoint distribution pooled over the five seeds and $ASI_{90}$ by seed. $ASI_{90}$ of P2–P4 changed little with the seed, but for P1, in which each actor has only one proposal opportunity, it was 0.865–0.960 by seed and 0.960 when pooled over the five seeds. The 0.775 of the main text is not this pooled value; its speaking orders were generated with seed 46 + 4.

The middle part of the distribution and rare outcomes need to be distinguished. In the pooled sample of 2,500 runs per rule, P4 had an $ASI_{90}$ of 0.010. Two P4 runs ended above $x = 0.1$, including one above $x = 0.5$. All observed P2 and P3 endpoints were at or below $x = 0.1$.

### ② Influence of the initial step size under the temperature and fund conditions

We compared $\lambda_0 = 0.25$ and 0.5 to see whether the results of Figure 7B of the main text differ with the initial step size (P2, the bargaining window recomputed under each temperature and fund condition, 200 random runs per cell). In Table SI-14, $ASI_{90}$ decreased as the funding multiple increased for both initial step sizes at the tested temperature targets of 1.7–2.0°C. The † at 1.5°C marks specifications in which the bargaining window was cut off at the boundary of the analysis domain, so they must be read separately from the other conditions. Because this computation differs from the comparison of the baseline specification in the number of runs and the seed, the values for the same temperature and fund condition are not compared as results of the same sample.

**Table SI-13. Tail distribution by speaking rule: five seeds × 500 runs.**

| Speaking rule | Median $x$ | $ASI_{90}$ | $ASI_{98}$ | Full range | Count of $x > 0.1$ /2,500 | Count of $x > 0.5$ /2,500 | $ASI_{90}$ by seed |
| --- | --- | --- | --- | --- | --- | --- | --- |
| P1: one proposal opportunity per actor | 0.000 | 0.960 | 1.000 | 1.000 | 1,173 | 327 | 0.865 / 0.960 / 0.865 / 0.960 / 0.865 |
| P2: fixed order repeated | 0.002 | 0.006 | 0.008 | 0.012 | 0 | 0 | 0.006 / 0.006 / 0.006 / 0.006 / 0.006 |
| P3: redrawn each round | 0.002 | 0.006 | 0.010 | 0.012 | 0 | 0 | 0.006 / 0.006 / 0.006 / 0.006 / 0.006 |
| P4: drawn with replacement each turn | 0.002 | 0.010 | 0.015 | 0.603 | 2 | 1 | 0.010 / 0.009 / 0.010 / 0.008 / 0.010 |

Note: The statistics other than $ASI_{90}$ by seed are values pooled over the 2,500 runs of the five seeds. $ASI_{98}$ is the 1–99th percentile width, and the full range is the difference between the observed maximum and minimum. The counts are results observed in this sample. $P(x > 0.5)$ is the corresponding count divided by 2,500 and is 13.08%, 0%, 0%, and 0.04% for P1–P4, respectively.

**Table SI-14. Comparison of initial step sizes in the temperature–fund heatmap.**

| Temperature target $T$ / funding multiple $f$ | 1.05 | 1.15 | 1.25 | 1.50 | 2.00 |
| --- | --- | --- | --- | --- | --- |
| 1.5°C | 0.326 / 0.316 | 0.047† / 0.047† | 0.047† / 0.047† | 0.047† / 0.047† | 0.047† / 0.047† |
| 1.7°C | 0.016 / 0.020 | 0.006 / 0.007 | 0.004 / 0.004 | 0.002 / 0.002 | 0.001 / 0.001 |
| 1.8°C | 0.019 / 0.019 | 0.006 / 0.006 | 0.004 / 0.004 | 0.002 / 0.002 | 0.001 / 0.001 |
| 2.0°C | 0.014 / 0.014 | 0.005 / 0.005 | 0.003 / 0.003 | 0.001 / 0.002 | 0.001 / 0.001 |

Note: Each cell gives $\mathrm{ASI}_{90}$ first for $\lambda_0 = 0.25$ and then for $\lambda_0 = 0.5$ (P2, 200 runs per setting). † marks a window truncated at the boundary of the analysis domain.

## SI-3.10 Computational experiment on the rules of representation (supplements main text Section 3.5 and Figure 8)

We compared the effects on the endpoint of who is given proposal opportunities and how indifferent actors use those opportunities. We computed five specifications. Four crossed the actor-symmetric and population-proportional rules with proposals under the baseline tie-breaking rule and with abstention. The fifth combined direction-balanced proposal opportunities with proposals under the baseline tie-breaking rule.

In the baseline bargaining window [0, 0.0496], VI-D, the $\beta$ metric, and round-complete termination were kept. Each specification was run 500 times with seed 46. One round consists of 34 speaking turns, and the list of proposers was set anew every round.

### ① How proposal opportunities are allocated

Under the actor-symmetric rule, each of the 34 actors receives one opportunity, and a new permutation determines the order in each round, as in P3. Under the population-proportional rule, 34 draws are made with replacement, with the population shares as selection probabilities. An actor may therefore appear several times in a round or not at all. Under the direction-balanced rule, each round consists of 17 pairs, with one actor drawn from each of two groups: the 24 classified as proposing toward lower $\beta$ and the 10 classified as proposing toward higher $\beta$ at the window center. Draws within each group are with replacement, and the order within each pair is random.

The groups are defined under the baseline specification and then held fixed. Equal numbers of opportunities for the two groups therefore do not imply that proposals in the two directions remain equally frequent after the current proposal changes. The population-weighted specification in Figure 7 of the main text repeats the initially drawn list of proposers every round, as in P2. The population-proportional rule in this section draws a new list every round. The population-weighted and emission-weighted specifications of Figure 7A of the main text form the initial list of proposers by drawing 34 times with replacement with the population shares and the emission shares, respectively, as selection probabilities. Therefore the same actor can be drawn several times or not at all.

### ② Identification of indifferent actors and treatment of their turns

Actors whose change in policy net benefit across the whole bargaining window is smaller than the following criterion were identified as indifferent actors.

$$\frac{\max_W s_i - \min_W s_i}{\max_W |s_i| + 10^{-12}} < 10^{-6}.$$

The $10^{-6}$ on the right-hand side is the identification threshold, and the $10^{-12}$ in the denominator is a value for avoiding division by 0. In the baseline specification, the actors that meet this criterion are the ten actors India, Brazil, Egypt, Pakistan, the Philippines, Nigeria, Bangladesh, AOSIS, the Rest of Africa, and the Rest of Americas.

Across the whole bargaining window, their allocation exceeds demand, so their abatement cost is 0, and they place no additional value on allocation in excess of demand, so their policy net benefit does not change even when $\beta$ changes. Under the baseline tie-breaking rule, which chooses the smallest $\beta$ among several optima, their proposal target is set to $\beta = 0$. This does not mean that they strictly prefer a low $\beta$; one of several points that give the same utility is selected as the representative point. Under abstention, when they receive a turn only the proposal is omitted and the turn is counted as used, so the length of a round, 34, and the timing of the round decay are maintained, and they keep the veto over other proposals.

### ③ Distinction between proposal direction and the position of the optimum

Table SI-15 divides the proposal directions at the center of the window by the position of the optimum and by whether the actor is indifferent. The ten indifferent actors are classified in the low-$\beta$ direction because of the tie-breaking rule, and if they abstain, the directions of the remaining 24 actors that propose are 14 low-$\beta$ and 10 high-$\beta$. The extended domain [0, 2] was used to check the positions of the optima, and the $\beta_i^{\mathrm{P}}$ obtained in the analysis domain [0, 0.5] were used for the proposal targets of the actual procedure and the sorting of the block.

**Table SI-15. Proposal direction by optimum location and indifference.**

| Proposal direction at the center of the window | Strict optimum at $\beta = 0$ | Indifferent | Selected interior optimum | Optimum to the right of the window |
| --- | --- | --- | --- | --- |
| Low-$\beta$ direction, 24 actors | 12 | 10 | 2 | 0 |
| High-$\beta$ direction, 10 actors | 0 | 0 | 3 | 7 |

## SI-3.11 Indifference identification threshold and tie-breaking alternatives (supplements main text Section 3.5)

Even when the identification threshold for indifferent actors was changed to $10^{-8}$, $10^{-7}$, $10^{-6}$, and $10^{-5}$, the indifferent actors were the same ten, and the results of applying abstention to actor-symmetric (the P3 type with a new permutation every round) and population-proportional (redrawn every round) also did not change with the threshold.

In contrast, when the proposal direction was set at random at each turn, an endpoint distribution different from that of abstention appeared. Under the actor-symmetric rule, the median $x$ was 0.097 [0.063, 0.125] for abstention and 0.098 [0.022, 0.163] for proposals in a random direction. Under the population-proportional rule, the corresponding values were 0.859 [0.713, 0.867] and 0.845 [0.543, 0.871] (the brackets are the 5–95th percentiles of the endpoint distribution). Under both rules for allocating proposal opportunities, this range was wider when indifferent actors proposed in a random direction.

This comparison changes only the treatment of turns without changing the indifferent preferences themselves, and in this implementation abstention and keeping the current proposal are the same treatment, which omits the move of that turn.

## SI-3.12 Settings of the experiment on the composition of preference groups (supplements main text Section 3.6 and Figure 9)

We checked the effects of the sizes of the preference groups and the possibility of boundary vetoes on the outcome. In a grid model that does not use climate data, the total number of actors was kept at 34, and the number $k$ of actors with a high optimum was varied from 1 to 33. The remaining actors were given a low optimum.

For the optima of the two groups, the case in which they are placed at the two ends of the window, 0 and 1, was compared with the case in which they are placed outside the window, at −0.1 and 1.1. In the former, proposals do not go beyond the optimum, so no boundary veto occurs. In the latter, a proposal toward the optimum can go outside the window and be vetoed.

The bargaining window is [0, 1], the analysis domain is [−0.2, 1.2], the grid spacing is 0.002, and the starting point is 0.5. The speaking rule P2 was used. All actors shared an initial step size of 0.5. A veto halved the shared step size. At the end of each round, the shared step size was multiplied by 0.8. The procedure stopped if the resulting step size was below 0.002. For each $k$, 200 random speaking orders were generated with seed $46 + 600 + k$. The block agenda was sorted in descending order of the optimum, and the existing order was kept among actors with the same optimum.

The order sensitivity and the block endpoint by $k$ are presented in Figure 9 of the main text.

## SI-3.13 Sensitivity to the climate calibration and the timing of avoided-damage benefits (supplements main text Sections 3.6 and 3.7 and Table 8)

We checked how much the results of the climate case depend on calibrated values such as the discount rate, the damage, and the abatement cost. We also examined whether the bargaining window can be opened with the same fund if the benefit of avoided damage is realized later. The comparison with the fund fixed and the comparison with the fund reset to match the minimum required amount are distinguished.

### ① Comparison with the calibrated values and the delivery efficiency changed

For each specification with an open bargaining window, we ran the negotiation under P2 with 200 random speaking orders. Each time the calibrated values were changed, the minimum required fund was obtained again and 1.15 times that amount was provided. In the comparison of delivery efficiency, the case in which the fund provided is kept at the same dollar amount as in the baseline specification was also computed.

In Table SI-16, in the specifications in which the discount rate was lowered to $\delta = 0.02$, the damage was doubled, or the abatement cost was halved, the bargaining window widened and the block endpoint under the $\beta$ metric was $x = 0$. In contrast, in the specifications in which a narrow window similar to that of the baseline specification opens ($\delta = 0.05$, damage × 0.5, abatement cost × 2.0), block endpoints of 0.432–0.433 and ACE of 0.429–0.431 were maintained. Even when the delivery efficiency $\eta_{\mathrm{F}}$ was lower, if the fund was reset to $1.15\ F_{\mathrm{open}}$, the claims and the fund provided increased in the same proportion, and the bargaining window and the procedure results were the same as in the baseline specification. However, if the fund provided is fixed at the dollar amount of the baseline specification, the efficiency required to open the window is about $1/1.15 = 0.87$, so at $\eta_{\mathrm{F}} = 0.6$ and 0.8 the fund was insufficient and the bargaining window did not open.

### ② Later realization of avoided-damage benefits

The period over which the benefit of avoided damage is fully realized was changed to $\tau = 25$, 50, and 75 years. The years of full realization are 2051, 2076, and 2101, respectively. The speaking rule is P2, and the same 500 random speaking orders generated with seed 46 + 270 were used.

In the damage present-value factor $\Lambda(\delta)$ of SI-1.3 ④, the realized fraction $\min(t/25, 1)$ was replaced by $\min(t/\tau, 1)$. The time index, the terminal temperature difference, the GDP growth rate $g$, the discount rate $\delta$, and the 25-year computation of the abatement cost were kept.

Because $\Lambda$ multiplies the damage term, this change is the same as adjusting the scale of the damage by a factor of $\Lambda\tau/\Lambda_{25}$. The multiples for $\tau = 50$ and 75 were 0.8314 and 0.6971, respectively. The net benefits under the method that changes the time path and under the method that adjusts the scale of the damage proportionally coincided.

In the main comparison, the fund was fixed at a present value of 5.527 trillion dollars. At $\tau = 50$ and 75, the minimum required fund exceeded this amount and the bargaining window did not open. The endpoint and ACE are therefore undefined in both cases. The minimum required fund and whether a window exists are presented in Table 8 of the main text.

In the auxiliary comparison in which the fund was reset to $1.15\ F_{\mathrm{open}}(\tau)$ for each $\tau$ so that the window opens, the block endpoint under the $\beta$ metric was $x = 0.449$, 0.435, and 0.822 at $\tau = 25$, 50, and 75, respectively. Each actor’s selected optimum was the same at $\tau = 25$, 50, and 75, and the block order was the same in all three cases. As the width of the bargaining window changed, so did its midpoint, where the negotiation started, and the initial step size measured in $\beta$ units. At $\tau = 50$, the midpoint rose above Argentina’s optimum. At $\tau = 75$, the upper bound fell below Türkiye’s optimum. Each endpoint $x$ gives the final position within its own window. Compared with the baseline block result in terms of the actual allocations, the differences by actor at $\tau = 50$ were at most about 0.155 $GtCO_2$ in absolute value, and at $\tau = 75$ the maximum was 1.013 $GtCO_2$.

**Table SI-16. Bargaining window and procedure results when the calibrated values were changed.**

| Specification | Bargaining window [$L$, $U$] | Number of optima outside the window | Proposal direction: left:right | $ASI_{90}$ | Block $x$: $\beta$ | Block $x$: allocation | ACE: $\beta$ |
|---|---|---|---|---|---|---|---|
| Baseline specification | [0, 0.0496] | 7 | 24:10 | 0.006 | 0.449 | 0.000 | 0.447 |
| Discount rate $\delta = 0.02$ | [0, 0.2563] | 5 | 29:5 | 0.001 | 0.000 | 0.000 | 0.000 |
| Discount rate $\delta = 0.05$ | [0, 0.0524] | 7 | 25:9 | 0.007 | 0.432 | 0.000 | 0.429 |
| Damage × 0.5 | [0, 0.0556] | 7 | 25:9 | 0.005 | 0.433 | 0.000 | 0.431 |
| Damage × 2.0 | [0, 0.1168] | 5 | 27:7 | 0.003 | 0.000 | 0.000 | 0.001 |
| Abatement cost × 0.5 | [0, 0.1168] | 5 | 27:7 | 0.003 | 0.000 | 0.000 | 0.001 |
| Abatement cost × 2.0 | [0, 0.0556] | 7 | 25:9 | 0.005 | 0.433 | 0.000 | 0.431 |
| $\eta_F = 0.6$, dollar amount fixed | No window | — | — | — | — | — | — |
| $\eta_F = 0.8$, dollar amount fixed | No window | — | — | — | — | — | — |
| $\eta_F = 0.6$, multiple 1.15 kept | [0, 0.0496] | 7 | 24:10 | 0.006 | 0.449 | 0.000 | 0.447 |
| $\eta_F = 0.8$, multiple 1.15 kept | [0, 0.0496] | 7 | 24:10 | 0.006 | 0.449 | 0.000 | 0.447 |

Note: The proposal directions are at the center of the window and include the baseline tie-breaking rule for indifferent actors. ‘No window’ means that the participation conditions of all actors cannot be satisfied with the given fund.

## SI-3.14 How much does the allocation of each actor differ between the two ends of the bargaining window? (supplements main text Section 3.7)

We checked how the selected $\beta$ changes each actor’s allocation within the same bargaining window. In the baseline specification, $T = 1.8°C$ and $F = 1.15\ F_{\text{open}}$, the allocations at the two ends of the bargaining window, $L = 0$ and $U = 0.0496$, were compared. The total budget of the two allocations is the same, about 554.7 $GtCO_2$. No speaking orders or random runs are used, and the change is as follows.

$$\Delta A_i = A_i(U) - A_i(L).$$

Table SI-17 shows how much the allocation of each actor increases or decreases in moving from the left end to the right end. A positive value is an increase in allocation and a negative value is a decrease. The table is arranged in descending order of the allocation at the left end.

This comparison is the difference in allocation that appears at the two ends of the same window and does not mean that the procedure necessarily selects either end. The effect of the change in allocation on the utility of each actor depends on the reference demand, the value of allocation in excess of demand, and the transfer rule.

**Table SI-17. Carbon budget of each actor at the two ends of the bargaining window and the change.**

| Actor | Left end $A(x = 0)$ [Gt] | Right end $A(x = 1)$ [Gt] | Change $\Delta A$ [Gt] |
| --- | --- | --- | --- |
| India | 98.86 | 101.61 | +2.74 |
| China | 96.01 | 96.09 | +0.08 |
| Rest of Africa | 74.53 | 76.85 | +2.32 |
| EU27 | 30.68 | 28.45 | −2.23 |
| Rest of Asia | 29.60 | 30.02 | +0.42 |
| United States | 23.17 | 19.34 | −3.82 |
| Indonesia | 19.32 | 19.76 | +0.45 |
| Pakistan | 17.12 | 17.65 | +0.53 |
| Nigeria | 15.85 | 16.36 | +0.50 |
| Rest of Americas | 15.82 | 16.06 | +0.24 |
| Brazil | 14.45 | 14.64 | +0.20 |
| Bangladesh | 11.83 | 12.18 | +0.36 |
| Russia | 9.79 | 9.31 | −0.48 |
| Mexico | 8.92 | 8.94 | +0.02 |
| Japan | 8.45 | 8.00 | −0.45 |
| Egypt | 7.94 | 8.14 | +0.20 |
| Philippines | 7.89 | 8.10 | +0.21 |
| Vietnam | 6.88 | 7.05 | +0.16 |
| Iran | 6.24 | 6.30 | +0.06 |
| Türkiye | 5.83 | 5.83 | +0.01 |
| Rest of Europe/Eurasia | 5.52 | 5.28 | −0.24 |
| Thailand | 4.88 | 4.96 | +0.08 |
| United Kingdom | 4.72 | 4.16 | −0.56 |
| AOSIS | 4.64 | 4.64 | +0.01 |
| South Africa | 4.36 | 4.36 | −0.00 |
| South Korea | 3.53 | 3.37 | −0.16 |
| Iraq | 3.14 | 3.19 | +0.05 |
| Argentina | 3.11 | 3.11 | +0.00 |
| Canada | 2.81 | 2.53 | −0.28 |
| Malaysia | 2.42 | 2.43 | +0.01 |
| Saudi Arabia | 2.41 | 2.28 | −0.13 |
| Australia | 1.85 | 1.66 | −0.19 |
| Kazakhstan | 1.40 | 1.35 | −0.05 |
| UAE | 0.75 | 0.69 | −0.05 |

Note: The change was computed with the allocations before rounding, so its last digit can differ from the difference between the two displayed allocations. The column totals of the rounded allocations also differ from the original totals, by about 0.01 $GtCO_2$ at the left end and about 0.02 $GtCO_2$ at the right end. ±0.00 is a value that rounds to 0 at the displayed precision.

## SI-3.15 Agenda effect by tie-breaking treatment of indifference (supplements main text Section 3.8)

We checked whether the treatment of the turns of indifferent actors affects not only the block endpoint but also the gap from the random agenda. With the baseline fund, bargaining window, and initial condition, four treatments were compared: proposals under the baseline tie-breaking rule, abstention, no movement within the optimal set, and random tie direction.

The block agenda was fixed in all treatments to the order of the baseline specification in which actors preferring a high $\beta$ come first, and the veto criterion, the distance metric, the step size, the decay, and the termination rule were also kept as in the baseline specification, so as to separate the change in the behavior of indifferent actors from a change in the agenda composition. The random benchmark was run 300 times under P2, which repeats the initial order, and the random numbers for the agenda and those for tie-breaking were separated, with the repetition number used together with the default seed 46. Because the results of proposals under the baseline tie-breaking rule, abstention, and no movement are determined once the block order is fixed, each was run once, and random tie direction was run 300 times because the proposal direction differs even under the same block order.

Table SI-18 shows the results compared with the P2 random benchmark. Depending on the treatment, the block endpoint varied over $x$ = 0.449–0.727 and the random median over 0.002–0.103. The tie-breaking treatment changed both results, but ACE, the gap between them, remained at 0.447–0.626. In the case of random tie direction, the median of the 300 block runs was compared with the median of the random benchmark.

The reason abstention and no movement within the optimal set gave the same results lies in the optimal sets of the indifferent actors. Because the optimal set of each of the ten actors of the baseline specification contains the whole bargaining window, the current point inside the window is always a point that is optimal for them. Therefore both treatments omit the move of that turn. For this, the optimal set need not be exactly equal to the bargaining window, and it is sufficient that it contains the bargaining window.

At the baseline initial condition, the ten actors were indifferent throughout the bargaining window. Across all four ways of handling their turns, the gap between the high-$\beta$-first block and the random benchmark remained large.

**Table SI-18. Agenda effect by tie-breaking treatment relative to the P2 random benchmark.**

| Tie-breaking treatment | Random median $x$ | Random 5–95th percentile | Block $x$ | ACE |
| --- | --- | --- | --- | --- |
| Baseline tie-breaking rule: target $\beta = 0$ | 0.002 | [0.000, 0.006] | 0.449 | 0.447 |
| Abstention of indifferent actors | 0.103 | [0.000, 0.156] | 0.727 | 0.624 |
| No movement if within the optimal set | 0.103 | [0.000, 0.156] | 0.727 | 0.624 |
| Random tie direction | 0.094 | [0.013, 0.158] | 0.720 [0.668, 0.781] | 0.626 |

Note: The block values for random tie direction are the median and the 5–95th percentiles of 300 runs. The ACE of this treatment is the absolute difference between the block median and the median of the random benchmark. It is not an indicator computed by first obtaining the absolute difference of each run and then taking its median.

## SI-3.16 Valuing allocation in excess of demand — sensitivity to $\varphi$ (supplements main text Section 3.8)

We checked how the proposal directions and the agenda effect change if the actors that are indifferent in the baseline specification also place value on allocation in excess of demand. In the baseline specification, the abatement rate becomes 0 when the allocation exceeds demand, and no value is placed on additional allocation either. Therefore the policy net benefit of actors that receive allocation in excess of demand across the whole bargaining window is constant.

The net benefit with value placed on allocation in excess of demand was defined as follows.

$$s_i'(\beta) = s_i(\beta) + \mu_i \max\{A_i(\beta) - D_i, 0\},$$

$$\mu_i = \phi \frac{Y_i AF(\delta) a_{\mathrm{MAC}}}{D_i}, \quad a_{\mathrm{MAC}} = 0.003.$$

$\varphi$ is the multiple that sets the value of allocation in excess of demand. $\mu_i$ is $\varphi$ times the marginal value of reducing the allocation shortfall by 1 Gt near $m_i = 0$. Because abatement costs are nonlinear, the marginal value of reducing an allocation shortfall varies with the abatement rate.

This comparison isolates how changes in preferences affect proposal behavior. The modified net benefit $s'_i$ was applied to the optima, the proposal directions, and the computation of benchmark solutions, while the bargaining window and the distance conversion were kept at the baseline specification based on the existing $s_i$. We kept the baseline transfer rule and used the baseline values of the total claim and transfer amounts at each $\beta$. The acceptance test used the baseline participation utilities.

### ① Comparison of distance metrics at $\varphi = 0.01$

For the comparison in Table SI-19, we used VI-D, P2, and round-complete termination. We generated 500 random speaking orders for each metric, using seed 746 for the $\beta$ metric, 747 for the allocation metric, and 748 for the net-benefit metric. When $\varphi = 0.01$ was applied, all 10 of the previously indifferent actors came to strictly prefer a high $\beta$, and Indonesia, whose optimum had been on the low side inside the window, also changed its proposal direction toward a high $\beta$, so the overall proposal directions changed to 13 low-$\beta$ and 21 high-$\beta$.

In Table SI-19, the block endpoints under the three distance metrics were all $x = 0.994$, and the random medians were also gathered near the right end, at 0.995–0.996, so ACE fell below 0.003 under all three metrics. The change in preferences moved the endpoint greatly, but almost no gap remained between the block and random agendas. Therefore the result that the random endpoints of the baseline specification gather at $\beta \approx 0$ depends not only on the tie-breaking treatment but also on the preference assumption that sets the value of allocation in excess of demand to 0. However, the results also differed when the procedure was changed. At $\varphi = 0.01$, the median random endpoint was 0.997 under the actor-symmetric rule with a new permutation each round and 1.000 under the population-proportional rule with new draws each round. These procedures differ from P2 in Table SI-19, which repeats the initial order. In the specification that used the proposer-specific step size, the random median was 0.524, $\mathrm{ASI}_{90}$ was 0.713, and the block endpoint was 0.000, showing a large order sensitivity, so the results confirmed under P2 with the shared step size cannot be applied to all procedures.

### ② Comparison by level of $\varphi$

$\varphi$ was changed to several values between 0 and 0.1, and the results under the $\beta$ metric were compared. We used speaking rule P2 and generated 300 random speaking orders with seed 946 (46 + 900). The other conditions are the same as in the baseline specification explained above.

Table SI-20 distinguishes the state of preferences from the actual proposal directions. ‘Exactly indifferent’ is the case in which the utilities are actually the same, ‘approximately indifferent’ is the case in which the range of an actor’s utility within the window, relative to its largest absolute value, is smaller than the identification threshold $\kappa = 10^{-6}$, and the proposal direction indicates toward which side the actor is set to propose in the procedure. Therefore, even if 10 approximately indifferent actors remain at a small positive $\varphi$, they can strictly prefer a high $\beta$ so that the proposal directions change. The count of approximately indifferent actors is reported only as a diagnostic; it does not determine whether these actors abstain.

Even at the smallest positive value tested, $\varphi = 10^{-9}$, the proposal directions at the midpoint were 13 toward lower $\beta$ and 21 toward higher $\beta$. At each positive value tested, the block endpoint and the median random endpoint both lay near the right end, and the gap between them was small.

**Table SI-19. Procedure results by distance metric at $\varphi = 0.01$.**

| Distance metric | Random median $x$ | $\mathrm{ASI}_{90}$ | Block $x$ | Reverse-block $x$ | ACE |
|---|---|---|---|---|---|
| $\beta$ | 0.996 | 0.011 | 0.994 | 1.000 | 0.002 |
| Allocation (TV) | 0.995 | 0.013 | 0.994 | 1.000 | 0.001 |
| Net benefit (sup) | 0.995 | 0.015 | 0.994 | 1.000 | 0.001 |

Note: These are the results using 500 random speaking orders under VI-D, P2, and round-complete termination. Because ACE is computed with the values before rounding, its last digit can differ from the difference between the displayed endpoint and median.

**Table SI-20. Sensitivity to the value $\varphi$ assigned to allocation in excess of demand ($\beta$ metric).**

| $\varphi$ | Preference classification: low $\beta$:high $\beta$:exactly indifferent | Proposal direction: low $\beta$:high $\beta$ | Number approximately indifferent: $\kappa = 10^{-6}$ | Block $x$ | Random median $x$ | ACE |
|---|---|---|---|---|---|---|
| 0 | 14:10:10 | 24:10 | 10 | 0.449 | 0.002 | 0.447 |
| $1 \times 10^{-9}$ | 13:21:0 | 13:21 | 10 | 0.994 | 0.996 | 0.002 |
| 0.0001 | 13:21:0 | 13:21 | 6 | 0.994 | 0.996 | 0.002 |
| 0.01 | 13:21:0 | 13:21 | 1 | 0.994 | 0.996 | 0.002 |
| 0.1 | 13:21:0 | 13:21 | 0 | 0.994 | 0.996 | 0.002 |

Note: The results are based on 300 random speaking orders generated with seed 946 (46 + 900) under P2. Low $\beta$ and high $\beta$ classify actors that are not exactly indifferent across the whole bargaining window by the position of their selected optimum relative to the center of the window. These actors may still be indifferent over part of the window. The 10 exactly indifferent actors at $\varphi = 0$ are classified in the low-$\beta$ direction according to the baseline tie-breaking rule. The number of approximately indifferent actors is for diagnosis and does not determine abstention. Of the eight levels of $\varphi$ tested, only five representative levels are presented.

## SI-3.17 Summary of sensitivity to the fund, step-size settings, distance definition, equity index, admissible domain, and composition of demand (supplements main text Sections 3.2 and 3.8 and Figure 4)

Taking the baseline specification as the reference, the fund, the step-size settings, the distance definition, the weights of the equity index, the admissible domain, and the composition of demand were changed and compared. Table SI-21 summarizes, for each comparison, the conditions changed and the conditions kept, the representative results, and the scope of interpretation. $x$ is the relative position within the bargaining window that opened in each comparison, and ACE is the absolute difference between the block endpoint and the median random endpoint.

**Table SI-21. Settings and representative results of the main sensitivity comparisons.**

| Conditions changed | Conditions kept | Representative results | Scope of interpretation |
| --- | --- | --- | --- |
| Eight levels of the funding multiple, $f = 1.02–5.00$. The bargaining window and the optima are recomputed at each level (analysis domain [0, 2]) | P2, 200 random speaking orders, block agenda | Block $x$ under the $\beta$ metric is 0.930 and 0.970 at $f = 1.02$ and 1.05, 0.449 at $f = 1.15$, and 0.000 at $f \geq 1.25$. ACE is 0.914, 0.964, and 0.447, and below 0.002 at $f \geq 1.25$. The boundary vetoes of the block decreased from 11, 9, and 6 to 5 or fewer at $f \geq 1.25$, and the accepted moves increased (Figure 4B of the main text). Under the allocation metric, block $x$ is 0.930 and 0.204 at $f = 1.02$ and 1.05 and 0.000 at $f \geq 1.15$ (the green line of Figure 4B). The number of optima to the right of the window is 12, 10, 7, 6, 5, 4, 2, and 0 at the eight levels (the bars of Figure 4B); at $f = 1.15$ it is 7, while the block had 6 boundary vetoes under the $\beta$ metric | The number of optima outside the window and the actual number of vetoes are distinguished. The window at $f = 5.00$ is cut off at the upper bound 2.000 of the analysis domain |
| 27 specifications of step-size settings: initial step-size ratio $\lambda_0 \in \{0.25, 0.5, 1.0\}$, round decay factor $\rho_r \in \{0.7, 0.8, 0.9\}$, veto shrink factor $\rho \in \{0.3, 0.5, 0.7\}$ | Baseline fund and bargaining window, P2, block agenda run once (no random benchmark) | The median endpoint at $\rho = 0.3$ is 0.989 under the $\beta$ metric and 0.237 and 0.235 under the allocation and net-benefit metrics, respectively; at $\rho = 0.5$ it is 0.152, 0.000, and 0.000; at $\rho = 0.7$ all nine endpoints under each of the three metrics are 0 (Figure 4A of the main text) | The value compared is not ACE but the block endpoint $x$ |
| 7 definitions of distance in the outcome space: allocation TV, $L_1$, $L_2$, and $L\infty$, and net benefit $L\infty$, $L_1$, and population-weighted $L_1$ (path distances that accumulate the distance between adjacent grid points) | Baseline initial condition, $h = 2 \times 10^{-5}$, P2, the same 500 random permutations, seed 46 | The block in which actors preferring a high $\beta$ come first gives $x = 0$ under all definitions. The reverse block in which actors preferring a low $\beta$ come first gave 0.620–0.631 (ACE 0.618–0.629) under the seven definitions, with six boundary vetoes under each | Limited to the baseline initial condition. The definition of distance in the outcome space can also change the positions of candidates and the path of vetoes |
| Responsibility weight of the equity index wR = 0.25, 0.50, and 0.75 (ability to pay wK = 1 − wR). The minimum required fund and the bargaining window are recomputed for each weight, with funding multiple 1.15 | P2, 500 random speaking orders | Block $x$ under the $\beta$ metric is 0.386, 0.449, and 0.961, and ACE is 0.386, 0.447, and 0.961. At wR = 0.75 there are 9 optima outside the window and 8 boundary vetoes of the block. Block $x$ under the allocation metric is 0 in all three specifications | Because the allocation path and the preferred points change together, the results are interpreted as procedure results under each construction of the equity index. wR = 0.25 and 0.50 had the same 7 optima outside the window and 6 vetoes, but the endpoints differed |
| Allowing negative $\beta$: analysis domain [−0.5, 0.5], with the fund kept at about 5.53 trillion dollars of the baseline specification | $h = 2 \times 10^{-5}$, the same 500 random speaking orders, seed 46 | Under the $\beta$ metric, block $x$ is 0.541, the reverse block 0.847, the random median 0.138, and the block ACE 0.403 (0.033 under the allocation metric and 0.107 under the net-benefit metric). In a diagnosis that widened the analysis domain to [−3, 0.5] ($h = 10^{-4}$), the total claim was smallest, about 0.72 trillion dollars, at $\beta \approx -0.69$, and the bargaining window opened to about [−1.91, 0.050] | The left end of the window in the main comparison, −0.5, is a value cut off at the boundary of the analysis domain. In the auxiliary comparison in which 1.15 times the minimum required fund was provided anew in the analysis domain [−2, 0.5] ($h = 10^{-4}$, 200 runs), the whole window moved into the negative region and ACE became as small as 0.02–0.03, but this changes the admissible domain and the fund provided together |

| Conditions changed | Conditions kept | Representative results | Scope of interpretation |
| --- | --- | --- | --- |
| Reference demand by country: with the world total demand of 892.884 $GtCO_2$ preserved, S1 applies +3% per year to India (change factor 1.458; after the adjustment that preserves total demand, India’s demand goes from 76.23 to 106.98 $GtCO_2$, about 1.403 times), and S2 applies −1%, +1%, and +3% per year by group of abatement-cost coefficient | Fund fixed at a present value of 5.527 trillion dollars (1.15 $F_{\text{open}}(s)$ in the auxiliary comparison), P2, the same 500 random speaking orders; population, the equity index, the carbon budget, the discount rate, and the calibrated values are fixed, and the net benefit, the minimum required fund, the bargaining window, the optima, and the distance conversion are recomputed | In S1, India’s minimum excess of allocation changed from +22.6 to −8.1 $GtCO_2$, so that India came to strictly prefer a high $\beta$ (the number of indifferent actors remained 10, with a change of members), and block $x$ under the $\beta$ metric is 0.748 with re-sorting and 0.445 with the baseline order. In S2, the proposal directions are 26:8 (low $\beta$:high $\beta$), the minimum required fund is 3.148 trillion dollars, the window width is 0.1552, and block $x$ is 0. If the fund is reset to 1.15 $F_{\text{open}}(s)$, the window width is 0.0458 for S1 and 0.0267 for S2, and block $x$ with re-sorting is 0.956 and 0.981 | Indifference arises when the preference rule $\varphi = 0$, which places no value on allocation in excess of demand, and the condition that the allocation exceeds demand across the whole window hold together. The comparison with the fund fixed and the comparison with the fund reset are read separately |

Note: ACE was computed with the endpoints before rounding. Because $x$ is the relative position within the bargaining window of each comparison, the $x$ of different rows cannot be compared directly as differences in carbon allocation. Figure 4B of the main text refers to the row of the funding multiple, Figure 4A and Section 3.2 to the row of the step-size settings, and Section 3.8 to the row of the distance definitions.

The settings of the comparison of the composition of demand (row 6) are as follows. For an annual rate of change in demand $g$, the multiplier for 25-year cumulative demand relative to constant annual demand is $r(g) = \frac{1}{25} \sum_{t=0}^{24} (1+g)^t$, and the demand in a scenario that maintains world total demand is set to $D_i(s) = \left(\sum_j D_j^0\right) \frac{D_i^0 r_i}{\sum_j D_j^0 r_j}$ ($D_i^0$ is the reference demand of the baseline specification and $r_i$ is the multiple of each actor). S1 applies $g$ = 3% only to India and sets the rest to 0. S2 applies −1%, +1%, and +3% to the groups with abatement-cost coefficient $b_i \geq 1.2$, $0.8 \leq b_i \leq 1.1$, and $b_i \leq 0.7$, respectively. These groups are a classification for the scenario and are not the same as an actual income classification. The $g$ here is the rate of change in demand and is distinguished from the GDP growth rate in the present-value computation. For the block endpoint, the ‘baseline order’ keeps the speaking order of the baseline specification, and ‘re-sorting’ rearranges the actors in descending order of the optima obtained under the changed demand.

## SI-3.18 Comparison with relative precision matched to the window width (supplements main text Section 3.8)

The same grid spacing and termination threshold represent different fractions of the window width when bargaining windows differ in width. To check whether the differences in endpoints among cases arise from such differences in relative precision, the grid and the termination threshold of four cases were recomputed to match their respective window widths.

The cases compared are the baseline specification, the fixed-fund specification and the reset-fund specification of S2, which changes demand by groups classified by the abatement-cost coefficient, and the reset-fund specification with realization period $\tau = 75$ for avoided-damage benefits. The block agenda with the $\beta$ metric and P2 was used, and random runs were not included.

In the existing computations, $h = 2 \times 10^{-5}$ and $\varepsilon = 10^{-4}$ in units of $\beta$ were used for all cases. In this comparison, the following ratios were applied to match the relative precision of the baseline specification.

$$\frac{h}{U-L} = 4.032 \times 10^{-4}, \quad \frac{\varepsilon}{U-L} = 2.016 \times 10^{-3}.$$

Within each case, the conditions that determine the bargaining window, the acceptance criterion, the climate inputs, the fund, and the agenda were kept, and only the computational precision was changed ($x_0 = \lambda_0 = 0.5$; the block agenda is re-sorted according to the optima of each scenario). For the fund, the fixed-fund specification of S2 used a present value of 5.527 trillion dollars, and the reset-fund specifications used 1.15 times the recomputed minimum window-opening fund of the scenario in question.

Table SI-22 compares the original and matched precision for four cases at the baseline initial condition under the $\beta$ metric. The largest absolute change in the block endpoint was 0.000656 (S2 with the fund reset, 0.9813 to 0.9806). In S2 with the fund fixed, the endpoint remained at $x = 0$ while the number of accepted moves fell from 392 to 274. The large differences in block endpoints across the four cases remained after we matched relative precision to the window width.

**Table SI-22. Block endpoints under the $\beta$ metric at the baseline initial condition in four cases: original precision versus precision matched to window width.**

| Case | Window width $U-L$ | Existing: $h/(U-L)$; $\varepsilon/(U-L)$ | Existing $x$ (vetoes / accepted) | Matched: $h$; $\varepsilon$ | Matched $x$ (vetoes / accepted) | $\Delta x$ |
| --- | --- | --- | --- | --- | --- | --- |
| Baseline | 0.04960 | $4.03\times10^{-4}$; $2.02\times10^{-3}$ | 0.4488 (6/232) | $2.000\times10^{-5}$; $1.000\times10^{-4}$ | 0.4488 (6/232) | +0.000000 |
| S2, fund fixed | 0.15524 | $1.29\times10^{-4}$; $6.44\times10^{-4}$ | 0.0000 (5/392) | $6.260\times10^{-5}$; $3.130\times10^{-4}$ | 0.0000 (5/274) | +0.000000 |
| S2, fund reset: $1.15\ F_{\mathrm{open}}(\mathrm{s})$ | 0.02674 | $7.48\times10^{-4}$; $3.74\times10^{-3}$ | 0.9813 (9/25) | $1.078\times10^{-5}$; $5.391\times10^{-5}$ | 0.9806 (9/25) | −0.000656 |
| $\tau = 75$, fund reset: $1.15\ F_{\mathrm{open}}(\tau)$ | 0.04330 | $4.62\times10^{-4}$; $2.31\times10^{-3}$ | 0.8222 (7/95) | $1.746\times10^{-5}$; $8.730\times10^{-5}$ | 0.8218 (7/95) | −0.000397 |

Note: S2 is the scenario that applies rates of change in demand of $g = -1/+1/+3\%$/yr by groups classified by the abatement-cost coefficient b_mac and preserves world total demand. The $h/(U-L)$ and $\varepsilon/(U-L)$ of the matched precision are $4.03\times10^{-4}$ and $2.02\times10^{-3}$, respectively, in all four cases. The displayed precision ratios are rounded from the computed values. The values in parentheses are the counts of vetoes/accepted moves, and $\Delta x$ is the ‘matched − existing’ difference of the endpoints at six decimals, before they are rounded to four decimals for display.

# SI-4. Verification of the computation

## SI-4.1 Automated checks carried out before the basic experiments (supplements main text Sections 2.5 and 2.6.2)

Before the main experiments, we ran automated checks of the bargaining-window computation, acceptance decisions, boundary search, and Pareto-improvement relations. Table SI-23 lists the checks and outcomes recorded in the frozen results. The scope of the checks differs by item. For the VI-D acceptance check, we sampled 150 grid candidates for each of the five transfer rules. For the Pareto check, we compared all 2,481 grid points inside the baseline bargaining window with one another. For the Pareto check, PASS means that the search determined, at every grid point, whether an improving alternative existed under the transfer rule being tested. SI-3.7 gives the results for each rule. On the fine grid, the total claim $G$ is smallest at $\beta = 0$ and does not decrease afterward, which confirmed that the bargaining window at the fund levels tested is a single interval. This verification is a computational check for the grid and the specifications used. The related formal properties are presented in Section 2.5 of the main text and in SI-2.4 and SI-2.6.

**Table SI-23. Automated check items and scope of confirmation.**

| Check item | What is checked | Recorded result |
| --- | --- | --- |
| $F_{\text{open}} = \min G$ | Does the computed minimum required fund agree with the grid minimum of the total claim? | PASS |
| Monotonicity in the fund $W(f_1) \subseteq W(f_2)$ | Is the existing bargaining window maintained when the fund increases, at the fund levels tested? | PASS |
| VI-D acceptance $\Leftrightarrow \beta' \in W$ | Do the participation conditions of all actors and inclusion in the window agree for the sampled candidates of the five transfer rules? | PASS |
| Set of vetoing actors outside the window = set of claimant actors | At $\beta = 0.04970$, five grid steps beyond the upper bound of the baseline window, did the actors who vetoed the proposal coincide with those who had positive claims? | PASS |
| Boundary search check | In the test cases in which the actors propose in the same direction, do the boundary error of the endpoint and the occurrence of vetoes meet the conditions? | PASS |
| Exhaustive Pareto comparison for Proposition 3 | Under the five transfer rules, is another point that is a Pareto improvement searched for at every grid point inside the window? | PASS |
| Shape of $G$ on the fine grid | Does the pattern of total claims on the $h = 2 \times 10^{-5}$ grid have a single minimum region? | PASS |

Note: PASS means that the criteria for each check were met within its stated scope. Depending on the check, we examined one specified grid point, a sample of candidates, or all grid points in the baseline bargaining window.